\pdfoutput=1
\documentclass[10pt,twocolumn,letterpaper]{article}
\usepackage[pagenumbers]{cvpr}
\usepackage{caption}
\usepackage[protrusion=true,expansion=true]{microtype}
\usepackage{booktabs,multirow,array,tabularx,amssymb,enumitem,xspace,pifont,colortbl,makecell,graphicx,xurl}
\usepackage[most]{tcolorbox}
\definecolor{oursrow}{HTML}{DBE6F4}\definecolor{grouprow}{HTML}{F1F5F9}
\definecolor{slate100}{HTML}{F1F5F9}\definecolor{slate300}{HTML}{CBD5E1}
\newtcolorbox{promptbox}{breakable,colback=slate100,colframe=slate300,boxrule=0.6pt,arc=1pt,left=4pt,right=4pt,top=3pt,bottom=3pt,fontupper=\ttfamily\scriptsize\raggedright}
\newcommand{\cmark}{\ding{51}}\newcommand{\xmark}{\ding{55}}
\definecolor{cvprblue}{rgb}{0.21,0.49,0.74}
\usepackage[pagebackref,breaklinks,colorlinks,allcolors=cvprblue]{hyperref}
\usepackage[capitalize]{cleveref}
\AtBeginDocument{\crefname{figure}{Figure}{Figures}\Crefname{figure}{Figure}{Figures}%
\crefname{table}{Table}{Tables}\Crefname{table}{Table}{Tables}%
\crefname{section}{Sec.}{Secs.}\Crefname{section}{Section}{Sections}%
\crefname{subsection}{Sec.}{Secs.}\Crefname{subsection}{Section}{Sections}%
\crefname{appendix}{App.}{Apps.}\Crefname{appendix}{Appendix}{Appendices}%
\crefname{subappendix}{App.}{Apps.}\Crefname{subappendix}{Appendix}{Appendices}}

\newcommand{\bench}{MontageBench\xspace}
\newcommand{\forge}{MontageForge\xspace}
\DeclareRobustCommand{\TaskPass}{\text{\upshape\scshape TaskPass}\xspace}
\DeclareRobustCommand{\FuncPass}{\text{\upshape\scshape FuncPass}\xspace}
\DeclareRobustCommand{\CondFail}{\text{\upshape\scshape CondFail}\xspace}
\DeclareRobustCommand{\Gastra}{GPT\nobreakdash-6.3~Astra\xspace}
\DeclareRobustCommand{\Gsix}{GPT\nobreakdash-6.1~Sol\xspace}
\newcommand{\Ofive}{Claude Opus~5.5\xspace}
\providecommand{\relY}{\cmark}
\providecommand{\relN}{\xmark}
\providecommand{\relP}{P}

\newcommand{\Mglm}{GLM\nobreakdash-5.3~Flash\xspace}
\newcommand{\Mmuse}{Muse Spark~1.3\xspace}
\newcommand{\Mhy}{Hy4\xspace}
\newcommand{\Mds}{DeepSeek\nobreakdash-V4.1\nobreakdash-Flash\nobreakdash-1214\xspace}
\newcommand{\NumAgents}{seven}%
\newcommand{\NumHarnesses}{six}%
\newcommand{\NumSubsetApps}{10}
\newcommand{\NumbersPostAuto}{}
\providecommand{\setnum}[1]{\providecommand{#1}{}\renewcommand{#1}}
\setnum{\NumApps}{57}
\setnum{\NumAppsEval}{57}
\setnum{\NumWeb}{26}
\setnum{\NumSaaS}{18}
\setnum{\NumDesktop}{13}
\setnum{\NumVideos}{6{,}871}
\setnum{\NumVideoHours}{139.84}
\setnum{\NumVideoHoursEval}{139.84}
\setnum{\VideosPerAppMin}{25}
\setnum{\VideosPerAppMax}{379}
\setnum{\NumHeldout}{11{,}946}
\setnum{\NumHeldoutEval}{11{,}946}
\setnum{\NumTotalChecks}{278{,}821}
\setnum{\NumEquivRules}{112}
\setnum{\NumFailedTasks}{70{,}131}
\setnum{\AnNumDomA}{15}
\setnum{\AnNumDomB}{7}
\setnum{\AnNumDomC}{5}
\setnum{\AnNumDomD}{10}
\setnum{\AnNumDomE}{14}
\setnum{\AnNumDomF}{6}
\setnum{\ScoreSixGa}{37.6\%}
\setnum{\ScoreSixGaNum}{37.6}
\setnum{\ScoreSixGaci}{[30.9,\,44.5]}
\setnum{\DedupSixGa}{61.9\%}
\setnum{\DedupSixGaNum}{61.9}
\setnum{\DedupSixGaci}{[55.2,\,67.7]}
\setnum{\AnGeFiftyGa}{33.3\%}
\setnum{\AnGeEightyGa}{5.3\%}
\setnum{\AnGeNinetyGa}{1.8\%}
\setnum{\AnDomAGa}{35.4}
\setnum{\AnDomBGa}{40.0}
\setnum{\AnDomCGa}{36.3}
\setnum{\AnDomDGa}{30.1}
\setnum{\AnDomEGa}{42.7}
\setnum{\AnDomFGa}{41.8}
\setnum{\AnPlatWebGa}{46.8\%}
\setnum{\AnPlatSaaSGa}{39.9\%}
\setnum{\AnPlatDeskGa}{15.9\%}
\setnum{\AnCondWebGaNum}{22.3}
\setnum{\AnCondDeskGaNum}{25.5}
\setnum{\AnIdLocGa}{77.2\%}
\setnum{\AnStructGa}{71.6\%}
\setnum{\AnOutcomeGa}{56.8\%}
\setnum{\AnCondFailGa}{21.7\%}
\setnum{\AnIdLocGaNum}{77.2}
\setnum{\AnStructGaNum}{71.6}
\setnum{\AnOutcomeGaNum}{56.8}
\setnum{\AnCondFailGaNum}{21.7}
\setnum{\AnFailRMGa}{46.5\%}
\setnum{\AnFailNFGa}{23.6\%}
\setnum{\AnVideoCoverageGa}{69.5\%}
\setnum{\AnFramesPerVideoGa}{5.9}
\setnum{\ScoreSixG}{22.8\%}
\setnum{\ScoreSixGNum}{22.8}
\setnum{\ScoreSixGci}{[18.0,\,28.4]}
\setnum{\DedupSixG}{48.6\%}
\setnum{\DedupSixGNum}{48.6}
\setnum{\DedupSixGci}{[42.1,\,55.1]}
\setnum{\AnGeFiftyG}{12.3\%}
\setnum{\AnDomAG}{23.7}
\setnum{\AnDomBG}{26.6}
\setnum{\AnDomCG}{13.3}
\setnum{\AnDomDG}{14.4}
\setnum{\AnDomEG}{27.4}
\setnum{\AnDomFG}{27.4}
\setnum{\AnCondWebGNum}{32.7}
\setnum{\AnCondDeskGNum}{35.0}
\setnum{\AnCondFailG}{31.5\%}
\setnum{\AnIdLocGNum}{67.3}
\setnum{\AnStructGNum}{64.6}
\setnum{\AnOutcomeGNum}{45.5}
\setnum{\AnCondFailGNum}{31.5}
\setnum{\AnFailRMG}{45.1\%}
\setnum{\AnFailOtherG}{6.7\%}
\setnum{\AnBehViewTimeG}{8.4\%}
\setnum{\AnVideoCoverageG}{84.4\%}
\setnum{\ScoreSixO}{30.1\%}
\setnum{\ScoreSixONum}{30.1}
\setnum{\ScoreSixOci}{[23.9,\,37.2]}
\setnum{\DedupSixO}{51.8\%}
\setnum{\DedupSixONum}{51.8}
\setnum{\DedupSixOci}{[44.0,\,59.0]}
\setnum{\AnGeFiftyO}{28.1\%}
\setnum{\AnGeEightyO}{1.8\%}
\setnum{\AnDomAO}{23.5}
\setnum{\AnDomBO}{30.0}
\setnum{\AnDomCO}{16.6}
\setnum{\AnDomDO}{24.1}
\setnum{\AnDomEO}{39.6}
\setnum{\AnDomFO}{46.3}
\setnum{\AnCondWebONum}{21.4}
\setnum{\AnCondDeskONum}{32.8}
\setnum{\AnCondFailO}{23.6\%}
\setnum{\AnIdLocONum}{70.7}
\setnum{\AnStructONum}{70.1}
\setnum{\AnOutcomeONum}{51.8}
\setnum{\AnCondFailONum}{23.6}
\setnum{\AnFailRMO}{39.8\%}
\setnum{\AnFailNFO}{31.3\%}
\setnum{\AnFailOtherO}{4.7\%}
\setnum{\ScoreSixDs}{9.7\%}
\setnum{\ScoreSixDsNum}{9.7}
\setnum{\ScoreSixDsci}{[6.8,\,13.7]}
\setnum{\DedupSixDs}{32.0\%}
\setnum{\DedupSixDsNum}{32.0}
\setnum{\DedupSixDsci}{[26.0,\,38.5]}
\setnum{\AnDomADs}{7.7}
\setnum{\AnDomBDs}{8.5}
\setnum{\AnDomCDs}{9.7}
\setnum{\AnDomDDs}{5.6}
\setnum{\AnDomEDs}{14.5}
\setnum{\AnDomFDs}{11.2}
\setnum{\AnCondWebDsNum}{38.7}
\setnum{\AnCondDeskDsNum}{40.0}
\setnum{\AnIdLocDs}{57.1\%}
\setnum{\AnCondFailDs}{41.6\%}
\setnum{\AnIdLocDsNum}{57.1}
\setnum{\AnStructDsNum}{49.2}
\setnum{\AnOutcomeDsNum}{29.2}
\setnum{\AnCondFailDsNum}{41.6}
\setnum{\AnFailRMDs}{38.3\%}
\setnum{\AnFailNFDs}{32.9\%}
\setnum{\ScoreSixMuseNum}{7.1}
\setnum{\ScoreSixMuseci}{[4.5,\,11.1]}
\setnum{\DedupSixMuseNum}{21.8}
\setnum{\DedupSixMuseci}{[16.5,\,28.0]}
\setnum{\AnDomAMuse}{4.1}
\setnum{\AnDomBMuse}{6.0}
\setnum{\AnDomCMuse}{3.0}
\setnum{\AnDomDMuse}{4.2}
\setnum{\AnDomEMuse}{7.6}
\setnum{\AnDomFMuse}{23.4}
\setnum{\AnCondWebMuseNum}{42.8}
\setnum{\AnCondDeskMuseNum}{39.4}
\setnum{\AnIdLocMuseNum}{39.6}
\setnum{\AnStructMuseNum}{33.9}
\setnum{\AnOutcomeMuseNum}{19.5}
\setnum{\AnCondFailMuseNum}{45.0}
\setnum{\AnBehReadTimeMuse}{22.1\%}
\setnum{\ScoreSixGlm}{4.5\%}
\setnum{\ScoreSixGlmNum}{4.5}
\setnum{\ScoreSixGlmci}{[2.8,\,7.2]}
\setnum{\DedupSixGlmNum}{17.1}
\setnum{\DedupSixGlmci}{[12.9,\,22.7]}
\setnum{\AnDomAGlm}{3.4}
\setnum{\AnDomBGlm}{3.1}
\setnum{\AnDomCGlm}{5.5}
\setnum{\AnDomDGlm}{2.4}
\setnum{\AnDomEGlm}{4.7}
\setnum{\AnDomFGlm}{11.3}
\setnum{\AnCondWebGlmNum}{44.6}
\setnum{\AnCondDeskGlmNum}{77.9}
\setnum{\AnIdLocGlmNum}{40.0}
\setnum{\AnStructGlmNum}{28.5}
\setnum{\AnOutcomeGlmNum}{16.1}
\setnum{\AnCondFailGlmNum}{50.2}
\setnum{\AnFailNFGlm}{44.1\%}
\setnum{\AnBehReadTimeGlm}{55.7\%}
\setnum{\AnBehViewTimeGlm}{0.8\%}
\setnum{\AnFramesPerVideoGlm}{26.2}
\setnum{\ScoreSixHy}{2.0\%}
\setnum{\ScoreSixHyNum}{2.0}
\setnum{\ScoreSixHyci}{[1.1,\,3.6]}
\setnum{\DedupSixHy}{13.4\%}
\setnum{\DedupSixHyNum}{13.4}
\setnum{\DedupSixHyci}{[10.0,\,17.8]}
\setnum{\AnDomAHy}{1.1}
\setnum{\AnDomBHy}{0.4}
\setnum{\AnDomCHy}{1.2}
\setnum{\AnDomDHy}{3.0}
\setnum{\AnDomEHy}{2.7}
\setnum{\AnDomFHy}{3.1}
\setnum{\AnCondWebHyNum}{57.5}
\setnum{\AnCondDeskHyNum}{61.1}
\setnum{\AnCondFailHy}{62.9\%}
\setnum{\AnIdLocHyNum}{35.7}
\setnum{\AnStructHyNum}{27.9}
\setnum{\AnOutcomeHyNum}{11.6}
\setnum{\AnCondFailHyNum}{62.9}
\setnum{\AnFailNFHy}{39.1\%}
\setnum{\AnFailOtherHy}{13.7\%}
\setnum{\BestTaskPass}{37.6}
\setnum{\StructBest}{71.6}
\setnum{\OutcomeBest}{56.8}
\setnum{\AnLooTauMin}{1.000}
\setnum{\AblEffGsolLow}{7.5\%}
\setnum{\AblEffGsolHigh}{18.5\%}
\setnum{\AblEffGsolMax}{25.6\%}
\setnum{\AblEffDsLow}{6.8\%}
\setnum{\AblEffDsHigh}{3.6\%}
\setnum{\AblEffDsMax}{4.4\%}
\setnum{\AblStGsolNo}{10.9\%}
\setnum{\AblStGsolYes}{25.6\%}
\setnum{\AblStDsNo}{4.5\%}
\setnum{\AblStDsYes}{4.4\%}
\setnum{\AblCodexDs}{5.3\%}
\setnum{\AblCodexMuse}{1.4\%}
\setnum{\AblCodexGlm}{0.2\%}
\setnum{\AnGapTopReleased}{7.4\,pp}
\setnum{\AnLeadGaO}{+7.4}
\setnum{\AnLeadGaODedup}{+10.1}
\setnum{\AnWinsGaO}{39/57}
\setnum{\AnWinsGaODedup}{40/57}
\setnum{\AnSignpGaO}{p=0.0027}
\setnum{\AnSignpGaODedup}{p=0.0032}
\setnum{\AnLeadOG}{+7.3}
\setnum{\AnWinsOG}{33/57}
\setnum{\AnSignpOG}{p=0.18}
\setnum{\AnWinsGDs}{49/57}
\setnum{\AnSignpGDs}{p<10^{-7}}
\NumbersPostAuto
\newcommand{\BHeldoutMed}{172}
\newcommand{\BHeldoutMin}{37}
\newcommand{\BHeldoutMax}{706}
\newcommand{\BHoursMin}{0.33}
\newcommand{\BHoursMax}{14.98}
\newcommand{\BStructTot}{158{,}007}
\newcommand{\BOutcomeTot}{120{,}814}
\newcommand{\BStructPerTask}{13.2}
\newcommand{\BOutcomePerTask}{10.1}
\newcommand{\BMinPerRec}{1.22}

\makeatletter
\def\@maketitle{
   \newpage
   \null
   \vskip .15in
   \begin{center}
      {\Large \bf \@title \par}
      \vspace*{14pt}{
        \large
        \lineskip .5em
        \begin{tabular}[t]{c}
          \@author
        \end{tabular}
        \par
      }
      \vskip .4em
      \vspace*{4pt}
   \end{center}
}
\def\abstract{%
   \iftoggle{cvprpagenumbers}{}{%
     \thispagestyle{empty}
   }
   \setlength{\parskip}{0pt}%
   \centerline{\large\bf Abstract}%
   \vspace*{6pt}\nobreak\noindent%
   \it\ignorespaces%
}

\makeatother

\title{\bench: Can Agents Recreate Applications\\from Screen Recordings Alone?}

\author{Zhou Xu$^{1,*}$ \quad Hanlei Li$^{1,*}$ \quad Bowen Zhou$^{1,*}$ \quad Wanli Li$^{2,*}$ \quad Hong Li$^{4}$ \quad Yunyao Yu$^{1}$\\
Wei Chen$^{5}$ \quad Haoyue Zhang$^{6}$ \quad Jiahao Wang$^{7,\dagger}$ \quad Jingyu Xiao$^{3,\dagger}$ \quad Haoqian Wang$^{1,\dagger}$\\[3pt]
{\small $^1$Tsinghua University \quad $^2$Zhejiang University \quad $^3$The Chinese University of Hong Kong \quad $^4$Xidian University}\\
{\small $^5$South China University of Technology \quad $^6$The Hong Kong University of Science and Technology \quad $^7$Beihang University}\\[2pt]
{\footnotesize\texttt{\{xu-z25, lihl25, zhoubw25\}@mails.tsinghua.edu.cn},\enspace\texttt{wanli\_li@zju.edu.cn}}\\[2pt]
{\footnotesize $^*$Equal contribution \qquad $^\dagger$Corresponding authors}
}

\begin{document}
\twocolumn[{\renewcommand\twocolumn[1][]{#1}\maketitle\begin{center}
\centering
\vspace{-0.8em}
\includegraphics[width=0.89\textwidth]{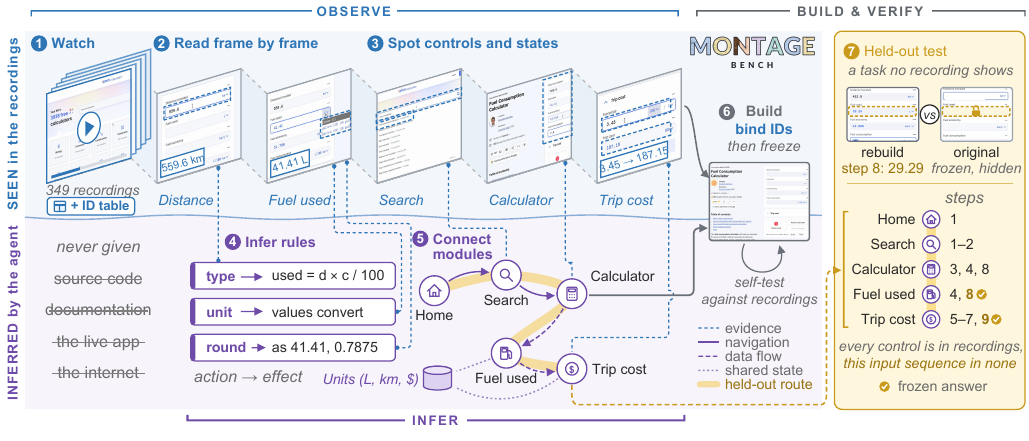}
\vspace{-0.3em}
\captionof{figure}{\textbf{Recreating an application from screen recordings alone.}
\emph{Top (seen):} the agent watches recordings of the original alongside an identity-only control-ID table (1), inspects frames (2), and identifies controls and states (3).
\emph{Bottom (inferred):} with source code, documentation, the live app, and the internet withheld, the agent infers rules and cross-view state (4, 5), then builds, binds control IDs, self-tests, and freezes one rebuild (6).
\emph{Right:} a held-out task follows an unrecorded path and is graded against frozen answers (7).}
\label{fig:teaser}
\vspace{0.5em}
\end{center}}]
\begin{abstract}
Coding agents now build complete applications; recreating one tests whether they also understand software.
Existing benchmarks, however, either let agents query a reference or rebuild one page from one video; neither tests recreation from screen recordings alone.
Each recording shows only a fragment of the model behind the interface: its functions, states, and data flows.
We introduce and release \bench, a benchmark of \NumApps{} closed-source web, SaaS, and desktop applications with \VideosPerAppMin{} to \VideosPerAppMax{} recordings each.
With the original application blocked, agents must recreate the demonstrated functions as one runnable application from the recordings alone.
\forge, our agent skill, models each application by probing the original, records tasks until they cover the model, and writes held-out tasks that recombine demonstrated functions.
It also freezes a driver that runs them on every rebuild: structure checks test the interface, and outcome checks compare results with answers frozen on the original.
Across \NumAgents{} frontier agents in their \NumHarnesses{} official native harnesses, the best agent attains only \BestTaskPass{}\% \TaskPass{} (\DedupSixGa{} \FuncPass{}), and the four lower-tier agents fail largely because required functions are never built.
The three leading agents recover the interface but only part of the model behind it: their failures are mostly wrong results, not unbuilt functions.
Recreating an application from screen recordings alone thus depends less on rebuilding the interface than on inferring the model behind it. Code and benchmark are available at: \href{https://github.com/Zeo-Xu/MontageBench}{https://github.com/Zeo-Xu/MontageBench}.
\end{abstract}

\section{Introduction}
\label{sec:intro}

Coding agents now build complete applications in harnesses such as Claude Code~\cite{anthropic2026claudecode} and Codex~\cite{openai2026codexcli}, and recent benchmarks evaluate them on such long-horizon builds~\cite{buchanan2026terminalbench,bai2026recreationworld}.
A natural test of how well they understand software is \emph{application recreation}, rebuilding a program from its observed behavior~\cite{bai2026recreationworld,yang2026programbench}.
Yet much everyday software is closed source, and only its behavior on screen can be observed, the same view through which computer-use agents operate it~\cite{xie2024osworld,yuan2026osworld2,li2026weavebench,zhou2026stlite}.
\Cref{fig:teaser} shows what makes this hard: each recording reveals only a fragment of the model behind the interface---the functions it computes, the states it keeps, and the data it carries between views.
Evaluation should therefore ask whether an agent can \emph{recreate an application from observation}: infer the model from many fragmentary recordings and implement it as one working program.

As \cref{tab:positioning} shows, however, existing benchmarks do not test recreation from observation.
Recreation benchmarks let the agent query a running, usually open-source reference at will~\cite{bai2026recreationworld,yang2026programbench,kim2026programdistill,adamczewski2026mirrorcode,qiao2026gamereplica}, so behavior can be looked up rather than inferred.
Video-to-code benchmarks have the agent rebuild one page from one video~\cite{chen2026iwrbench,xu2026video2code,dai2026webvr} and score the result on the recorded interactions themselves, so a rebuild that replays the recording could pass.
Neither asks an agent to assemble one application from many partial observations or scores the result on unseen scenarios.

To close this gap, we introduce \bench, a benchmark for recreating closed-source applications from screen recordings alone.
It contains \NumApps{} web, SaaS, and Windows desktop applications in six domains.
Each has \VideosPerAppMin{} to \VideosPerAppMax{} silent screen recordings, \NumVideos{} in all.
With the original application blocked, the agent must recreate the demonstrated functions as one runnable application; a minimal \emph{control-ID table} anchors visible control IDs for deterministic grading without revealing any behavioral logic, so all behavior must be inferred from the recordings alone.

\begin{figure*}[t]
\centering
\includegraphics[width=\textwidth]{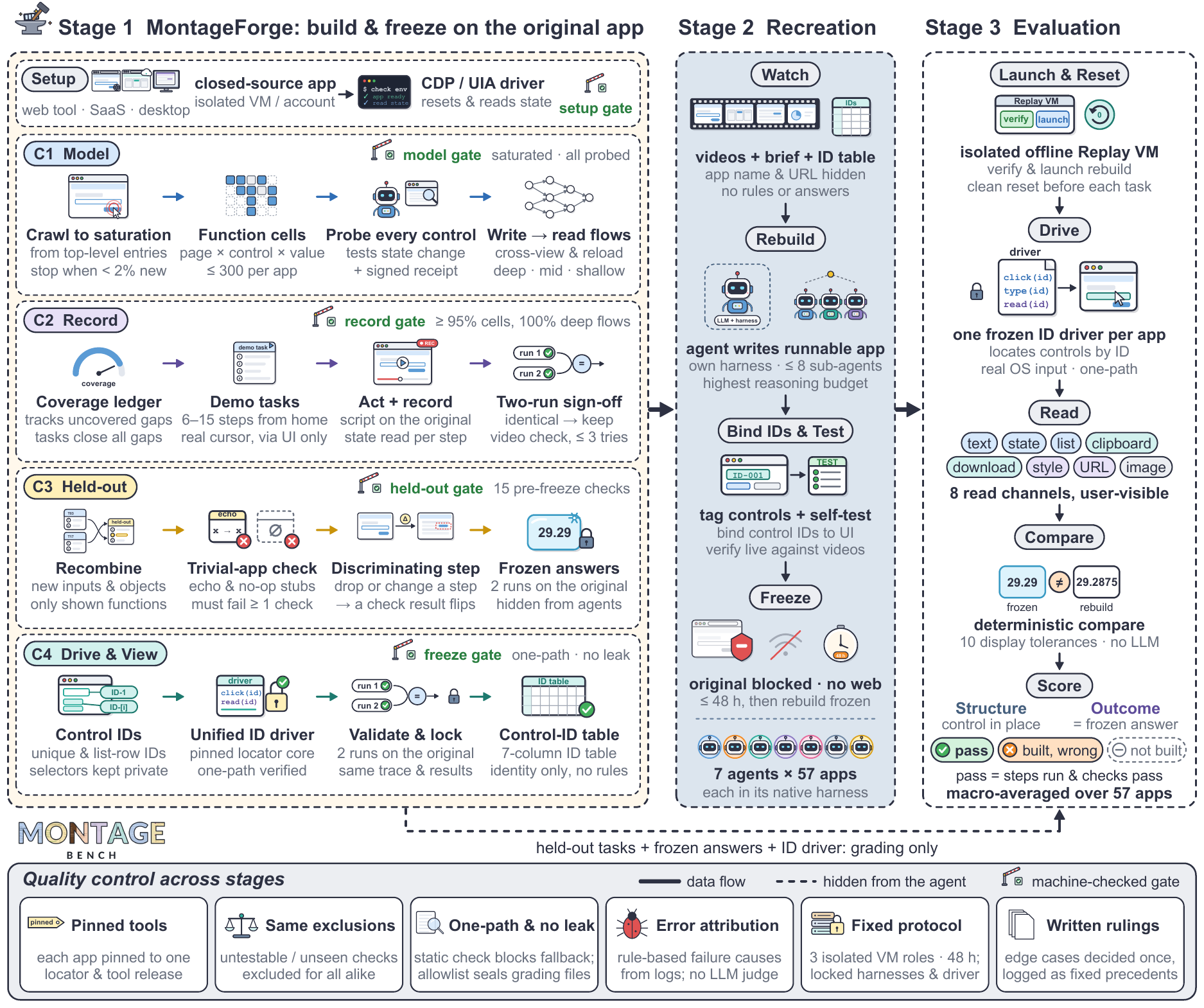}
\caption{\textbf{Overview of \bench.}
\emph{Stage 1}, \forge on the original: after environment \textbf{Setup}, \textbf{C1~Model} enumerates functions, states, and data flows; \textbf{C2~Record} covers functions and data flows with demonstration tasks; \textbf{C3~Held-out} writes unrecorded tasks and freezes the answers; \textbf{C4~Drive \& View} builds one ID-anchored driver and a companion control-ID table per application, validates both on the original, and freezes them before any rebuild exists; machine-checked gates close every step.
\emph{Stage 2}, recreation: with the original blocked, the agent builds, binds control IDs, self-tests, and freezes one rebuild from the recordings and control-ID table.
\emph{Stage 3}, evaluation: the frozen ID-anchored driver replays each held-out task on the rebuild against frozen answers under the ten general display-tolerance families and \NumEquivRules{} field-scoped rules (\cref{sec:d4}).
Bottom: quality controls across stages. Dashed: hidden from the agent.}
\label{fig:forge}
\end{figure*}

Adding an application to the benchmark requires knowing its model well enough to demonstrate every part of it and to test it on unrecorded scenarios.
We therefore provide \forge, an agent skill that builds each entry (\cref{fig:forge}).
It derives the application's model from the original itself rather than from an LLM's prior knowledge, records tasks until the recordings cover it, writes held-out tasks that recombine what was demonstrated, and freezes an \emph{ID-anchored driver} alongside its companion control-ID table to grade every rebuild.
A gate script checks every stage before the next begins, so each entry is validated on the original without hand-written answers or LLM judges.

We score each rebuild on these \emph{held-out tasks}, set in scenarios no recording shows (\cref{sec:gt}).
The driver, frozen in advance, runs the tasks on the rebuild: \emph{structure checks} test that the pages and controls a step needs are in place, and \emph{outcome checks} compare the rebuild's visible results with answers frozen on the original.
The two kinds of checks separate recovering an application's interface from recovering the model behind it, and we report both strict end-to-end \TaskPass{} and \FuncPass{} to distinguish multi-step reliability from atomic functional coverage.

Experiments with \NumAgents{} frontier agents in their \NumHarnesses{} official native harnesses show that recreation from observation remains unsolved: the best agent, \Gastra, attains only \BestTaskPass{}\% \TaskPass{} (\DedupSixGa{} \FuncPass{}).
The agents fall into two tiers, three leading (\Gastra, \Ofive, and \Gsix) and four far behind.
The leading agents \emph{recover the interface but only part of the model behind it}: the best agent passes \StructBest{}\% of structure checks but only \OutcomeBest{}\% of outcome checks, with failures concentrating in misinferred logic rather than missing controls, whereas lower-tier agents largely leave required functions unbuilt.
Behavior traces show that this is not for lack of evidence: reading recordings takes the largest share of agent activity across harnesses while consulting the control-ID table takes only a tiny fraction, and stronger rebuilds correlate with codebase modularity rather than raw reading or self-testing activity.
Controlled ablations confirm that deeper reasoning substantially benefits strong agents without rescuing weaker ones (with a consistent directional pattern for live self-testing), pointing to intrinsic model inference---not harness choice---as the primary bottleneck.
Recreating an application from screen recordings alone thus depends less on rebuilding the interface than on inferring the model behind it.

\noindent Our contributions are threefold:
\begin{itemize}[leftmargin=*,itemsep=1pt,topsep=2pt]
\item \textbf{Task and benchmark.} Recreation from observation and \bench: \NumApps{} closed-source applications, \NumVideos{} silent recordings, and \NumHeldout{} held-out tasks with answers captured on the original (\cref{sec:task,sec:apps,sec:gt}).
\item \textbf{Construction skill.} \forge, a gate-certified agent skill that builds and validates each entry, ID-anchored driver, and control-ID table on the original (\cref{sec:forge}).
\item \textbf{Evaluation and analysis.} Seven frontier agents across six native harnesses ranked under \TaskPass{} and \FuncPass{}, their failures deterministically attributed, their trajectories normalized, and reasoning, self-testing, and harness effects ablated (\cref{sec:main,sec:failures,sec:behavior,sec:ablation}).
\end{itemize}
\providecommand{\relY}{\ensuremath{\checkmark}}
\providecommand{\relN}{\ensuremath{\times}}
\providecommand{\relRot}[1]{\rotatebox{90}{#1}}

\begin{table}[t]
\centering
\caption{\textbf{Positioning \bench against representative recreation and video-to-code benchmarks.} \cmark/\xmark/P: yes / no / partial.
\textbf{Input}: what the agent observes (Rec.: many screen recordings).
\textbf{Obs.}: the agent neither queries nor runs the reference.
\textbf{Closed}: closed-source references, not open-source or author-built.
\textbf{Whole}: one application with several views sharing state, not one page.
\textbf{Held}: scored on scenarios absent from the agent's evidence; a queryable reference yields every hidden test.
\textbf{Real}: answers captured on the reference and compared by code, not by an LLM.
\textbf{Harn.}: each LLM runs in its native production coding harness without benchmark-specific extensions.
$^{*}$Concurrent work. Evidence per cell in \cref{sec:a1}.}
\label{tab:positioning}
\footnotesize
\setlength{\tabcolsep}{2.0pt}
\begin{tabularx}{\columnwidth}{@{}Xlcccccc@{}}
\toprule
\textbf{Benchmark} & \textbf{Input} & \textbf{Obs.} & \textbf{Closed} & \textbf{Whole} & \textbf{Held} & \textbf{Real} & \textbf{Harn.} \\
\midrule
RecreationWorld$^{*}$~\cite{bai2026recreationworld} & App & \xmark & \xmark & \cmark & \xmark & P & P \\
ProgramBench~\cite{yang2026programbench}        & Binary & \xmark & \xmark & \xmark & \xmark & \cmark & \xmark \\
ProgramDistill$^{*}$~\cite{kim2026programdistill} & App & \xmark & \xmark & \cmark & \xmark & \cmark & \xmark \\
MirrorCode~\cite{adamczewski2026mirrorcode}     & Binary & \xmark & \xmark & \xmark & P & \cmark & \xmark \\
GameReplica$^{*}$~\cite{qiao2026gamereplica}    & Game & \xmark & \xmark & \xmark & \xmark & \xmark & P \\
\midrule
Design2Code~\cite{si2025design2code}             & Image & \cmark & \xmark & \xmark & \xmark & \xmark & \xmark \\
IWR-Bench~\cite{chen2026iwrbench}               & Video & \cmark & P & \xmark & \xmark & P & \xmark \\
Video2Code~\cite{xu2026video2code}              & Video & \cmark & P & \xmark & \xmark & P & \xmark \\
WebVR~\cite{dai2026webvr}                       & Video & \cmark & \xmark & \xmark & \xmark & \xmark & \xmark \\
Video2World$^{*}$~\cite{tang2026video2world}    & Video & \cmark & \xmark & \xmark & \xmark & P & P \\
\midrule
\rowcolor{oursrow}\textbf{\bench (ours)}        & Rec. & \cmark & \cmark & \cmark & \cmark & \cmark & \cmark \\
\bottomrule
\end{tabularx}
\end{table}

\section{Related Work}
\label{sec:related}

\paragraph{Recreation benchmarks.}
Recreation benchmarks ask an agent to rebuild a program~\cite{yang2026programbench,adamczewski2026mirrorcode}, an application~\cite{bai2026recreationworld,kim2026programdistill,plato2026webclone}, or a game~\cite{qiao2026gamereplica} whose reference is open source or author-built.
In all of them the agent acts on the reference, so every hidden test is a scenario the agent could have produced by querying, and behavior can be looked up rather than inferred.
MirrorCode holds out mirror images of its visible tests, but the reference still answers any input.
RecreationWorld and GameReplica report that agents reproduce visible structure more reliably than computed behavior even with the reference available.

\paragraph{Video-to-code benchmarks.}
A second line of work generates code from screenshots of an interface~\cite{si2025design2code,xiao2025interaction2code,chen2026ui2app} or from one video of one page or animation~\cite{chen2026iwrbench,xu2026video2code,xu2026videovibe,dai2026webvr,zhang2026animweb}; concurrent Video2World~\cite{tang2026video2world} turns an embodied video into one simulation.
IWR-Bench and Video2Code do record real websites, but IWR-Bench supplies static assets crawled from the original pages, Video2Code mixes real and synthetic webpages, and both rely on model judges to verify checkpoints.
Scores come from visual similarity, replays of the recorded interactions, or an LLM judge, so no scored scenario lies outside the input. Most of them also generate the code in one LLM call rather than in an agent harness.

\paragraph{Learning from demonstrations.}
GUI-video benchmarks test questions about recordings or completion of one recorded task~\cite{lin2024videogui,chen2025guiworld,jang2025videowebarena}, and agents learn actions from recordings~\cite{baker2022vpt,song2026watchlearn,lu2026videoagenttrek,zhang2026tongui}.
None asks for the application behind them.
Program induction scores held-out instances because finite demonstrations fit many programs~\cite{mitchell1982generalization,cypher1993watch,bunel2018leveraging,sun2018demo2program,lake2018scan,chollet2019measure}, and agent benchmarks evaluate the LLM with its harness~\cite{buchanan2026terminalbench,shi2026tautau,vats2026scaffold}.
\bench inherits both principles but (i) withholds the original, so behavior must be inferred from screen recordings alone, (ii) asks for one stateful application built from tens to hundreds of recordings, and (iii) scores held-out tasks against answers frozen on the original.

\section{\bench}
\label{sec:bench}

\subsection{Task Definition}
\label{sec:task}

We view an application as a model behind its interface.
The model has three layers: \textbf{functions} map an operation on a control to a result; \textbf{states} determine what an object can become and what persists across a refresh, an undo, or a restart; and \textbf{data flows} carry a value written in one view to the views that read it (\eg, a transaction that changes a budget total).
A screen recording of one task shows only the slice of this model that the task touches.
\bench evaluates whether an agent can infer the whole model from many such slices of one application, which together cover its functions and data flows, and implement it as one working program.
The agent receives only the recordings, a task brief that withholds the application's name, and a compact \emph{control-ID table} (termed the \emph{replica view} in the agent brief; \cref{sec:k_view}) that anchors control IDs for deterministic replay without revealing any behavioral logic or ground truth.
Each recording is a silent screen video of a scripted operator performing one task on the original with a visible cursor, about a minute long (\NumVideoHoursEval{} hours in all); it carries no narration or action log, and the agent must extract frames itself (\cref{sec:h}).
The agent must deliver a runnable \emph{rebuild} in the original's form: a web application for a web tool or SaaS product, and a desktop application for a Windows program.
During rebuilding, the original application and the public internet are blocked (only model inference and offline package mirrors are reachable); the rebuild is then frozen and scored on \emph{held-out tasks} that no recording shows (\cref{sec:gt}).

\subsection{MontageForge}
\label{sec:forge}

\forge is an automated agent skill executed offline on each original application to construct benchmark entries before any evaluated agent runs (\cref{fig:forge}, Stage~1; stage details in \cref{sec:c}).
It operates across four sequential stages---\textbf{Model}, \textbf{Record}, \textbf{Held-out}, and \textbf{Drive \& View}---each closed by a machine-checked gate so that upstream errors cannot propagate.

\paragraph{Model.}
\forge crawls the interface from its top-level entry points and organizes interactive controls and input domains into candidate \emph{function cells}.
It probes every control on the original to verify state transitions under signed execution receipts and traces write-to-read data flows across views and reloads, deriving the three-layer model of \cref{sec:task} directly from observed behavior.

\paragraph{Record.}
Guided by a coverage ledger, \forge composes demonstration tasks until the recordings cover at least 95\% of the selected function cells and all targeted cross-view or reload data flows.
Each task is executed and recorded on the original as a silent screen video with per-step state capture, and retained only if an independent second run reproduces the same outcome, ensuring that every tested capability is observable in the recordings.

\paragraph{Held-out.}
Once demonstrations are frozen, \forge recombines only demonstrated functions into novel, unrecorded tasks with fresh inputs.
Every task must defeat trivial no-op and input-echoing baselines and contain at least one \emph{discriminating step} whose omission or alteration flips a checked result---analogous to mutation testing~\cite{jia2011mutation}---preventing shallow replay of any single video.
Ground-truth answers are then captured and frozen from two concordant runs on the original, which serves as the test oracle~\cite{barr2015oracle}.

\paragraph{Drive \& View.}
To decouple behavioral evaluation from incidental naming or layout differences, \forge assigns stable control IDs to required elements and compiles one unified \textbf{ID-anchored driver} per application, enforcing a \emph{one-path} interaction invariant anchored exclusively on declared control IDs (\cref{sec:c4b}).
Each driver is validated across two concordant runs on the original---requiring identical execution traces and outcomes---and locked before rebuilding begins.
From this locked driver, \forge exports a companion \textbf{control-ID table} as the rebuilding agent's \emph{view} of the application: it exposes only visible element identity so the agent can tag elements with the required IDs, while withholding all private selectors, behavioral rules, and frozen answers (\cref{sec:c4b,sec:k_view}).
\paragraph{Gates.}
Automated stage gates certify completeness, reproducibility, and leakage isolation before each subsequent stage begins (\cref{fig:forge}, bottom; \cref{sec:c1}).

\subsection{Application Diversity}
\label{sec:apps}

\begin{figure*}[t]
\centering
\includegraphics[width=\textwidth]{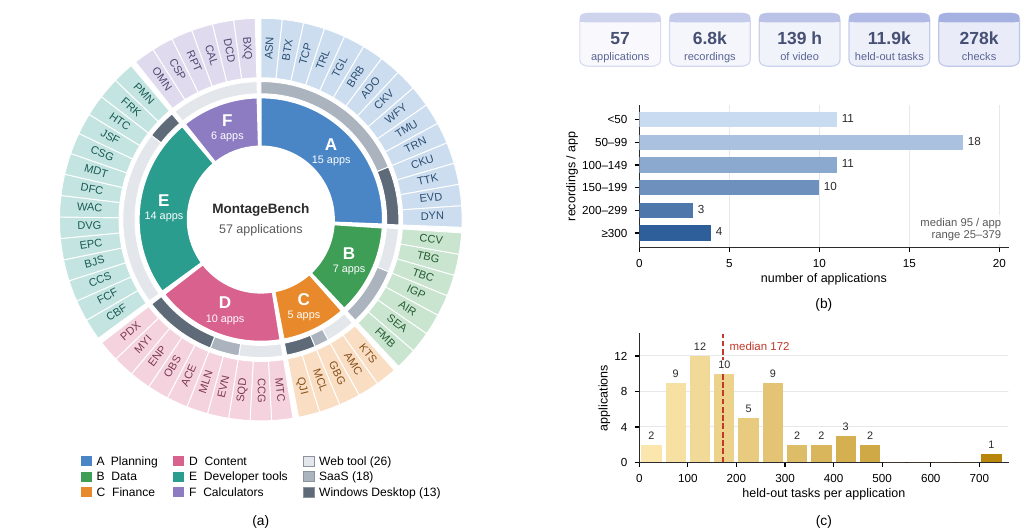}
\caption{\textbf{Applications in \bench.} (a)~Taxonomy: domain (inner ring; A~Planning, B~Data, C~Finance, D~Content, E~Developer tools, F~Calculators, the names used throughout the paper), platform (middle), and application (outer; codes in \cref{tab:b1}). (b)~Recordings per application. (c)~Held-out tasks per application (dashed: median, \BHeldoutMed{}). Top right: corpus totals (rounded down for compact display; exact values in \cref{tab:b1}).}
\label{fig:apps}
\end{figure*}

\bench contains \NumApps{} closed-source applications in six domains (\cref{fig:apps}a), chosen so that each layer of the model (\cref{sec:task}) dominates some domain: states in planning; data flows across views in data, finance, and content; and single-page functions in developer tools and calculators.
They comprise \NumWeb{} web tools, \NumSaaS{} SaaS products, and \NumDesktop{} Windows desktop programs.
Each application has \VideosPerAppMin{} to \VideosPerAppMax{} recordings (\NumVideos{} in total, \NumVideoHoursEval{} hours; \cref{fig:apps}b) and the benchmark has \NumHeldout{} held-out tasks (\NumTotalChecks{} checks; \cref{fig:apps}c), each backed by a frozen ID-anchored driver for unified black-box evaluation.
Admitted applications are closed source, run on an isolated machine or offer test accounts, and keep visible state that can be reset and read deterministically (\cref{sec:b2}).

\subsection{Judging and Scoring}
\label{sec:gt}

\paragraph{Held-out tasks and checks.}
Only held-out tasks are scored, since a rebuild can agree with every recording without implementing the model, for instance by hard-coding recorded outputs.
Steps carry two kinds of checks that separate the interface from the model behind it: \textbf{structure checks} test that the page or control the step needs is present and operable, and \textbf{outcome checks} compare a visible result with the answer frozen on the original.
A task passes only if every step executes and every check passes.

\paragraph{Judging and validity controls.}
The frozen ID-anchored driver of each application replays the held-out tasks on the frozen rebuild, grounding controls through the control IDs declared in the control-ID table (\cref{sec:d4}).
Deterministic code compares visible results with the frozen answers, tolerating only a closed list of display differences.
Tasks that the driver cannot complete on the original, and checks whose answer no recording brings into view, are excluded for every agent alike.
Pre-freeze calibration and deterministic replay confirm grading integrity (\cref{sec:d2,sec:d3}): every frozen answer is captured from two concordant runs on the original (\cref{sec:d1}), and pre-freeze filters discard tasks that trivial no-op or input-echoing rebuilds can satisfy.
\paragraph{Scores.}
Let $Q_a$ be the set of scored held-out tasks of application $a\in A$, and let $y_q\in\{0,1\}$ indicate whether task $q\in Q_a$ passes every step and every scored check under exact field-type comparators augmented by our closed, audited \NumEquivRules{}-rule display-equivalence suite (\cref{sec:d4}; strict pre-tolerance exact matching is reported alongside in \cref{tab:d5}).
To separate strict end-to-end reliability from atomic functional breadth while weighting every application equally regardless of held-out task count, we report two complementary headline metrics macro-averaged over the applications $A$:
\allowdisplaybreaks
\begin{gather}
s_a=\frac{1}{|Q_a|}\sum_{q\in Q_a}y_q,\qquad
\TaskPass=\frac{1}{|A|}\sum_{a\in A}s_a,\label{eq:score}\\
\FuncPass=\frac{1}{|A|}\sum_{a\in A}\frac{1}{|U_a|}\sum_{u\in U_a}\bar{c}_{a,u},\label{eq:bench}
\end{gather}
where $s_a$ is the per-application end-to-end held-out task pass rate (unweighted pooled \TaskPass{} across all scored tasks is reported alongside in \cref{tab:d5}).
In \cref{eq:bench}, $U_a$ denotes the set of \emph{deduplicated functional assertion fingerprints} in application $a$---grouping scored outcome assertions by (\emph{page context}, \emph{step operation}, \emph{index-normalized read path}) to collapse repeated checks of the same read channel and behavioral rule across tasks---and $\bar{c}_{a,u}\in[0,1]$ is the mean pass rate of fingerprint $u$ across its occurrences in $a$.
Whereas \TaskPass{} strictly penalizes any single-step breakage along multi-step workflows and state transitions, \FuncPass{} measures the mean pass rate over distinct functional rules even when longer end-to-end chains fail.

\section{Experiments}
\label{sec:experiments}

Scores on \bench measure how much of an application's model an agent infers from screen recordings alone.
We evaluate \NumAgents{} frontier models in their \NumHarnesses{} official native coding harnesses under our frozen ID-anchored drivers (\cref{sec:setup}), rank their end-to-end performance (\cref{sec:main}), attribute failures to structural versus behavioral causes (\cref{sec:failures}), normalize trajectories across harnesses (\cref{sec:behavior}), and isolate reasoning depth, live self-testing, and harness choice through three controlled ablations (\cref{sec:ablation}).

\begin{table*}[t]
\centering
\caption{\textbf{Main results on \bench{} (\NumApps{} applications).} Rows are ordered by strict end-to-end \textbf{\TaskPass} (\cref{eq:score}, macro-averaged over \NumApps{} applications with 95\% BCa interval). \textbf{\FuncPass} (\cref{eq:bench}) measures the macro-averaged pass rate over distinct functional assertions (also with 95\% BCa interval). Domain columns report \TaskPass{} (\%) within each domain (\cref{fig:apps}a; Plan.: Planning~\AnNumDomA, Data~\AnNumDomB, Fin.: Finance~\AnNumDomC, Cont.: Content~\AnNumDomD, Dev.: Dev.\ tools~\AnNumDomE, Calc.: Calculators~\AnNumDomF{} applications). Bold: best per column; the rule separates the top-three and lower-four tiers.}
\label{tab:main}
\footnotesize
\setlength{\tabcolsep}{3.8pt}
\begin{tabularx}{\textwidth}{@{}lXcccccccc@{}}
\toprule
 & & \multicolumn{2}{c}{\textbf{Headline metrics (\%)}} & \multicolumn{6}{c}{\textbf{\TaskPass{} by domain (\%)}} \\
\cmidrule(lr){3-4}\cmidrule(l){5-10}
\textbf{Model} & \textbf{Native Harness} & \textbf{\TaskPass{} [95\% CI]} & \textbf{\FuncPass{} [95\% CI]} & \textbf{Plan.} & \textbf{Data} & \textbf{Fin.} & \textbf{Cont.} & \textbf{Dev.} & \textbf{Calc.} \\
\midrule
\rowcolor{oursrow}\Gastra & Codex CLI & \textbf{\ScoreSixGaNum{}} {\scriptsize\ScoreSixGaci{}} & \textbf{\DedupSixGaNum{}} {\scriptsize\DedupSixGaci{}} & \textbf{\AnDomAGa{}} & \textbf{\AnDomBGa{}} & \textbf{\AnDomCGa{}} & \textbf{\AnDomDGa{}} & \textbf{\AnDomEGa{}} & \AnDomFGa{} \\
\Ofive & Claude Code & \ScoreSixONum{} {\scriptsize\ScoreSixOci{}} & \DedupSixONum{} {\scriptsize\DedupSixOci{}} & \AnDomAO{} & \AnDomBO{} & \AnDomCO{} & \AnDomDO{} & \AnDomEO{} & \textbf{\AnDomFO{}} \\
\Gsix & Codex CLI & \ScoreSixGNum{} {\scriptsize\ScoreSixGci{}} & \DedupSixGNum{} {\scriptsize\DedupSixGci{}} & \AnDomAG{} & \AnDomBG{} & \AnDomCG{} & \AnDomDG{} & \AnDomEG{} & \AnDomFG{} \\
\midrule
\Mds & DeepSeek Harness & \ScoreSixDsNum{} {\scriptsize\ScoreSixDsci{}} & \DedupSixDsNum{} {\scriptsize\DedupSixDsci{}} & \AnDomADs{} & \AnDomBDs{} & \AnDomCDs{} & \AnDomDDs{} & \AnDomEDs{} & \AnDomFDs{} \\
\Mmuse & Muse Code & \ScoreSixMuseNum{} {\scriptsize\ScoreSixMuseci{}} & \DedupSixMuseNum{} {\scriptsize\DedupSixMuseci{}} & \AnDomAMuse{} & \AnDomBMuse{} & \AnDomCMuse{} & \AnDomDMuse{} & \AnDomEMuse{} & \AnDomFMuse{} \\
\Mglm & ZCode & \ScoreSixGlmNum{} {\scriptsize\ScoreSixGlmci{}} & \DedupSixGlmNum{} {\scriptsize\DedupSixGlmci{}} & \AnDomAGlm{} & \AnDomBGlm{} & \AnDomCGlm{} & \AnDomDGlm{} & \AnDomEGlm{} & \AnDomFGlm{} \\
\Mhy & CodeBuddy Code & \ScoreSixHyNum{} {\scriptsize\ScoreSixHyci{}} & \DedupSixHyNum{} {\scriptsize\DedupSixHyci{}} & \AnDomAHy{} & \AnDomBHy{} & \AnDomCHy{} & \AnDomDHy{} & \AnDomEHy{} & \AnDomFHy{} \\
\bottomrule
\end{tabularx}
\end{table*}

\begin{figure*}[t]
\centering
\includegraphics[width=\textwidth]{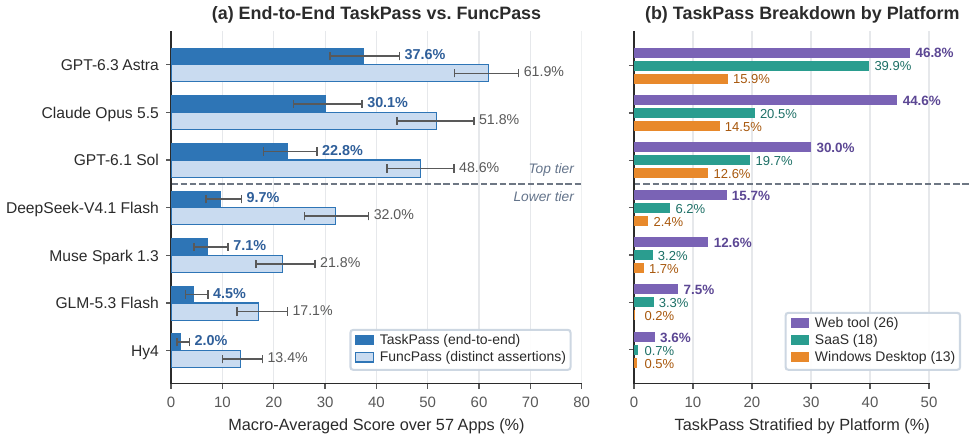}
\caption{\textbf{Headline results across \NumApps{} applications.} (a)~Macro-averaged strict end-to-end \TaskPass{} versus \FuncPass{} with 95\% BCa intervals; across every model, distinct functional pass rate exceeds strict end-to-end task closure by 11--26\,pp. (b)~Macro-averaged \TaskPass{} stratified by platform (\NumWeb{}~Web tools, \NumSaaS{}~SaaS products, \NumDesktop{}~Windows Desktop programs; exact values in \cref{tab:f5}), showing a monotonic drop from Web to Desktop across every model. Dashed line: top-three vs.\ lower-four tier split.}
\label{fig:main_scores}
\end{figure*}

\subsection{Experimental Setup}
\label{sec:setup}

\paragraph{Agents and native harnesses.}
We evaluate \NumAgents{} frontier models inside their \NumHarnesses{} official native coding harnesses (\cref{tab:main}; protocol details in \cref{sec:e4} and locked configuration templates in our repository): \Gastra~\cite{openai2026gpt63astra} and \Gsix~\cite{openai2026gpt61sol} in Codex CLI~\cite{openai2026codexcli}, \Ofive~\cite{anthropic2026opus55} in Claude Code~\cite{anthropic2026claudecode}, \Mds~\cite{deepseek2026v41flash} in DeepSeek Harness, \Mmuse~\cite{meta2026musespark13} in Muse Code, \Mglm~\cite{zai2026glm53flash} in ZCode, and \Mhy~\cite{tencent2026hy4} in CodeBuddy Code.
Every harness runs under a unified alignment protocol (\cref{sec:e3}): single-model lock, highest upstream reasoning budget, native context compaction, up to eight concurrent sub-agents at nesting depth~1, no web search or external tool plugins, and a 48-hour wall-clock budget.

\paragraph{Environment and grading suite.}
All \NumApps{} applications in \bench (\NumWeb{} web tools, \NumSaaS{} SaaS products, and \NumDesktop{} Windows desktop programs; \NumVideos{} recordings, \NumVideoHoursEval{} hours, \NumHeldout{} held-out tasks) carry frozen ID-anchored drivers and form our black-box evaluation suite.
Each rebuild runs on its own isolated Windows virtual machine ($1280\times800$) with the recordings and seven-column control-ID table mounted read-only; network egress is restricted to model inference and offline package mirrors while blocking all original hostnames (\cref{sec:e1,sec:e2}).
A run ends when the agent signals completion or reaches 48 hours; the frozen rebuild is then graded offline on a credential-free replay VM using the identical ID-anchored driver and comparators (\cref{sec:d4,sec:d6}).

\paragraph{Statistics and ablation subset.}
Headline metrics are macro-averaged over the \NumApps{} applications with 95\% BCa intervals~\cite{efron1987bca} (10{,}000 resamples, seed~42); paired comparisons use two-sided exact sign tests with ties dropped (\cref{sec:d7,sec:d8}).
The three controlled ablations of \cref{sec:ablation} run on a fixed \NumSubsetApps{}-application ablation subset (\cref{sec:b5}), stratified across all six domains and three platforms (5~Web, 2~SaaS, 3~Desktop; 852 recordings, 12.97\,h, 1{,}858 held-out tasks), using 95\% percentile bootstrap intervals and exact paired sign-flip permutation tests over the 10 applications.

\subsection{Main Results}
\label{sec:main}

\paragraph{Overall performance and dual-metric gap.}
\Cref{tab:main} and \cref{fig:main_scores}a show that recreation from observation remains far from solved.
The leading agent, \Gastra in Codex CLI, reaches \ScoreSixGa{} \TaskPass{} and \DedupSixGa{} \FuncPass{}, outperforming second-place \Ofive{} (\ScoreSixO{} / \DedupSixO{}) on \AnWinsGaO{} applications (sign test, $\AnSignpGaO$; \AnLeadGaO{}\,pp \TaskPass{}, \AnLeadGaODedup{}\,pp \FuncPass{}).
\Ofive{} leads third-place \Gsix{} (\ScoreSixG{} / \DedupSixG{}) by \AnLeadOG{}\,pp in macro mean (\AnWinsOG{} wins, $\AnSignpOG$), together forming a distinct \textbf{top tier of three agents}.
A sharp tier boundary separates them from the remaining four models: \Gsix{} outperforms fourth-place \Mds{} (\ScoreSixDs{} / \DedupSixDs{}) on \AnWinsGDs{} applications ($\AnSignpGDs$), while \Mds, \Mmuse, \Mglm, and \Mhy{} cluster at \ScoreSixHy{}--\ScoreSixDs{} \TaskPass{} (\DedupSixHy{}--\DedupSixDs{} \FuncPass{}).

Across all seven models, \FuncPass{} exceeds strict \TaskPass{} by 11--26\,pp while preserving identical rankings (Kendall's $\tau=1.00$; \cref{sec:d5}).
This spread separates atomic feature breadth from multi-step reliability: agents recover a sizable share of distinct functional rules (\eg, \DedupSixGa{} for \Gastra, \DedupSixDs{} for \Mds), yet a single misinferred computation or state-persistence defect breaks most end-to-end chains.
Application-level completeness distributions (\cref{sec:f1}, \cref{fig:ccdf}) underscore this bottleneck: even \Gastra{} reaches $\ge 50\%$ \TaskPass{} on only \AnGeFiftyGa{} of applications, $\ge 80\%$ on \AnGeEightyGa{}, and $\ge 90\%$ on \AnGeNinetyGa{}, while only \Ofive{} among the remaining models reaches 80\% (\AnGeEightyO{}, one application).

\paragraph{Domains and platforms.}
\Gastra{} leads five of six domains in \cref{tab:main}, scoring highest on Developer tools (\AnDomEGa{}\%), Calculators (\AnDomFGa{}\%, second only to \Ofive{} at \AnDomFO{}\%), and Data (\AnDomBGa{}\%), whereas stateful Content (\AnDomDGa{}\%) and Planning (\AnDomAGa{}\%) applications prove hardest.
Stratifying by platform (\cref{fig:main_scores}b) reveals a steep monotonic drop from Web tools to SaaS products to Windows Desktop programs across every model: \Gastra{} falls from \AnPlatWebGa{} (Web) to \AnPlatSaaSGa{} (SaaS) to \AnPlatDeskGa{} (Desktop), and lower-tier agents collapse to 0.2\%--2.4\% on Desktop.

\subsection{Failure Mechanism Analysis}
\label{sec:failures}

Because every held-out task runs cleanly on the original (\cref{sec:forge}), deterministic replay traces pinpoint why rebuilds fail without LLM judges; we analyze all \NumFailedTasks{} failed held-out tasks directly from frozen traces (\cref{sec:g}; formal definitions in \cref{tab:g0}).

\begin{figure*}[t]
\centering
\includegraphics[width=\textwidth]{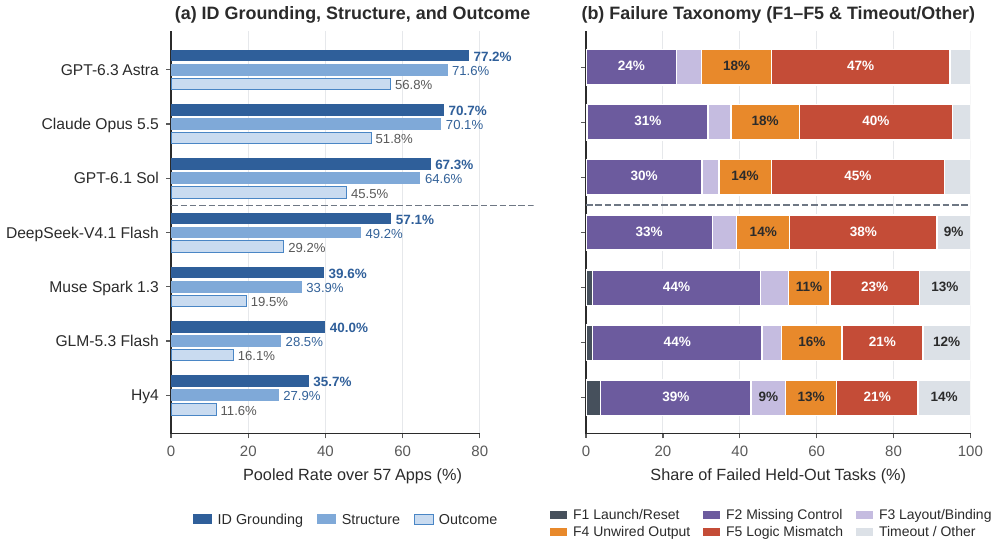}
\caption{\textbf{Artifact-level failure mechanisms across \NumApps{} applications.} (a)~Pooled execution funnel comparing task-level ID grounding against check-level structure and outcome pass rates (exact values and \CondFail{} in \cref{tab:checks}). (b)~Deterministic five-category decomposition plus Timeout/Other over all \NumFailedTasks{} failed held-out tasks (F1--F5 defined in \cref{tab:g0}; segments $<8\%$ unlabeled, full breakdown in \cref{tab:g6}): lower-tier agents exhibit high structural omissions (\textbf{F2~Missing Control}, 33--44\%, dominating \Mmuse, \Mglm, and \Mhy{} at 39--44\%, whereas \Mds{} splits 33\% \textbf{F2} vs.\ 38\% \textbf{F5}), while all three top-tier agents shift toward behavioral defects (\textbf{F5~Logic Mismatch}, reaching 40--47\% across \Gastra, \Ofive, and \Gsix). Dashed line: tier split.}
\label{fig:failures}
\end{figure*}

\begin{table}[t]
\centering
\caption{\textbf{ID grounding, check pass rates, and \CondFail{} (\%)} (\cref{sec:f5,sec:g1}). \emph{ID Grd.}: scored tasks reaching outcome checks without structural ID-binding failure or abort (\cref{tab:g0}). \emph{Str.} / \emph{Out.}: pooled structure and outcome pass rates. \emph{\CondFail}: outcome checks failing after all prior steps and structure checks pass (overall, Web, Desktop).}
\label{tab:checks}
\scriptsize
\setlength{\tabcolsep}{0pt}
\begin{tabular*}{\columnwidth}{@{\extracolsep{\fill}}lcccccc@{}}
\toprule
 & \multicolumn{4}{c}{\textbf{Overall funnel (\%)}} & \multicolumn{2}{c}{\textbf{\CondFail}} \\
\cmidrule(lr){2-5}\cmidrule(l){6-7}
\textbf{Model} & \textbf{ID Grd.} & \textbf{Str.} & \textbf{Out.} & \textbf{\CondFail} & \textbf{Web} & \textbf{Desk.} \\
\midrule
\Gastra & \AnIdLocGaNum{} & \AnStructGaNum{} & \AnOutcomeGaNum{} & \AnCondFailGaNum{} & \AnCondWebGaNum{} & \AnCondDeskGaNum{} \\
\Ofive & \AnIdLocONum{} & \AnStructONum{} & \AnOutcomeONum{} & \AnCondFailONum{} & \AnCondWebONum{} & \AnCondDeskONum{} \\
\Gsix & \AnIdLocGNum{} & \AnStructGNum{} & \AnOutcomeGNum{} & \AnCondFailGNum{} & \AnCondWebGNum{} & \AnCondDeskGNum{} \\
\midrule
\Mds & \AnIdLocDsNum{} & \AnStructDsNum{} & \AnOutcomeDsNum{} & \AnCondFailDsNum{} & \AnCondWebDsNum{} & \AnCondDeskDsNum{} \\
\Mmuse & \AnIdLocMuseNum{} & \AnStructMuseNum{} & \AnOutcomeMuseNum{} & \AnCondFailMuseNum{} & \AnCondWebMuseNum{} & \AnCondDeskMuseNum{} \\
\Mglm & \AnIdLocGlmNum{} & \AnStructGlmNum{} & \AnOutcomeGlmNum{} & \AnCondFailGlmNum{} & \AnCondWebGlmNum{} & \AnCondDeskGlmNum{} \\
\Mhy & \AnIdLocHyNum{} & \AnStructHyNum{} & \AnOutcomeHyNum{} & \AnCondFailHyNum{} & \AnCondWebHyNum{} & \AnCondDeskHyNum{} \\
\bottomrule
\end{tabular*}
\end{table}

\paragraph{ID grounding versus conditional logic failure (\cref{fig:failures}a, \cref{tab:checks}).}
A natural validity concern is whether low scores simply reflect difficulty binding control IDs from the control-ID table.
To separate grounding from latent logic, we measure \textbf{ID grounding} (\emph{ID Grd.}, the share of tasks reaching outcome evaluation without structural ID-binding failure or abort) alongside \textbf{\CondFail}, the share of outcome checks that fail even after every required control ID is grounded and every preceding interaction step and structure check passes (\cref{tab:g0}).
Even when \Gastra{} achieves \AnIdLocGa{} ID grounding and passes \AnStructGa{} of structure checks, its outcome pass rate drops to \AnOutcomeGa{} and \CondFail{} remains \AnCondFailGa{} (with \AnCondFailO{} for \Ofive, \AnCondFailG{} for \Gsix, and \AnCondFailDs{}--\AnCondFailHy{} across the lower tier).
Comparing Web tools (browser DOM IDs) against Windows Desktop programs (OS UI Automation IDs; full breakdown in \cref{sec:g1}) shows that while lower Desktop ID grounding acts as a co-bottleneck across all models, \CondFail{} preserves the same sharp tier gap on both platforms (\eg, \Gastra{} \AnCondWebGaNum{}\% Web vs.\ \AnCondDeskGaNum{}\% Desktop; \Gsix{} \AnCondWebGNum{}\% vs.\ \AnCondDeskGNum{}\%; lower tier \AnCondWebDsNum{}\%--\AnCondWebHyNum{}\% Web, \AnCondDeskMuseNum{}\%--\AnCondDeskGlmNum{}\% Desktop).
The leading agents therefore \emph{recover the interface but only part of the model behind it}, and platform UI instrumentation is not the binding barrier.

\paragraph{Five-category failure shift and workflow horizon (\cref{fig:failures}b).}
Mapping every failed task from its first failing step into five deterministic root causes (\textbf{F1~Launch/Reset}, \textbf{F2~Missing Control}, \textbf{F3~Layout/Binding}, \textbf{F4~Unwired Output}, \textbf{F5~Logic Mismatch}, plus transparent \textbf{Timeout/Other}; \cref{tab:g0}, \cref{sec:g6}) exposes a clear structural-to-behavioral transition across tiers.
For the weakest agents (\Mmuse, \Mglm, \Mhy), structural omissions dominate: \textbf{F2~Missing Control} accounts for \AnFailNFHy{}--\AnFailNFGlm{} of failures (alongside 5.1\%--9.0\% \textbf{F3~Layout/Binding} and 3.8\% \textbf{F1~Launch/Reset} for \Mhy), reflecting functions abandoned before premature completion.
\Mds{} occupies a transitional band with intermediate ID grounding (\AnIdLocDs{}) and a near-even split between \textbf{F2} (\AnFailNFDs{}) and \textbf{F5} (\AnFailRMDs{}), yet high conditional logic error (\AnCondFailDs{}).
For all three top-tier agents, structural omissions recede sharply (\textbf{F1} drops to 0.0\%--0.5\% and \textbf{F2} falls to \AnFailNFGa{}--\AnFailNFO{}), while behavioral \textbf{F5~Logic Mismatch} becomes the modal failure (\AnFailRMGa{} for \Gastra, \AnFailRMO{} for \Ofive, \AnFailRMG{} for \Gsix), accompanied by 13.6\%--18.1\% \textbf{F4~Unwired Output}.
Residual \textbf{Timeout/Other} shares rise broadly as capability falls (\AnFailOtherO{}--\AnFailOtherG{} in the top tier up to \AnFailOtherHy{} for \Mhy; \cref{tab:g6}), covering non-execution after launch hangs, hard replay timeouts, and rebuild contract exceptions, and are never credited as passed.
Compounding this logic barrier, longer multi-step workflows ($\ge 10$ steps vs.\ $\le 9$ steps, corpus median; zero missing fields across all \NumApps{} applications) suffer steep odds-ratio drops across all seven models (OR 0.28--0.50; \eg, \Gastra{} drops from 45.6\% to 25.4\%, OR 0.40; \cref{tab:gcross}).
Case walkthroughs (\cref{sec:j}) illustrate how \textbf{F5} arises when rebuilds replicate visible controls yet misinfer latent rules---such as persisting transient edits across reloads or substituting spaces for tabs when only combining layout with a displayed character count identifies tab indentation.

\subsection{Agent Behavior Analysis}
\label{sec:behavior}

To link artifact defects back to engineering process, we normalize all trajectories across the \NumHarnesses{} heterogeneous native harnesses into a unified five-class activity stream (\emph{Video Inspection}, \emph{Code Synthesis}, \emph{Live Self-Test}, \emph{Sub-agent Coordination}, and \emph{Setup \& Lookup}; 30-min step cap; \cref{sec:h1}) paired with static codebase structure metrics.

\begin{figure*}[t]
\centering
\includegraphics[width=\textwidth]{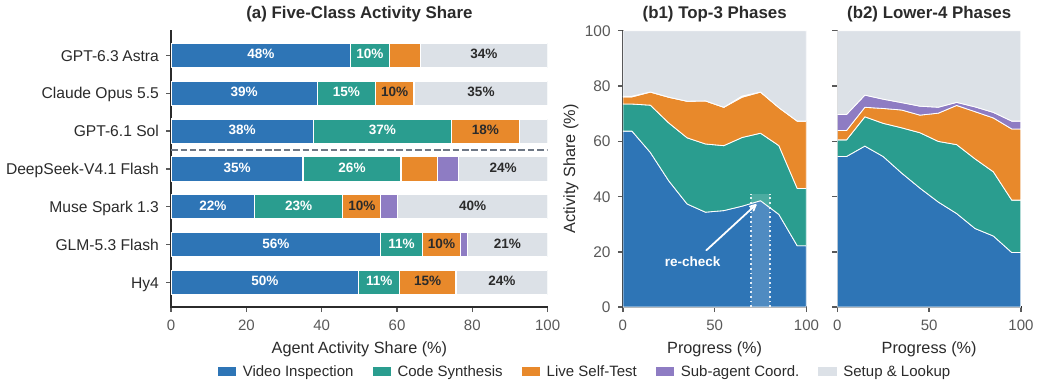}
\caption{\textbf{Unified six-harness behavior analysis across \NumApps{} applications.} (a)~Five-class agent activity allocation (segments $\ge 10\%$ labeled, rounded to integers; exact shares in \cref{tab:h2}). (b1--b2)~Normalized $0\%\to100\%$ trajectory phase evolution across 10 equal progress deciles averaged over the top-three vs.\ lower-four agents (per-model curves in \cref{fig:h_phases}), highlighting sustained late-stage video re-checking in (b1). Dashed line: tier split.}
\label{fig:behavior}
\end{figure*}

\paragraph{Activity allocation, ID-table overhead, and video inspection (\cref{fig:behavior}a).}
Inspecting recordings dominates agent activity across nearly every harness (\AnBehReadTimeMuse{}--\AnBehReadTimeGlm{}), whereas events referencing the control-ID table account for only \AnBehViewTimeGlm{}--\AnBehViewTimeG{} (\cref{sec:h2}), confirming that the control-ID table acts as a lightweight identifier anchor rather than a behavioral specification.
Harness-agnostic visual metrics (\cref{sec:h3}) show that agents inspect \AnVideoCoverageGa{}--\AnVideoCoverageG{} of an application's recordings on average, yet denser frame extraction does not lift accuracy: \Mglm{} views the most images per recording (\AnFramesPerVideoGlm{}, with 931 targeted re-extractions) yet finishes sixth (\ScoreSixGlm{}), whereas \Gastra{} views \AnFramesPerVideoGa{} images per recording and leads by \AnGapTopReleased{} (within-application Spearman $\rho=-0.04$, $p=0.44$; \cref{sec:h4}).

\paragraph{Phase evolution, self-testing, and codebase modularity (\cref{fig:behavior}b1--b2).}
Normalized progress curves from $0\%$ to $100\%$ (\cref{fig:behavior}b1--b2) show both tiers front-loading video inspection during the initial 30\% of each trajectory before shifting into synthesis and testing, while top-tier agents sustain interleaved video re-checking through 70\%--80\% progress.
Across agents, raw self-test activity share shows no positive observational correlation with \TaskPass{} ($\rho=-0.03$, $p=0.32$), motivating our causal self-test ablation below.
Instead, the strongest within-application correlates of \TaskPass{} are \textbf{codebase modularity}---source file count ($\rho=+0.48$, 95\% CI $[+0.41, +0.55]$, $p<10^{-10}$) and low single-file concentration (largest single-file share $\rho=-0.44$, $p<10^{-9}$; \cref{sec:h4})---reflecting how stronger agents decompose multi-view applications into clean modules rather than monolithic scripts.

\subsection{Causal Ablation Study}
\label{sec:ablation}

Observational correlations across models confound reasoning depth, verification behavior, and harness design.
We therefore run three controlled ablations on the fixed 10-application ablation subset (\cref{sec:b5,sec:i}), contrasting a representative top-tier model (\Gsix, chosen for clean three-tier reasoning control and fixed-harness comparison) against representative lower-tier models (\Mds, \Mmuse, \Mglm) using each model's main runs on the same 10 applications as paired baselines (\Gsix{} 25.6\% \TaskPass{} / 47.0\% \FuncPass{}; \Mds{} 4.4\% / 25.9\%; \Mglm{} 2.7\% / 17.5\%; \Mmuse{} 1.9\% / 15.5\%; exact two-sided paired permutation tests over $2^{10}=1{,}024$ sign flips).

\begin{figure*}[t]
\centering
\includegraphics[width=\textwidth]{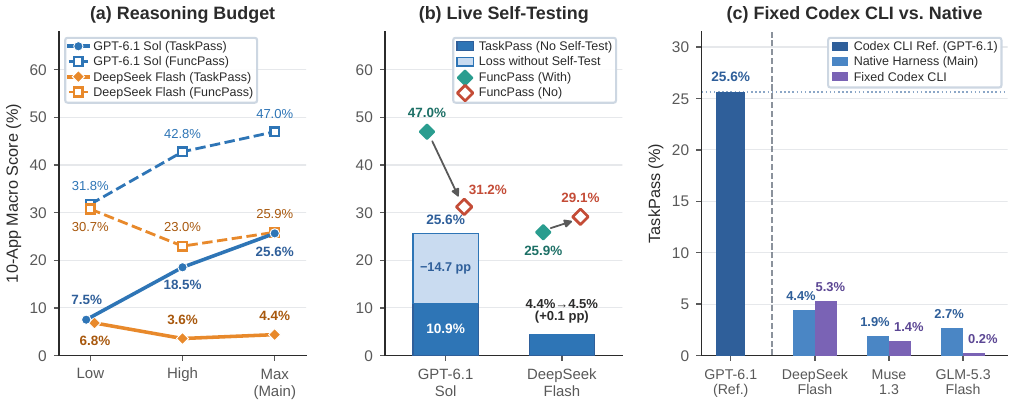}
\caption{\textbf{Three controlled ablations on the 10-application ablation subset (paired against main-run baselines; \cref{sec:ablation}).} (a)~Ablation~1: reasoning budget (Low / High / Maximum), plotting macro-averaged \TaskPass{} (solid) and \FuncPass{} (dashed). (b)~Ablation~2: disabling live interactive self-testing; bars compare macro-averaged \TaskPass{} (shaded segment shows loss when negative) and diamonds track \FuncPass{} shift. (c)~Ablation~3: running lower-tier models inside fixed Codex CLI vs.\ their native harnesses, plotting macro-averaged \TaskPass{} on a zoomed 0--30\% scale against \Gsix{} on Codex CLI (left reference bar, 25.6\%). Full tables, bootstrap CIs, and paired permutation $p$-values appear in \cref{sec:i}.}
\label{fig:ablation}
\end{figure*}

\paragraph{Ablation 1: Reasoning budget (\cref{fig:ablation}a).}
Varying configured reasoning budgets across Low, High, and Maximum for \Gsix{} and \Mds{} reveals a sharp capability threshold.
For \Gsix, macro-averaged \TaskPass{} scales monotonically from \AblEffGsolLow{} (Low; median 131 LOC) to \AblEffGsolHigh{} (High; 619 LOC) to \AblEffGsolMax{} (Maximum; 1{,}713 LOC)---a $-18.1$\,pp drop at Low (95\% CI $[-32.4, -6.4]$, $p=0.0020$, 10/10 applications lower at Low than Maximum; 5/10 weakly monotonic across all three tiers), with \FuncPass{} falling from 47.0\% to 31.8\% ($p=0.0039$) and \CondFail{} more than doubling (19.1\%$\to$42.6\%).
For \Mds, scaling reasoning budget is non-monotonic around the low score floor (\AblEffDsLow{} at Low, \AblEffDsHigh{} at High, \AblEffDsMax{} at Maximum; Low minus Maximum $+2.5$\,pp, $p=0.033$, \FuncPass{} $+4.9$\,pp, $p=0.28$), where per-application replay traces show that single-control defects near the floor dominate run-to-run variance without lifting \FuncPass{} (\cref{sec:i1}).
Deeper test-time reasoning thus unlocks end-to-end recreation only once base visual-to-code synthesis crosses a capability threshold.

\paragraph{Ablation 2: Live interactive self-testing (\cref{fig:ablation}b).}
To test the causal role of live self-testing directly (\cref{sec:behavior}), we disable browser and desktop automation tools inside the recreation VM (verified by self-test activity share dropping to 1.3\% for both models while preserving static compilation).
For \Gsix, removing live self-testing cuts \TaskPass{} from \AblStGsolYes{} to \AblStGsolNo{} ($-14.7$\,pp, 95\% CI $[-31.8, +1.5]$, $p=0.13$, 7/10 applications worse; \FuncPass{} 47.0\%$\to$31.2\%): ID grounding falls from 56.2\% to 33.7\%, \CondFail{} nearly doubles (19.1\%$\to$36.6\%), and Timeout/Other failures double (21.3\%$\to$43.1\% of all tasks; \cref{sec:i2}, \cref{fig:i2cat}).
For \Mds, disabling self-testing leaves \TaskPass{} unchanged (\AblStDsYes{}$\to$\AblStDsNo{}, $+0.1$\,pp, CI $[-3.5, +3.5]$, $p=0.97$): although static coding lifts ID grounding (51.7\%$\to$64.0\%), \textbf{F5~Logic Mismatch} rises (35.4\%$\to$43.7\%) and blocks end-to-end closure.
Together, these results provide directional evidence that interactive self-testing helps strong agents convert runtime feedback into working ID grounding and end-to-end closure without rescuing weaker models whose residual errors remain dominated by latent logic.

\paragraph{Ablation 3: Fixed Codex CLI versus native harness (\cref{fig:ablation}c).}
Finally, to test whether the top-three versus lower-four tier split reflects scaffold advantage~\cite{vats2026scaffold}, we run \Mds, \Mmuse, and \Mglm{} inside the exact same locked Codex CLI configuration used by \Gsix{} (identical context compaction, maximum reasoning budget, and sub-agent limit).
Moving to Codex CLI never closes the gap: \Mds{} shifts from 4.4\% to \AblCodexDs{} ($+0.9$\,pp, $p=0.65$), \Mmuse{} falls from 1.9\% to \AblCodexMuse{} ($-0.5$\,pp, $p=0.31$), and \Mglm{} falls from 2.7\% to \AblCodexGlm{} ($-2.5$\,pp, $p=0.062$, with \FuncPass{} dropping from 17.5\% to 4.5\%, $p=0.0039$)---all trailing \Gsix{} (25.6\%) on the identical harness by 20.4--25.4\,pp (\cref{sec:i3}).
These results confirm that intrinsic model inference---not harness choice---drives the benchmark tier split, and they validate evaluating each model inside its official native harness.

\section{Conclusion}
\label{sec:conclusion}

We introduce \bench, a benchmark of \NumApps{} closed-source applications to be recreated from silent screen recordings alone and scored on unrecorded scenarios via frozen ID-anchored drivers, together with \forge, the gate-certified agent skill that constructs and validates each entry and its control-ID table.
Across \NumAgents{} frontier agents in their \NumHarnesses{} official native harnesses, end-to-end recreation remains far from solved: the leading agent (\Gastra) attains only \BestTaskPass{}\% \TaskPass{} (\DedupSixGa{} \FuncPass{}), four lower-tier agents largely leave required functions unbuilt, and the three leading agents \emph{recover the interface but only part of the model behind it}, grounding control IDs reliably yet failing primarily on misinferred rules and persistent state.
Unified six-harness trajectory analysis and controlled ablations show that deeper reasoning substantially benefits strong agents without rescuing weaker ones (with a consistent directional pattern for live interactive self-testing), pointing to intrinsic model inference---rather than harness choice or UI instrumentation---as the binding bottleneck.
Closing the gap calls for agents that treat silent screen recordings as evidence about latent rules and state machines rather than as screens to copy: linking moments across recordings, formulating the rules they imply, and verifying them consistently before freezing code.

{\small\raggedright\bibliographystyle{ieeenat_fullname}\bibliography{refs}}

\clearpage
\appendix
\raggedbottom
\makeatletter
\def\cvprsection{\@startsection {section}{1}{\z@}{-10pt plus -2pt minus -2pt}{7pt}{\large\bf\raggedright}}
\def\cvprsubsection{\@startsection {subsection}{2}{\z@}{-8pt plus -2pt minus -2pt}{5pt}{\elvbf\raggedright}}
\makeatother
\counterwithin{table}{section}
\counterwithin{figure}{section}
\renewcommand{\thetable}{\thesection\arabic{table}}
\renewcommand{\thefigure}{\thesection\arabic{figure}}

\twocolumn[{%
\begin{center}
{\Large\bfseries Appendix}
\end{center}
\vspace{0.5em}
}]

\paragraph{Notation.}
Agents are named by their LLM and evaluated inside the six locked native coding harnesses of \cref{tab:main} and \cref{tab:e4}; where space is short, tables abbreviate the seven models as G63 (\Gastra), O55 (\Ofive), G61 (\Gsix), DS (\Mds), Muse (\Mmuse), GLM (\Mglm), and Hy4 (\Mhy).
Headline metrics \TaskPass{} (\cref{eq:score}), \FuncPass{} (\cref{eq:bench}), and \CondFail{}, together with the five-category failure taxonomy (F1--F5) and their operational definitions, are consolidated in \cref{tab:g0}.
A \emph{macro-average} weights every evaluated application equally (\NumAppsEval{} applications in the evaluation suite), whereas a \emph{pooled} rate aggregates across all tasks or checks.
Unless a caption states otherwise, intervals over the \NumAppsEval{} applications are 95\% BCa bootstrap intervals (\cref{sec:d7}), and intervals over the 10-application ablation subset are 95\% percentile bootstrap intervals.

\paragraph{Overview.}
\Cref{sec:a} gives the full positioning table and per-cell evidence;
\cref{sec:b} details the \NumApps{} cataloged applications, recordings, and the 10-app ablation subset;
\cref{sec:c} specifies \forge's four stages and certification gates;
\cref{sec:d} covers answer capture, judging, comparators, scoring variants, and statistical tests;
\cref{sec:e} documents the evaluation protocol and the six native harnesses;
\cref{sec:f} expands the main results, completeness CCDF, and per-application \TaskPass{}/\FuncPass{} matrices;
\cref{sec:g} details artifact-level failure analyses, platform splits, and workflow horizon complexity;
\cref{sec:h} details unified six-harness behavior traces and per-model phase curves;
\cref{sec:i} presents all three causal ablations and per-application reasoning-budget breakdowns;
\cref{sec:j} walks through concrete failure cases;
\cref{sec:k} provides the rebuilding brief, control-ID table schema, and driver invariants; and
\cref{sec:l} contains the benchmark datasheet and release overview.

\section{Positioning Table in Full}
\label{sec:a}
\subsection{Evidence per Cell of \cref{tab:positioning}}
\label{sec:a1}
\Cref{tab:a1} repeats \cref{tab:positioning}; this subsection defines its six criteria and states, for each compared benchmark, the facts that decide its \relN{} and \relP{} cells, citing sections of the arXiv versions.

\paragraph{Criteria.}
A cell is \relY{} if the paper states the property, \relN{} if it states the opposite or the property cannot apply, and \relP{} if the property holds only for part of the benchmark or in a weaker form.
\emph{Obs.}: during rebuilding the agent neither queries nor runs the reference and receives only passive observations (recordings, screenshots, or media files), not text taken from the reference's source.
\emph{Closed}: the references are closed-source products, rather than open-source, synthesized, or author-built programs, and none of their code or assets is given to the agent.
\emph{Whole}: the agent delivers one application with several views that share state, rather than one page, animation, game, scene, or command-line program.
\emph{Held}: the score uses scenarios absent from the agent's evidence; if the agent can query the reference, hidden tests count as \relP{} when the benchmark designs them as a held-out split (variants of the visible tests that the agent never sees) and as \relN{} when the hidden suite only samples the reference's behavior.
\emph{Real}: answers, the results of actions executed on the reference, are captured there and compared by code rather than by an LLM.
\emph{Harn.}: each LLM runs inside its native production coding harness such as Claude Code or Codex CLI without benchmark-specific extensions, rather than as bare model calls or inside a research scaffold.

\begin{table}[t]
\centering
\footnotesize
\setlength{\tabcolsep}{2.0pt}
\caption{\textbf{\Cref{tab:positioning}, repeated;} the evidence for each cell follows in the text. Input: what the agent observes (Rec.: many screen recordings). \relY{} / \relN{} / \relP{}: yes / no / partial; $^{*}$concurrent work.}
\label{tab:a1}
\begin{tabularx}{\columnwidth}{@{}Xlcccccc@{}}
\toprule
\textbf{Benchmark} & \textbf{Input} & \textbf{Obs.} & \textbf{Closed} & \textbf{Whole} & \textbf{Held} & \textbf{Real} & \textbf{Harn.} \\
\midrule
RecreationWorld$^{*}$~\cite{bai2026recreationworld} & App & \relN & \relN & \relY & \relN & \relP & \relP \\
ProgramBench~\cite{yang2026programbench}        & Binary & \relN & \relN & \relN & \relN & \relY & \relN \\
ProgramDistill$^{*}$~\cite{kim2026programdistill} & App & \relN & \relN & \relY & \relN & \relY & \relN \\
MirrorCode~\cite{adamczewski2026mirrorcode}     & Binary & \relN & \relN & \relN & \relP & \relY & \relN \\
GameReplica$^{*}$~\cite{qiao2026gamereplica}    & Game & \relN & \relN & \relN & \relN & \relN & \relP \\
\midrule
Design2Code~\cite{si2025design2code}             & Image & \relY & \relN & \relN & \relN & \relN & \relN \\
IWR-Bench~\cite{chen2026iwrbench}               & Video & \relY & \relP & \relN & \relN & \relP & \relN \\
Video2Code~\cite{xu2026video2code}              & Video & \relY & \relP & \relN & \relN & \relP & \relN \\
WebVR~\cite{dai2026webvr}                       & Video & \relY & \relN & \relN & \relN & \relN & \relN \\
Video2World$^{*}$~\cite{tang2026video2world}    & Video & \relY & \relN & \relN & \relN & \relP & \relP \\
\midrule
\rowcolor{oursrow}\textbf{\bench (ours)}        & Rec. & \relY & \relY & \relY & \relY & \relY & \relY \\
\bottomrule
\end{tabularx}
\end{table}

\paragraph{RecreationWorld.}
The agent has ``interactive access to a running reference application'', drawn from open-source repositories and benchmark-authored websites (Obs., Closed \relN).
The hidden suite is ``replayed against every candidate'', and every case of it can be produced by querying the reference at will (Held \relN).
Cases are replayed against a clean reference instance, but part of the score comes from a vision-language judge (Real \relP); eight of ten models share Claude Code rather than their native harnesses, and the harness is extended by the benchmark's own control servers and desktop runtime, which ``are therefore part of the measurement system'' (Harn.\ \relP).

\paragraph{ProgramBench.}
The LLM ``has full access to the gold executable at inference time'', built from open-source GitHub repositories, and the targets are command-line programs (Obs., Closed, Whole, Held \relN).
All LLMs run in mini-SWE-agent, chosen as ``deliberately minimal in its scaffolding'' (Harn.\ \relN).

\paragraph{ProgramDistill.}
The agent queries the reference through structured browser observations; the references are OSWorld web applications, open-source projects, and SaaS clones from public repositories, and the grading traces are mined from the same reference (Obs., Closed, Held \relN).
LLMs run in a modified R2E-Gym, a research scaffold shared by all LLMs rather than a production coding harness (Harn.\ \relN).

\paragraph{MirrorCode.}
The agent has ``execute-only access to the original program'', an open-source, stateless command-line program (Obs., Closed, Whole \relN).
Its hidden tests are ``hidden duals'' designed relative to the visible ones, each exercising the same functionality with a different input, and the agent never sees them; the agent can still run the original on any input (Held \relP).
Runs use the Inspect ReAct scaffold, a research scaffold shared by all LLMs rather than a production coding harness (Harn.\ \relN).

\paragraph{GameReplica.}
The agent operates author-built games through an action--screenshot interface and delivers ``a self-contained single-file replica'', scored on the rule checklist of the same game (Obs., Closed, Whole, Held \relN).
Although the reference checklist is aligned with the original game's source, all three evaluation dimensions---rule consistency, implementation consistency (an agent-as-judge inspecting replica source code), and visual fidelity---are scored by model judges rather than deterministic code comparing outputs captured on the reference (Real \relN).
The main comparison fixes the runtime to Claude Code for every LLM, including GPT-5.5; other runtimes are compared for Claude Opus~4.8 only (Harn.\ \relP).

\paragraph{Design2Code.}
The primary Direct Prompting setting supplies only the screenshot of a scraped webpage whose source the authors hold (Obs.\ \relY, Closed \relN; an auxiliary text-augmented ablation appends text extracted from the page source).
A single prompt returns ``a single html file'', scored by visual similarity to the same page with no behavior executed (Whole, Held, Real, Harn.\ \relN).

\paragraph{IWR-Bench.}
An LLM receives a video of one of ``100 real-world websites'' together with ``a set of static assets from the original webpage'' (Closed \relP) and generates ``a single, self-contained HTML file'' in one call (Whole, Harn.\ \relN).
The evaluator replays the ground-truth actions of the same video (Held \relN); checkpoint screenshots are captured on the live site, but an MLLM judges the logical assertions (Real \relP).

\paragraph{Video2Code.}
Through official APIs, LLMs generate one webpage from an interaction video of 85 real-world or 76 synthetic webpages (Closed \relP, Whole, Harn.\ \relN).
Each video is ``decomposed into multiple interaction tasks'' (Held \relN); the target frames are recorded on the original, but a model verifier compares the execution with them (Real \relP).

\paragraph{WebVR.}
The reference pages come from ``a controlled synthesis pipeline'' (Closed \relN).
An MLLM judge scores the generated HTML document against a rubric defined for its own reference video rather than against values captured on a reference (Whole, Held, Real \relN), and each LLM receives the video as sampled frames or through its official API pipeline (Harn.\ \relN).

\paragraph{Video2World.}
The input is a robot or human demonstration video and the output one simulated environment, scored on the same interaction (Closed, Whole, Held \relN); geometric, dynamic, and functional metrics are computed deterministically in simulation rather than by an LLM judge, but reference targets come from video annotations rather than an executable reference application (Real \relP).
Seven of the nine LLMs run through OpenCode rather than their native harnesses and the other two in Codex CLI and Claude Code, within a 180-minute wall-clock limit (Harn.\ \relP).

\paragraph{\bench.}
The agent receives only the recordings, a brief that withholds the application's name, and the companion control-ID table, with the original blocked (\cref{sec:task}; \cref{sec:e2,sec:k1}), and every application is a closed-source product (\cref{sec:b2}).
\emph{Whole} means one application in the original's form that implements every demonstrated function across views that share state, rebuilt from \VideosPerAppMin{} or more recordings rather than from one video (scope in \cref{sec:b2}).
Held-out tasks are never recorded and contain a discriminating step (\cref{sec:c4}).
Answers are frozen on the original and compared by deterministic code through one frozen ID-anchored driver per application (\cref{sec:gt}; \cref{sec:d1,sec:d4}).
Each of the seven models runs at its highest supported reasoning budget inside its official native coding harness across six locked harnesses, used without benchmark-specific extensions (\cref{sec:e3,sec:e4}).

\section{Applications and Recordings}
\label{sec:b}
This section details the applications and recordings of \cref{sec:apps} and \cref{fig:apps}: application cards (\cref{sec:b1}), domains and admission (\cref{sec:b2}), the recording protocol (\cref{sec:b3}), task statistics (\cref{sec:b4}), and the ablation subset of \cref{sec:ablation} (\cref{sec:b5}).

\subsection{Application Cards}
\label{sec:b1}
\Cref{tab:b1} resolves the three-letter codes of \cref{fig:apps}a and lists, for each of the \NumApps{} applications, its domain, platform, recordings and their hours, held-out tasks, and checks; the applications comprise \NumWeb{} Web tools, \NumSaaS{} SaaS products, and \NumDesktop{} Windows Desktop programs.
\begin{table*}[t]
\centering
\scriptsize
\setlength{\tabcolsep}{2pt}
\caption{\textbf{The \NumApps{} applications of \bench.} Code: outer-ring label of \cref{fig:apps}a. Domain: A~Planning, B~Data, C~Finance, D~Content, E~Developer tools, F~Calculators (\cref{sec:b2}). Rec.\ and Hours: recordings and their exact duration to two decimal places. Tasks: held-out tasks. Struct.\ / Outc.: structure checks (step executions plus gate checks) and outcome checks. Total duration (139.84\,h) is summed from raw recording seconds prior to per-application rounding.}
\label{tab:b1}
\begin{tabular}[t]{@{}llclrrrrr@{}}
\toprule
Code & Application & Dom. & Platform & \multicolumn{1}{c}{Rec.} & \multicolumn{1}{c}{Hours} & \multicolumn{1}{c}{Tasks} & \multicolumn{1}{c}{Struct.} & \multicolumn{1}{c}{Outc.} \\
\midrule
ADO & Any.do & A & SaaS & 69 & 0.79 & 160 & 1{,}491 & 3{,}198 \\
ASN & Asana & A & SaaS & 178 & 2.45 & 273 & 2{,}473 & 3{,}889 \\
BTX & Bitrix24 & A & SaaS & 175 & 2.46 & 244 & 2{,}032 & 4{,}618 \\
BRB & Brabio! & A & SaaS & 94 & 1.46 & 165 & 1{,}682 & 2{,}223 \\
CKV & Checkvist & A & SaaS & 64 & 0.84 & 137 & 1{,}144 & 1{,}466 \\
CKU & ClickUp & A & Desktop & 379 & 7.63 & 251 & 3{,}317 & 2{,}535 \\
DYN & Dynalist & A & Desktop & 50 & 0.65 & 105 & 1{,}114 & 1{,}191 \\
EVD & Everdo & A & Desktop & 86 & 1.09 & 172 & 2{,}285 & 2{,}086 \\
TMU & Teamup Calendar & A & SaaS & 42 & 0.75 & 108 & 1{,}070 & 1{,}194 \\
TTK & TickTick & A & Desktop & 201 & 5.36 & 230 & 4{,}870 & 3{,}993 \\
TCP & TimeCamp & A & SaaS & 148 & 2.68 & 217 & 2{,}008 & 2{,}159 \\
TGL & Toggl Focus & A & SaaS & 122 & 1.72 & 263 & 3{,}812 & 3{,}240 \\
TRN & Tournify & A & SaaS & 39 & 0.65 & 100 & 958 & 730 \\
TRL & Trello & A & SaaS & 124 & 2.37 & 150 & 1{,}733 & 819 \\
WFY & WorkFlowy & A & SaaS & 47 & 0.61 & 118 & 1{,}139 & 1{,}829 \\
FMB & 123FormBuilder & B & SaaS & 81 & 1.41 & 97 & 980 & 1{,}393 \\
AIR & Airtable & B & SaaS & 131 & 2.88 & 131 & 1{,}598 & 1{,}334 \\
CCV & ConvertCSV & B & Web & 368 & 8.57 & 405 & 3{,}675 & 1{,}290 \\
IGP & iGradePlus & B & SaaS & 170 & 3.86 & 258 & 3{,}692 & 3{,}051 \\
SEA & SeaTable & B & SaaS & 110 & 1.10 & 190 & 1{,}992 & 1{,}667 \\
TBC & TableConvert & B & Web & 159 & 0.93 & 321 & 3{,}276 & 3{,}261 \\
TBG & Tables Generator & B & Web & 169 & 2.79 & 299 & 2{,}711 & 2{,}505 \\
AMC & Amortization-Calc & C & Web & 95 & 1.51 & 96 & 2{,}502 & 1{,}336 \\
GBG & Goodbudget & C & SaaS & 81 & 1.52 & 132 & 2{,}034 & 1{,}584 \\
KTS & Kittysplit & C & Web & 103 & 1.66 & 97 & 1{,}157 & 1{,}201 \\
MCL & Money Calendar & C & Desktop & 81 & 1.39 & 173 & 2{,}469 & 1{,}738 \\
QJI & Qianji & C & Desktop & 54 & 1.17 & 128 & 1{,}673 & 2{,}030 \\
\bottomrule
\end{tabular}\hfill
\begin{tabular}[t]{@{}llclrrrrr@{}}
\toprule
Code & Application & Dom. & Platform & \multicolumn{1}{c}{Rec.} & \multicolumn{1}{c}{Hours} & \multicolumn{1}{c}{Tasks} & \multicolumn{1}{c}{Struct.} & \multicolumn{1}{c}{Outc.} \\
\midrule
ACE & AceText & D & Desktop & 195 & 2.66 & 266 & 5{,}954 & 5{,}485 \\
CCG & CodeCogs Equation Editor & D & Web & 60 & 0.52 & 167 & 1{,}668 & 781 \\
ENP & Enpass & D & Desktop & 105 & 2.63 & 189 & 3{,}003 & 1{,}334 \\
EVN & Evernote & D & SaaS & 84 & 2.08 & 155 & 2{,}013 & 1{,}969 \\
MTC & Mathcha & D & Web & 65 & 1.19 & 222 & 2{,}980 & 1{,}032 \\
MLN & Milanote & D & SaaS & 51 & 0.73 & 90 & 886 & 782 \\
MYI & MyInfo & D & Desktop & 75 & 1.26 & 104 & 1{,}200 & 600 \\
OBS & Obsidian & D & Desktop & 170 & 1.35 & 297 & 3{,}903 & 2{,}625 \\
PDX & PDF-XChange Editor & D & Desktop & 38 & 0.54 & 68 & 1{,}038 & 683 \\
SQD & SequenceDiagram.org & D & Web & 36 & 0.47 & 99 & 705 & 806 \\
BJS & BeJSON & E & Web & 85 & 1.93 & 229 & 3{,}566 & 1{,}834 \\
CBF & CodeBeautify & E & Web & 178 & 3.89 & 336 & 4{,}496 & 3{,}073 \\
CCS & Convert Case & E & Web & 132 & 4.24 & 445 & 7{,}030 & 4{,}073 \\
CSG & CSS Gradient & E & Web & 29 & 0.33 & 48 & 1{,}284 & 1{,}537 \\
DVG & Devglan Online Tools & E & Web & 57 & 0.89 & 279 & 3{,}246 & 1{,}495 \\
DFC & Diffchecker & E & Web & 43 & 0.88 & 82 & 1{,}034 & 820 \\
EPC & EpochConverter & E & Web & 60 & 1.17 & 127 & 1{,}730 & 817 \\
FRK & Fork & E & Desktop & 198 & 4.62 & 279 & 4{,}049 & 3{,}014 \\
FCF & FreeCodeFormat & E & Web & 175 & 5.41 & 470 & 5{,}496 & 3{,}698 \\
HTC & HTML Cleaner & E & Web & 25 & 0.45 & 100 & 1{,}700 & 1{,}026 \\
JSF & JSON Formatter & E & Web & 26 & 0.47 & 84 & 1{,}385 & 965 \\
MDT & MDtoText & E & Web & 34 & 0.78 & 37 & 909 & 613 \\
PMN & Postman & E & Desktop & 115 & 1.29 & 192 & 3{,}452 & 2{,}635 \\
WAC & WebAIM Contrast Checker & E & Web & 48 & 0.84 & 63 & 958 & 1{,}160 \\
BXQ & Boxentriq & F & Web & 117 & 1.36 & 356 & 3{,}162 & 1{,}656 \\
CAL & Calculator.net & F & Web & 212 & 5.05 & 479 & 6{,}395 & 3{,}460 \\
CSP & CalculatorSoup & F & Web & 313 & 14.98 & 706 & 14{,}310 & 8{,}925 \\
DCD & dCode & F & Web & 145 & 1.55 & 373 & 3{,}085 & 1{,}738 \\
OMN & Omni Calculator & F & Web & 349 & 12.39 & 444 & 6{,}982 & 4{,}080 \\
RPT & RapidTables & F & Web & 231 & 3.63 & 140 & 1{,}501 & 538 \\
\midrule
\multicolumn{4}{@{}l}{Total (57 applications)} & 6{,}871 & 139.84 & 11{,}946 & 158{,}007 & 120{,}814 \\
\bottomrule
\end{tabular}
\end{table*}

\subsection{Domains and Admission}
\label{sec:b2}
The six domains of \cref{sec:apps} are chosen so that each layer of the application model dominates at least one domain.
\emph{A~Planning} (task and project management, calendars, outliners) is dominated by states: objects move between lists, statuses, and dates.
\emph{B~Data} (tables, forms, grade books) and \emph{C~Finance} (budgets, expenses, loan calculators) are dominated by data flows: a value entered in one view is aggregated or displayed in another.
\emph{D~Content} (notes, editors, equation and diagram tools, password and document managers) is dominated by data flows through documents that are created, edited, and reopened.
\emph{E~Developer tools} (formatters, converters, checkers) and \emph{F~Calculators} are dominated by single-page functions.
The platform is a second axis: Web tools run without an account, SaaS products keep their state on the vendor's server and are operated through a test account, and Windows Desktop programs are installed on the virtual machine.
\paragraph{Scope.}
For small tools the scope is the whole product; for large products it is a fixed set of its modules, from whose entry points \forge crawls and which it covers with recordings (\cref{sec:c2,sec:c3}).
What an agent must build is every function cell, state, and data flow that the recordings demonstrate within this scope (\cref{sec:c2}), as one runnable application whose views share state; held-out tasks test only this part.

\paragraph{Admission.}
An application is admitted if it is closed source, can be run on an isolated virtual machine or offers test accounts, and keeps visible state that can be reset and read deterministically.

\subsection{Recording Protocol}
\label{sec:b3}
Every recording is produced by \forge: a scripted operator performs one demonstration task on the original inside an isolated virtual machine (or through a test account for SaaS products) while the screen is captured, and the state after every step is captured in the same run (\cref{sec:c3}).
The recorded client area is fixed per application, the cursor is visible, and the video carries no audio, narration, subtitles of the actions, or step numbers.
A recording is kept only if a second run of the task on the original reproduces the captured states.
Recordings last \BMinPerRec{} minutes on average (\NumVideos{} recordings, \NumVideoHoursEval{} hours in all); per application they range from \VideosPerAppMin{} to \VideosPerAppMax{} recordings and from \BHoursMin{} to \BHoursMax{} hours; the number follows from the function cells and dependencies to be covered (\cref{sec:c3}).

\subsection{Task Statistics}
\label{sec:b4}
The benchmark contains \NumHeldout{} held-out tasks, a median of \BHeldoutMed{} per application (range \BHeldoutMin{}--\BHeldoutMax{}; \cref{fig:apps}c), with \BStructTot{} structure checks and \BOutcomeTot{} outcome checks, or \BStructPerTask{} and \BOutcomePerTask{} per task.
Across the held-out suite, tasks cover single-page functions, state lifecycles (save, reload, undo, delete), cross-view data flows, and multi-view dependency chains, with a median length of 9 steps (10th--90th percentile 5--16).

\subsection{Ablation Subset and Evaluation Suite}
\label{sec:b5}
All \NumApps{} applications in \cref{tab:b1} (\NumWeb{} Web tools, \NumSaaS{} SaaS products, and \NumDesktop{} Windows Desktop programs; \NumVideos{} recordings, \NumVideoHoursEval{} hours, \NumHeldout{} held-out tasks) carry frozen ID-anchored drivers and form the unified black-box evaluation suite (\cref{sec:d4}).
The three causal ablations of \cref{sec:ablation} (\cref{sec:i}) run on ten applications fixed in advance (\cref{sec:setup,tab:b5}): Dynalist, Checkvist, SeaTable, TableConvert, Money Calendar, Mathcha, PDF-XChange Editor, WebAIM Contrast Checker, HTML Cleaner, Calculator.net\unskip.
They are stratified across all six domains and all three platforms (five Web tools, two SaaS products, and three Windows Desktop programs; 852 recordings, 12.97\,h, 1{,}858 held-out tasks).
\Cref{tab:b5} compares each model's main-run \TaskPass{} and \FuncPass{} on this 10-app subset against the full \NumApps{}-app suite and the remaining 47 applications; \Gastra{} exhibits a $-15.8$\,pp subset offset reflecting per-application variance on a 10-app sample alongside mild Windows Desktop oversampling (30\% vs.\ 23\% in the full suite), whereas \Ofive{} ($-0.7$\,pp) is close to its full-suite mean and \Gsix{} ($+2.8$\,pp) scores slightly above it. All ablation conditions are compared strictly within the paired 10-app subset (\cref{sec:setup}).
\begin{table}[t]
\centering
\scriptsize
\setlength{\tabcolsep}{0pt}
\caption{\textbf{Ablation subset (10 applications) versus the full \NumApps{}-application suite} (\%, main-run scores). \textbf{\TaskPass}: end-to-end macro score on the 10-app subset, the full suite, the remaining applications, and the \TaskPass{} offset, Subset $-$ Full ($\Delta$, pp). \textbf{\FuncPass}: distinct functional pass rate.}
\label{tab:b5}
\begin{tabular*}{\linewidth}{@{\extracolsep{\fill}}lcccccc@{}}
\toprule
 & \multicolumn{4}{c}{\textbf{\TaskPass} (\%)} & \multicolumn{2}{c}{\textbf{\FuncPass} (\%)} \\
\cmidrule(lr){2-5}\cmidrule(l){6-7}
\textbf{Model} & \textbf{Sub.\,(10)} & \textbf{Full\,(57)} & \textbf{Rest\,(47)} & $\Delta$ & \textbf{Sub.} & \textbf{Full} \\
\midrule
\Gastra & 21.7 & 37.6 & 40.9 & $-15.8$ & 55.3 & 61.9 \\
\Ofive & 29.4 & 30.1 & 30.3 & $-0.7$ & 46.7 & 51.8 \\
\Gsix & 25.6 & 22.8 & 22.2 & $+2.8$ & 47.0 & 48.6 \\
\midrule
\Mds & 4.4 & 9.7 & 10.8 & $-5.3$ & 25.9 & 32.0 \\
\Mmuse & 1.9 & 7.1 & 8.3 & $-5.3$ & 15.5 & 21.8 \\
\Mglm & 2.7 & 4.5 & 4.9 & $-1.8$ & 17.5 & 17.1 \\
\Mhy & 0.1 & 2.0 & 2.4 & $-1.8$ & 9.0 & 13.4 \\
\bottomrule
\end{tabular*}
\end{table}

\section{\forge in Detail}
\label{sec:c}
\forge is the offline benchmark-construction skill summarized in \cref{sec:forge}.
This section details its stage gates (\cref{sec:c1}) and four sequential stages---\textbf{Model} (\cref{sec:c2}), \textbf{Record} (\cref{sec:c3}), \textbf{Held-out} (\cref{sec:c4}), and \textbf{Drive \& View} (\cref{sec:c4b})---all executed on each original application before any rebuilding agent runs.

\subsection{Stage Gates and Certification}
\label{sec:c1}
Before Stage~1 begins, each original application is prepared in an isolated virtual machine (or dedicated test account for SaaS products) with a fixed $1280\times 800$ viewport, a deterministic reset procedure, and a user-visible state reader.
\forge then executes its four stages sequentially (\cref{fig:forge}, Stage~1; summarized in \cref{tab:c1}).
Each stage is closed by a machine-checked gate that verifies its outputs against signed execution receipts captured directly on the original application; the next stage starts only from certified outputs, ensuring that every benchmark entry is grounded in observed behavior rather than LLM priors or unverified descriptions.

\begin{table*}[t]
\centering
\footnotesize
\setlength{\tabcolsep}{4pt}
\renewcommand{\arraystretch}{1.14}
\caption{\textbf{Four sequential stages of \forge and their machine-checked gates} (aligned with \cref{sec:forge} and \cref{fig:forge}). Prior to \textbf{Model}, an environment check verifies isolated launch, clean reset, synthetic input delivery, and visible-state capture.}
\label{tab:c1}
\begin{tabular}{@{}>{\raggedright\arraybackslash}p{2.3cm}>{\raggedright\arraybackslash}p{5.8cm}>{\raggedright\arraybackslash}p{8.2cm}@{}}
\toprule
\textbf{Stage} & \textbf{Certified output} & \textbf{Gate requirements} \\
\midrule
\textbf{1.~Model} & Three-layer application model: function cells (control $\times$ input class), state transitions, and cross-view / reload data-flow edges & Interface crawling covers the declared application scope; every admitted function cell and state transition is backed by a signed probe receipt on the original; write-to-read data flows are verified across views and reloads. \\
\textbf{2.~Record} & Demonstration task suite with per-step visible state capture and silent screen recordings & Recordings cover at least 95\% of selected function cells and all targeted cross-view or reload data flows; no duplicate tasks; every retained recording is reproduced by an independent second run on the original. \\
\textbf{3.~Held-out} & Frozen unrecorded held-out tasks with structure checks, outcome checks, and ground-truth answers & Uses only demonstrated function cells with fresh inputs; every task includes at least one discriminating step, defeats trivial no-op and input-echoing baselines, passes pre-freeze audits (\cref{sec:d2}), and agrees across two concordant runs on the original. \\
\textbf{4.~Drive \& View} & One frozen ID-anchored driver per application and a companion seven-column control-ID table (\cref{sec:k_view}) & Enforces one-path ID-anchored execution with no per-rebuild branching or embedded answers; passes two reset-isolated runs on the original reproducing frozen answers; passes leakage isolation and visibility audits excluding selectors, behavioral rules, and ground truth from agent packages. \\
\bottomrule
\end{tabular}
\end{table*}

\subsection{Model: Function Cells, States, and \mbox{Dependencies}}
\label{sec:c2}
\forge derives all three layers of the application model (\cref{sec:task}) directly from the original.
\emph{Functions} are identified by crawling from the entry points of the application scope (\cref{sec:b2}) and grouping interactive controls by page type and control type.
Each interactive control paired with a class of valid inputs forms a candidate \emph{function cell}, which is admitted only when probing the original produces a verified visible state change recorded in a signed receipt.
\emph{States} are captured in the same receipts by testing whether effects persist across page reloads, undo operations, or application restarts.
\emph{Data flows} are identified by writing a value via each writing cell, navigating to another view or reloading, and verifying where that value is read; edges that cross views or survive reloads are marked as deep dependencies.

\subsection{Record: Demonstration Tasks}
\label{sec:c3}
Guided by a coverage ledger over the selected function cells and dependency edges, \forge composes goal-driven demonstration tasks that progressively close uncovered gaps.
Each task is executed on the original while capturing both a silent screen video ($1280\times 800$, visible cursor, no narration or action overlay) and the visible state after every step.
A demonstration is retained only when an independent second execution reproduces the same states, and recording terminates once the coverage gate (\cref{tab:c1}) certifies $\ge 95\%$ coverage of the selected function cells and all targeted cross-view and reload data flows.

\subsection{Held-out: Recombining Demonstrated \mbox{Functions}}
\label{sec:c4}
After demonstration tasks are frozen, \forge constructs held-out tasks that are never recorded and never shown to rebuilding agents.
Each held-out task recombines only demonstrated function cells and options using fresh inputs, ensuring that a faithful rebuild can pass without guessing unshown capabilities.
To rule out shallow video replay or trivial baselines, every task must contain at least one \emph{discriminating step} whose omission or alteration changes a checked result, and must fail both a no-op rebuild and an input-echoing rebuild (\cref{sec:d2}).
Ground-truth answers are captured and frozen from two concordant executions on the original, followed by pre-freeze calibration and human spot checks (\cref{sec:d2,sec:d3}).
\Cref{sec:j} illustrates concrete held-out tasks on evaluated rebuilds.

\subsection{Drive \& View: ID-Anchored Driver and Control-ID Table}
\label{sec:c4b}
To evaluate arbitrary rebuilds deterministically without penalizing incidental label paraphrasing or layout refactoring, Stage~4 produces two strictly separated artifacts on the original before any rebuild exists: an internal \textbf{ID-anchored driver} and a public \textbf{control-ID table}.

\paragraph{ID-anchored driver.}
\forge assigns each required interactive control and display element a stable, semantics-free control ID---marked as unique (\texttt{1}) or a repeated homogeneous group (\texttt{[i]})---while keeping all original-specific selectors confined to an internal mapping never exposed to agents.
One unified driver per application replays all held-out tasks across every evaluated rebuild using identical code, with no per-rebuild adapters.
The driver enforces a strict \emph{one-path invariant} on element grounding and task control flow: every step resolves its target element exclusively through the declared control ID and performs real OS-level user interactions, with no undeclared selector guessing, no per-rebuild branching, no embedded answers, and no silent switching upon assertion failures (uniform platform-level helpers for native browser controls such as \texttt{<select>} widgets and theme-attribute reads are shared identically across all rebuilds).
Before locking, every held-out task is validated across two reset-isolated runs on the original that must reproduce identical normalized readings, verdicts, and interaction traces.

\paragraph{Control-ID table and isolation.}
From the locked driver's required identifiers (together with in-scope visible controls, focus stops, and ancestor containers), \forge exports the seven-column control-ID table (\texttt{REPLICA\_VIEW.tsv}, \cref{sec:k_view}) mounted read-only in the agent workspace.
Every description is restricted to screen location, visual appearance, and element boundaries; any control verified absent from all demonstration recordings is omitted from the table and its dependent assertions are excluded uniformly across all agents without modifying frozen ground truth (\cref{sec:d4}).
Automated pre-release audits verify description non-leakage and enforce a strict deliverable whitelist so that original selectors, drivers, and frozen answers never enter the agent workspace.

\section{Answers, Judging, and Scoring}
\label{sec:d}
\Cref{sec:gt} summarizes how rebuilds are judged; this section specifies how answers are captured (\cref{sec:d1}), calibrated (\cref{sec:d2}), and reviewed (\cref{sec:d3}), the driver and comparators (\cref{sec:d4}), the scoring rule and variants (\cref{sec:d5}), shared grading (\cref{sec:d6}), and statistical methods (\cref{sec:d7,sec:d8,sec:d9}).

\subsection{Capturing Answers on the Original}
\label{sec:d1}
Every expected value is read on the original application by a capture script that performs each task twice; the two runs must agree, and the driver of \cref{sec:c4b} is validated on the original afterwards to confirm that every held-out task reproduces these frozen answers.
Capture reads only what a user can see, through eight channels: rendered text and input values; control states (toggles, checks, selections, expansion); list items and their order; the clipboard (seeded with a sentinel string before every copy so failed copies are detected); the contents of downloaded files; visual styles (color, visibility, bold or italic); user-visible URLs such as share or export links; and images---QR codes, which are decoded, and charts or canvases, which are compared by rendered structure rather than raw pixels.
Fields that a user cannot see are never checked, and clock-dependent values (today's date, relative dates) are stored relative to the capture date and compared relative to the judging date.

\subsection{Calibration before Freezing}
\label{sec:d2}
Before a task set is frozen, two trivial rebuilds are run against every held-out task: a \emph{no-op} rebuild whose controls exist but do nothing, and an \emph{echo} rebuild that writes every input back into the result fields.
Every held-out task must contain at least one check that both trivial rebuilds fail; a task that does not is rewritten or dropped.
Pre-freeze checks further reject shallow tasks (lacking a discriminating step), duplicates of demonstration tasks, tasks relying on unanchored selectors outside the control-ID table, and checks that do not follow from the preceding steps.

\subsection{Answer Review and Replay Stability}
\label{sec:d3}
Before freezing, held-out tasks undergo pre-freeze quality assurance against the original application and demonstration recordings (combining automated consistency checks, LLM-assisted triage, and human spot-auditing); any task whose answer does not follow from the recordings or fails dual-run agreement on the original (\cref{sec:d1}) is corrected or dropped prior to freezing.
During evaluation, every frozen driver runs deterministically without LLM judges on an isolated Replay VM, and any task that aborts on launch hang, timeout, or rebuild contract exception is transparently recorded under \textbf{Timeout/Other} (\cref{tab:g6}) and never credited as passed.

\subsection{Driver and Comparators}
\label{sec:d4}
\paragraph{ID-anchored driver.}
The frozen driver of \cref{sec:c4b} launches each rebuild, resolves interactive controls solely through the control IDs declared in the seven-column control-ID table, performs each step via real OS-level interaction under the one-path invariant (\cref{sec:k2}), and reads results through the eight user-visible channels of \cref{sec:d1}.
Anchoring element identity with control IDs decouples behavioral evaluation from incidental label paraphrasing or minor DOM/UIA restructuring while keeping all behavioral rules unobserved outside the recordings.
Any step that cannot be performed on the rebuild fails its structure check and the task (\cref{sec:failures}), since the same step runs cleanly on the original.

\paragraph{Comparators.}
Comparisons are exact by default, and the type of each field defines how it is compared: text and numbers exactly, a set without regard to order only where the original's order varies, and clock-dependent dates relative to the day of judging (\cref{sec:d1}).
Beyond these field types, the base comparator handles ten general display-equivalence families W1--W10 (\cref{tab:d4equiv}), augmented by a closed, audited suite of \NumEquivRules{} field-scoped display-equivalence rules released with the benchmark and applied strictly to declared \texttt{eq} outcome checks.
In addition to whitespace, markup, and formatting normalization, these field-scoped rules cover bounded numeric rounding tolerances on computed displays (contrast ratios within $\pm 0.02$, currency within $\pm 0.01$, and decimal or percentage displays within $\pm 0.005$ or $10^{-4}$ relative), equivalent date, boolean, and unit renderings, and token-overlap matching (Jaccard $\ge 0.7$) for short status/toast notifications; strict pre-tolerance exact matching is reported alongside in \cref{tab:d5} and preserves rankings identically ($\tau=1.000$).
The same comparators apply identically to every rebuild.

\begin{table}[t]
\centering
\footnotesize
\setlength{\tabcolsep}{3.5pt}
\renewcommand{\arraystretch}{1.15}
\caption{\textbf{The ten general display-equivalence families (W1--W10)} handled by the base comparator (augmented by the closed \NumEquivRules{}-rule field-scoped suite released with the benchmark). \emph{Applies to}: fields on which the difference is ignored; all other comparisons follow the field type (\cref{sec:d4}).}
\label{tab:d4equiv}
\begin{tabularx}{\columnwidth}{@{}l>{\raggedright\arraybackslash}X>{\raggedright\arraybackslash}p{2.9cm}@{}}
\toprule
\textbf{ID} & \textbf{Difference} & \textbf{Applies to} \\
\midrule
W1 & Line endings (CRLF, CR, LF) & All fields \\
W2 & Invisible whitespace: trailing spaces, leading or trailing empty lines, leading or trailing spaces of an input value & All fields \\
W3 & Non-breaking spaces and zero-width characters & All fields \\
W4 & Color notation (\mbox{\#abc}, \mbox{\#AABBCC}, rgb()) and values within $\pm$2 per channel & Color fields \\
W5 & Superscript and subscript digits (m\textsuperscript{2} = m2) & Unit labels only \\
W6 & Straight and curly apostrophes & Names the user typed \\
W7 & Number formatting (thousands separators, trailing zeros) & Numbers, unless the task changes precision or format \\
W8 & A tab versus spaces of the same width & Leading indentation, at the field's declared tab width \\
W9 & Empty-value equivalence & Empty options of drop-downs and inputs \\
W10 & Rich text compared by paragraph & Fields declared as paragraphs \\
\bottomrule
\end{tabularx}
\end{table}

\paragraph{Exclusions.}
Tasks that the driver cannot complete during validation on the original (\cref{sec:c4b}), non-visible checks, and checks whose required controls never appear in any demonstration recording are excluded uniformly for every rebuild (\cref{sec:gt}) without modifying upstream frozen answers.
Any task left without an outcome check after pre-release exclusions is omitted from the released \NumHeldoutEval{}-task suite, so all seven evaluated models are graded on the identical \NumHeldoutEval{} held-out tasks (\cref{tab:gcross}).

\subsection{Scoring Rule and Variants}
\label{sec:d5}
\paragraph{Released scoring rules.}
A held-out task passes when every step executes and every scored check passes under exact field-type comparators augmented by our closed, audited \NumEquivRules{}-rule display-equivalence suite (\cref{sec:d4}, \cref{tab:g0}; pre-tolerance exact matching is reported alongside in \cref{tab:d5}).
We report two complementary headline metrics (\cref{sec:gt}):
(i)~\TaskPass{} (\cref{eq:score}), macro-averaged over the \NumAppsEval{} evaluated applications, which requires every step and check of a multi-step task to succeed; and
(ii)~\FuncPass{} (\cref{eq:bench}), which deduplicates repeated checks of the same functional assertion fingerprint across tasks before averaging per application, separating atomic functional pass rate from end-to-end chain reliability.
Checks excluded under \cref{sec:d4} leave the task's check set, and a task left without an outcome check is not scored.

\paragraph{Variants.}
\Cref{tab:d5} compares all seven evaluated models across six scoring rules on the \NumAppsEval{} applications.
The seven-model ranking is completely invariant ($\tau=1.000$) across all six scoring rules---released \TaskPass{}, strict pre-tolerance exact matching, \FuncPass{}, assertion pass rate, unweighted pooled \TaskPass{} across all scored held-out tasks, and structure-check-only scoring.
\begin{table*}[t]
\centering
\footnotesize
\setlength{\tabcolsep}{4pt}
\caption{\textbf{Ranking robustness across six scoring rules on the \NumApps{}-application suite} (\%). \emph{\TaskPass{} (released)}: macro-averaged end-to-end task pass under the \NumEquivRules{}-rule display-equivalence suite. \emph{Strict exact match}: task pass prior to display-equivalence tolerances. \emph{\FuncPass}: macro-averaged pass rate over distinct functional assertions. \emph{Assertion pass}: macro-averaged unweighted assertion pass rate. \emph{Pooled \TaskPass}: unweighted pass rate across all scored held-out tasks. \emph{Structure checks only}: pooled pass rate ignoring outcomes. $\Delta_{1,2}$: gap between the first- and second-ranked models under each rule (pp); $\tau$: Kendall's $\tau$ against released \TaskPass. Every scoring variant yields an identical seven-agent ordering ($\tau=1.000$).}
\label{tab:d5}
\begin{tabularx}{\textwidth}{@{}Xccccccccc@{}}
\toprule
\textbf{Scoring Rule} & \textbf{G63} & \textbf{O55} & \textbf{G61} & \textbf{DS} & \textbf{Muse} & \textbf{GLM} & \textbf{Hy4} & $\Delta_{1,2}$ & $\tau$ \\
\midrule
\rowcolor{oursrow}\textbf{\TaskPass{} (released)} & 37.6 & 30.1 & 22.8 & 9.7 & 7.1 & 4.5 & 2.0 & 7.4 & \textbf{1.000} \\
Strict exact match (pre-tolerance) & 34.5 & 27.6 & 19.5 & 8.1 & 6.0 & 3.7 & 1.6 & 6.8 & 1.000 \\
\FuncPass{} (distinct assertions) & 61.9 & 51.8 & 48.6 & 32.0 & 21.8 & 17.1 & 13.4 & 10.1 & 1.000 \\
Assertion pass (unweighted) & 64.3 & 55.5 & 52.9 & 35.9 & 25.0 & 20.4 & 17.1 & 8.8 & 1.000 \\
Pooled \TaskPass{} (all scored tasks) & 35.6 & 31.0 & 20.7 & 10.4 & 8.3 & 5.0 & 1.9 & 4.6 & 1.000 \\
Structure checks only & 71.6 & 70.1 & 64.6 & 49.2 & 33.9 & 28.5 & 27.9 & 1.6 & 1.000 \\
\bottomrule
\end{tabularx}
\end{table*}

\subsection{Shared Grading for All Agents}
\label{sec:d6}
The same frozen ID-anchored driver, comparators, answers, and exclusions grade all seven rebuilds of an application (\cref{sec:c4b,sec:d1,sec:d4}), and no LLM runs during grading.

\subsection{Intervals}
\label{sec:d7}
Intervals over the \NumAppsEval{} applications are 95\% BCa bootstrap intervals~\cite{efron1987bca} (10{,}000 resamples, fixed seed~42); for the three ablations on the 10-application subset, \cref{sec:ablation} and \cref{sec:i} report 95\% percentile bootstrap intervals.

\subsection{Paired Tests and Rank Agreement}
\label{sec:d8}
Paired comparisons between two agents use two-sided exact sign tests over the \NumAppsEval{} applications with ties dropped (\cref{tab:f4}).
Agreement between rankings of the seven agents is measured by Kendall's $\tau$ (\cref{tab:d5}; \cref{sec:f3}).

\subsection{Within-Application Correlations}
\label{sec:d9}
Process-level analyses (\cref{sec:h4}) compute Spearman's rank correlation $\rho$ across the seven agents within each application, test the median correlation against zero using a two-sided Wilcoxon signed-rank test, and report 95\% BCa bootstrap confidence intervals for the mean within-application correlation alongside the median (\cref{tab:h4}).

\section{Evaluation Protocol}
\label{sec:e}
\Cref{sec:setup} summarizes the protocol; this section specifies the virtual-machine environments (\cref{sec:e1}), network isolation (\cref{sec:e2}), unified native-harness alignment (\cref{sec:e3}), and evaluated agents (\cref{sec:e4}).
\begin{table*}[t]
\centering
\footnotesize
\setlength{\tabcolsep}{0pt}
\caption{\textbf{Evaluated models and official native coding harnesses} (\cref{sec:e4}). Every model runs at its highest upstream-supported reasoning budget under native context compaction with up to eight concurrent sub-agents at nesting depth~1 inside offline isolated VMs. Exact pinned harness versions, context-compaction parameters, and sanitized launch templates are provided in \texttt{config/} of our released repository.}
\label{tab:e4}
\begin{tabular*}{\textwidth}{@{\extracolsep{\fill}}lll@{}}
\toprule
\textbf{Model} & \textbf{Native Harness} & \textbf{Ref.} \\
\midrule
\Gastra & Codex CLI & \cite{openai2026codexcli,openai2026gpt63astra} \\
\Ofive & Claude Code & \cite{anthropic2026claudecode,anthropic2026opus55} \\
\Gsix & Codex CLI & \cite{openai2026codexcli,openai2026gpt61sol} \\
\midrule
\Mds & DeepSeek Harness (\texttt{dsh}) & \cite{deepseek2026v41flash} \\
\Mmuse & Muse Code & \cite{meta2026musespark13} \\
\Mglm & ZCode & \cite{zai2026glm53flash} \\
\Mhy & CodeBuddy Code & \cite{tencent2026hy4} \\
\bottomrule
\end{tabular*}
\end{table*}

\subsection{Virtual Machine Environments}
\label{sec:e1}
Benchmark construction, recreation, and replay run on three strictly separated Windows virtual-machine roles, all configured with a fixed $1280\times 800$ desktop matching the recording viewport and a pinned browser runtime with automatic updates disabled.
\paragraph{Recreation VM.}
Each rebuild runs on its own isolated virtual machine containing no copy of any original application, pre-installed with standard Python, Node.js, Git, video/image utilities, and Windows desktop build toolchains.
The recordings and seven-column control-ID table are mounted read-only; the agent writes its catalog, self-test log (\cref{sec:k1}), and rebuild under the working directory and terminates by creating an empty completion signal (\cref{tab:g0}), after which the rebuild is frozen and exported.
Standard local browser (Chrome DevTools Protocol) and Windows UI Automation tools are available on the machine for live self-testing rather than as custom harness extensions.
\paragraph{Construction and Replay VMs.}
\forge runs offline on a dedicated construction VM with controlled access to the target application during task construction and screen capture.
Grading runs on a separate Replay VM holding zero LLM credentials, zero agent harnesses, and zero external network routes; it launches each frozen rebuild locally and executes the frozen ID-anchored driver deterministically.

\subsection{Network Isolation}
\label{sec:e2}
Neither the Recreation VM nor the Replay VM has a route to the public internet.
On the Recreation VM, network egress is restricted to model inference and offline package mirrors while blocking all other traffic, including the hostnames of every original application.
Web-access tools are also disabled inside every harness configuration.

\subsection{Native-Harness Alignment and Budget}
\label{sec:e3}
Rather than forcing heterogeneous models into a single foreign scaffold, each model is evaluated inside its official native coding harness with locked package versions and automatic updates disabled (\cref{tab:e4}).
To ensure fair cross-agent comparison, every harness obeys a unified alignment protocol:
(i)~single-model lock, so every main, sub-agent, and compaction request uses the evaluated model only;
(ii)~highest upstream-supported reasoning budget;
(iii)~native context compaction within each harness's default context window;
(iv)~up to eight concurrent sub-agents with nesting depth capped at one;
(v)~non-interactive autonomous execution with web search, external tool plugins, and cross-session memory disabled; and
(vi)~a 48-hour wall-clock budget per application, after which any unfinished rebuild is frozen and scored as delivered (delivering no runnable rebuild scores~0).
Every agent receives the identical brief and control-ID table (\cref{sec:k1}).
Because authentic native harnesses retain their own system prompts, tool implementations, and native context compaction policies (exact pinned client versions and compaction parameters are documented in the released configuration templates), we compare each model inside its official native configuration and isolate scaffold effects separately in \cref{sec:i3}.

\subsection{Evaluated Agents}
\label{sec:e4}
\Cref{tab:e4} lists each evaluated model alongside its official native coding harness; all seven models run at their highest upstream-supported reasoning budget.
Sanitized configuration templates---including exact pinned harness versions and context-compaction settings---are released in our repository (\texttt{config/}).

\section{Extended Main Results}
\label{sec:f}
This section expands \cref{tab:main} and \cref{fig:main_scores}: application-level completeness (\cref{sec:f1}), domain and platform breakdowns (\cref{sec:f2}), ranking robustness (\cref{sec:f3}), paired comparisons (\cref{sec:f4}), check-level rates (\cref{sec:f5}), and per-application dual-metric scores (\cref{sec:f_perapp}).

\subsection{Application-Level Completeness (CCDF)}
\label{sec:f1}
\begin{figure}[t]
\centering
\includegraphics[width=\linewidth]{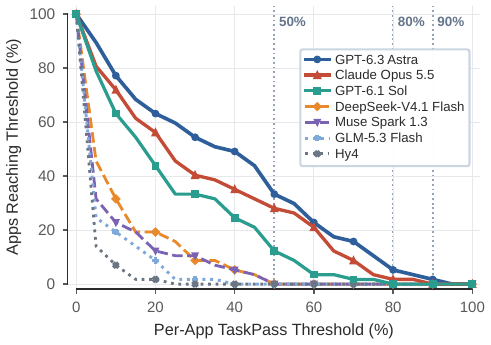}
\caption{\textbf{Application-level reconstruction completeness (CCDF) over the \NumAppsEval{} applications.} Share of applications on which each model reaches at least a given \TaskPass{} threshold, evaluated at 5\% increments (solid: top-three tier; dashed/dotted: lower-four tier). Vertical markers highlight 50\%, 80\%, and 90\% completeness: only \Gastra{} (\AnGeEightyGa{}, three apps; \AnGeNinetyGa{} at 90\%) and \Ofive{} (\AnGeEightyO{}, one app) reach 80\%, and no lower-tier model reaches 50\%.}
\label{fig:ccdf}
\end{figure}
\Cref{fig:ccdf} plots the complementary cumulative distribution function (CCDF) of per-application \TaskPass{} across all \NumAppsEval{} applications.
Even the strongest agent, \Gastra, achieves $\ge 50\%$ \TaskPass{} on only \AnGeFiftyGa{} of applications, $\ge 80\%$ on \AnGeEightyGa{}, and $\ge 90\%$ on \AnGeNinetyGa{}; \Ofive{} reaches $\ge 50\%$ on \AnGeFiftyO{} and \Gsix{} on \AnGeFiftyG{}, while none of the four lower-tier agents reaches $50\%$ on a single application, and among the remaining models only \Ofive{} crosses $80\%$ (\AnGeEightyO{}, one application).

\subsection{Scores by Domain and Platform}
\label{sec:f2}
The domain columns of \cref{tab:main} are macro-averages over the \AnNumDomA, \AnNumDomB, \AnNumDomC, \AnNumDomD, \AnNumDomE, and \AnNumDomF{} evaluated applications of domains A--F.
\Gastra{} leads five of six domains (A--E), while \Ofive{} leads Calculators (Domain~F, \AnDomFO{}\% vs.\ \AnDomFGa{}\%) and ranks second across Data, Finance, Content, and Developer tools (with \Gsix{} virtually tied on Planning at \AnDomAG{}\% vs.\ \AnDomAO{}\%).
Across platforms (\cref{tab:f5}, \cref{fig:main_scores}b), every agent scores highest on Web tools (\NumWeb{} apps), lower on SaaS products (\NumSaaS{} apps), and lowest on Windows Desktop applications (\NumDesktop{} apps).

\subsection{Robustness of the Ranking}
\label{sec:f3}
\paragraph{Leaving one application out.}
Removing any single application from the \NumAppsEval{} suite and recomputing macro-averages leaves the entire seven-agent ordering strictly unchanged (minimum Kendall's $\tau=\AnLooTauMin$ across all \NumAppsEval{} leave-one-out subsets).
\paragraph{Scoring rules.}
\Cref{sec:d5} (\cref{tab:d5}) confirms $\tau=1.000$ across all six scoring rules, including strict pre-tolerance exact matching, \FuncPass{}, pooled \TaskPass{}, and structure-check-only scoring.

\subsection{Paired Comparisons}
\label{sec:f4}
\begin{table*}[t]
\centering
\footnotesize
\setlength{\tabcolsep}{0pt}
\caption{\textbf{Paired comparisons between adjacent models across the \NumApps{}-application suite.} Wins / losses / ties (W / L / T) of model $a$ against model $b$ on \TaskPass{} and wins / losses (W / L, ties dropped) on \FuncPass{}; two-sided exact sign test with ties dropped; mean and median paired difference $a-b$ in percentage points (pp).}
\label{tab:f4}
\begin{tabular*}{\textwidth}{@{\extracolsep{\fill}}llcccccc@{}}
\toprule
 & & \multicolumn{4}{c}{\textbf{\TaskPass}} & \multicolumn{2}{c}{\textbf{\FuncPass}} \\
\cmidrule(lr){3-6}\cmidrule(l){7-8}
\textbf{Model $a$} & \textbf{Model $b$} & \textbf{W / L / T} & \textbf{Sign $p$} & \textbf{Mean (pp)} & \textbf{Med.\ (pp)} & \textbf{W / L} & \textbf{Sign $p$} \\
\midrule
\Gastra & \Ofive & 39 / 16 / 2 & $0.0027$ & $+7.4$ & $+5.5$ & 40 / 17 & $0.0032$ \\
\Ofive & \Gsix & 33 / 22 / 2 & $0.18$ & $+7.3$ & $+2.7$ & 33 / 24 & $0.29$ \\
\Gsix & \Mds & 49 / 7 / 1 & $<10^{-7}$ & $+13.1$ & $+7.4$ & 44 / 13 & $<10^{-4}$ \\
\Mds & \Mmuse & 29 / 16 / 12 & $0.072$ & $+2.5$ & $+0.6$ & 38 / 17 & $0.0065$ \\
\Mmuse & \Mglm & 25 / 11 / 21 & $0.029$ & $+2.6$ & $0.0$ & 36 / 15 & $0.0046$ \\
\Mglm & \Mhy & 23 / 7 / 27 & $0.0052$ & $+2.6$ & $0.0$ & 32 / 21 & $0.17$ \\
\bottomrule
\end{tabular*}
\end{table*}
\Cref{tab:f4} reports two-sided exact sign tests between adjacent rows of \cref{tab:main} on both \TaskPass{} and \FuncPass{}.
Both key separations are highly consistent across applications: \Gastra{} beats \Ofive{} on \AnWinsGaO{} apps on \TaskPass{} ($\AnSignpGaO$) and \AnWinsGaODedup{} on \FuncPass{} ($\AnSignpGaODedup$), and \Gsix{} beats \Mds{} across the tier split on \AnWinsGDs{} apps ($\AnSignpGDs$).
Between ranks 2 and 3, \Ofive{} leads \Gsix{} by \AnLeadOG{}\,pp in macro mean and wins \AnWinsOG{} apps, though the two-sided sign test is not statistically significant ($\AnSignpOG$) due to per-application dispersion.

\subsection{ID Grounding, Check Pass Rates, and Platform Summary}
\label{sec:f5}
\begin{table*}[t]
\centering
\footnotesize
\setlength{\tabcolsep}{0pt}
\caption{\textbf{ID grounding, check pass rates, and platform \TaskPass{} per model} (\%; expands \cref{fig:main_scores}b and \cref{fig:failures}a). \emph{ID Ground.}: share of scored tasks reaching outcome evaluation without structural ID-binding failure or execution abort (F1--F3 or Timeout/Other; \cref{tab:g0}). \emph{Structure} / \emph{Outcome}: pooled check pass rates. \emph{\CondFail}: outcome checks failing after every preceding step and structure check succeeds. Right: \TaskPass{} macro-averaged over Web (26), SaaS (18), and Windows Desktop (13) applications.}
\label{tab:f5}
\begin{tabular*}{\textwidth}{@{\extracolsep{\fill}}lccccccc@{}}
\toprule
 & \multicolumn{4}{c}{\textbf{Execution funnel \& check rates (\%)}} & \multicolumn{3}{c}{\textbf{\TaskPass{} by platform (\%)}} \\
\cmidrule(lr){2-5}\cmidrule(l){6-8}
\textbf{Model} & \textbf{ID Ground.} & \textbf{Structure} & \textbf{Outcome} & \textbf{\CondFail} & \textbf{Web (26)} & \textbf{SaaS (18)} & \textbf{Desktop (13)} \\
\midrule
\Gastra & 77.2 & 71.6 & 56.8 & 21.7 & 46.8 & 39.9 & 15.9 \\
\Ofive & 70.7 & 70.1 & 51.8 & 23.6 & 44.6 & 20.5 & 14.5 \\
\Gsix & 67.3 & 64.6 & 45.5 & 31.5 & 30.0 & 19.7 & 12.6 \\
\midrule
\Mds & 57.1 & 49.2 & 29.2 & 41.6 & 15.7 & 6.2 & 2.4 \\
\Mmuse & 39.6 & 33.9 & 19.5 & 45.0 & 12.6 & 3.2 & 1.7 \\
\Mglm & 40.0 & 28.5 & 16.1 & 50.2 & 7.5 & 3.3 & 0.2 \\
\Mhy & 35.7 & 27.9 & 11.6 & 62.9 & 3.6 & 0.7 & 0.5 \\
\bottomrule
\end{tabular*}
\end{table*}
\Cref{tab:f5} summarizes ID grounding, pooled structure and outcome check rates, \CondFail{}, and Web/SaaS/Desktop \TaskPass{} for all seven models, expanding \cref{fig:main_scores}b and \cref{fig:failures}a.
Across every model, structure pass exceeds outcome pass by 12--20\,pp, and \CondFail{} separates the top three models (\AnCondFailGa{}--\AnCondFailG{}) sharply from the lower four (\AnCondFailDs{}--\AnCondFailHy{}).

\subsection{Per-Application Headline Scores}
\label{sec:f_perapp}
\begin{table*}[t]
\centering
\scriptsize
\setlength{\tabcolsep}{3.4pt}
\renewcommand{\arraystretch}{0.95}
\caption{\textbf{Per-application \TaskPass{} (\%) across all seven agents on \bench{}} (\NumApps{} applications; expands \cref{tab:main}). Columns: G63~\Gastra, O55~\Ofive, G61~\Gsix, DS~\Mds, Muse~\Mmuse, GLM~\Mglm, Hy4~\Mhy{} (native harnesses as in \cref{tab:main}). Rows are grouped by domain A--F (\cref{tab:b1}). Bold marks the highest score(s) per row; the macro-average row reproduces the \TaskPass{} column of \cref{tab:main}.}
\label{tab:f1_tp}
\begin{tabular*}{\textwidth}{@{\extracolsep{\fill}}llclrrrrrrr@{}}
\toprule
\textbf{Code} & \textbf{Application} & \textbf{Dom.} & \textbf{Platform} & \textbf{G63} & \textbf{O55} & \textbf{G61} & \textbf{DS} & \textbf{Muse} & \textbf{GLM} & \textbf{Hy4} \\
\midrule
ADO & Any.do & A & SaaS & \textbf{55.6} & \textbf{55.6} & 46.9 & 47.5 & 5.0 & 38.1 & 0.0 \\
ASN & Asana & A & SaaS & \textbf{63.0} & 60.1 & 2.6 & 1.8 & 1.1 & 0.0 & 0.0 \\
BTX & Bitrix24 & A & SaaS & \textbf{28.3} & 18.4 & 21.7 & 0.0 & 0.0 & 0.0 & 0.0 \\
BRB & Brabio! & A & SaaS & 6.7 & 1.2 & \textbf{17.0} & 0.0 & 0.0 & 0.0 & 0.0 \\
CKV & Checkvist & A & SaaS & \textbf{46.7} & 23.4 & 22.6 & 8.8 & 10.9 & 2.9 & 0.7 \\
CKU & ClickUp & A & Desktop & 0.0 & \textbf{1.2} & 0.0 & 0.0 & 0.0 & 0.0 & 0.0 \\
DYN & Dynalist & A & Desktop & 16.2 & \textbf{64.8} & 42.9 & 1.9 & 0.9 & 1.9 & 0.0 \\
EVD & Everdo & A & Desktop & \textbf{63.9} & 15.1 & 45.4 & 14.0 & 16.9 & 0.0 & 6.4 \\
TMU & Teamup Calendar & A & SaaS & \textbf{41.7} & 10.2 & 35.2 & 13.0 & 19.4 & 5.6 & 0.0 \\
TTK & TickTick & A & Desktop & 9.1 & \textbf{14.8} & 0.9 & 0.0 & 0.0 & 0.0 & 0.0 \\
TCP & TimeCamp & A & SaaS & \textbf{59.0} & 5.5 & 21.2 & 14.8 & 0.9 & 0.0 & 0.0 \\
TGL & Toggl Focus & A & SaaS & \textbf{18.2} & 13.7 & 15.2 & 0.0 & 6.5 & 3.0 & 3.0 \\
TRN & Tournify & A & SaaS & 4.0 & 0.0 & \textbf{36.0} & 0.0 & 0.0 & 0.0 & 0.0 \\
TRL & Trello & A & SaaS & \textbf{70.0} & 21.3 & 9.3 & 8.7 & 0.0 & 0.0 & 6.0 \\
WFY & WorkFlowy & A & SaaS & \textbf{48.3} & 46.6 & 39.0 & 5.9 & 0.0 & 0.0 & 0.0 \\
FMB & 123FormBuilder & B & SaaS & \textbf{27.8} & 12.4 & 3.1 & 0.0 & 1.0 & 2.1 & 0.0 \\
AIR & Airtable & B & SaaS & \textbf{77.1} & 0.0 & 3.8 & 0.0 & 0.0 & 0.0 & 0.0 \\
CCV & ConvertCSV & B & Web & \textbf{84.4} & 74.1 & 47.6 & 48.1 & 31.6 & 15.1 & 3.0 \\
IGP & iGradePlus & B & SaaS & \textbf{9.7} & 0.4 & 2.7 & 0.0 & 0.0 & 0.0 & 0.0 \\
SEA & SeaTable & B & SaaS & 12.1 & 0.0 & \textbf{52.1} & 4.2 & 0.0 & 0.0 & 0.0 \\
TBC & TableConvert & B & Web & 30.5 & 62.9 & \textbf{67.0} & 0.3 & 0.9 & 0.0 & 0.0 \\
TBG & Tables Generator & B & Web & 38.1 & \textbf{60.5} & 9.7 & 6.7 & 8.7 & 4.3 & 0.0 \\
AMC & Amortization-Calc & C & Web & \textbf{92.7} & 34.4 & 31.2 & 29.2 & 8.3 & 22.9 & 6.2 \\
GBG & Goodbudget & C & SaaS & \textbf{34.1} & 25.0 & 5.3 & 3.8 & 3.8 & 2.3 & 0.0 \\
KTS & Kittysplit & C & Web & \textbf{44.3} & 22.7 & 22.7 & 11.3 & 0.0 & 1.0 & 0.0 \\
MCL & Money Calendar & C & Desktop & \textbf{8.7} & 1.2 & 5.8 & 4.0 & 2.9 & 1.2 & 0.0 \\
QJI & Qianji & C & Desktop & \textbf{1.6} & 0.0 & \textbf{1.6} & 0.0 & 0.0 & 0.0 & 0.0 \\
ACE & AceText & D & Desktop & 14.3 & \textbf{27.1} & 18.1 & 2.3 & 0.0 & 0.0 & 0.0 \\
CCG & CodeCogs Equation Editor & D & Web & \textbf{22.8} & 11.4 & 13.2 & 3.6 & 1.2 & 4.2 & 2.4 \\
ENP & Enpass & D & Desktop & \textbf{13.2} & 6.9 & 7.4 & 0.0 & 1.1 & 0.0 & 0.0 \\
EVN & Evernote & D & SaaS & \textbf{40.6} & 24.5 & 14.8 & 1.3 & 0.7 & 5.8 & 3.2 \\
MTC & Mathcha & D & Web & \textbf{9.0} & 0.0 & 2.7 & 2.2 & 0.0 & 0.0 & 0.4 \\
MLN & Milanote & D & SaaS & \textbf{74.4} & 50.0 & 6.7 & 1.1 & 7.8 & 0.0 & 0.0 \\
MYI & MyInfo & D & Desktop & 13.5 & \textbf{39.4} & 1.9 & 0.0 & 0.0 & 0.0 & 0.0 \\
OBS & Obsidian & D & Desktop & \textbf{45.8} & 10.8 & 19.9 & 6.1 & 0.0 & 0.0 & 0.0 \\
PDX & PDF-XChange Editor & D & Desktop & 0.0 & 0.0 & \textbf{8.8} & 1.5 & 0.0 & 0.0 & 0.0 \\
SQD & SequenceDiagram.org & D & Web & 67.7 & \textbf{70.7} & 50.5 & 38.4 & 31.3 & 14.1 & 24.2 \\
BJS & BeJSON & E & Web & \textbf{45.4} & 21.4 & 17.0 & 35.8 & 16.6 & 5.7 & 13.1 \\
CBF & CodeBeautify & E & Web & \textbf{54.5} & 27.1 & 12.2 & 5.9 & 0.0 & 0.0 & 3.3 \\
CCS & Convert Case & E & Web & 14.6 & 23.5 & 20.7 & \textbf{26.3} & 1.1 & 0.4 & 0.0 \\
CSG & CSS Gradient & E & Web & \textbf{87.5} & 85.4 & 75.0 & 22.9 & 16.7 & 0.0 & 0.0 \\
DVG & Devglan Online Tools & E & Web & \textbf{76.3} & 70.6 & 55.2 & 41.2 & 44.4 & 22.9 & 7.2 \\
DFC & Diffchecker & E & Web & \textbf{24.4} & 6.1 & 12.2 & 0.0 & 0.0 & 0.0 & 0.0 \\
EPC & EpochConverter & E & Web & \textbf{56.7} & 47.2 & 47.2 & 12.6 & 22.8 & 0.0 & 2.4 \\
FRK & Fork & E & Desktop & \textbf{1.8} & 0.4 & 1.1 & 0.0 & 0.0 & 0.0 & 0.0 \\
FCF & FreeCodeFormat & E & Web & 54.7 & \textbf{59.2} & 0.2 & 23.2 & 0.2 & 3.6 & 0.0 \\
HTC & HTML Cleaner & E & Web & 9.0 & \textbf{63.0} & 5.0 & 7.0 & 0.0 & 0.0 & 0.0 \\
JSF & JSON Formatter & E & Web & 48.8 & \textbf{58.3} & 39.3 & 2.4 & 0.0 & 13.1 & 11.9 \\
MDT & MDtoText & E & Web & \textbf{46.0} & 43.2 & 40.5 & 10.8 & 2.7 & 0.0 & 0.0 \\
PMN & Postman & E & Desktop & \textbf{18.8} & 7.3 & 10.4 & 2.1 & 0.0 & 0.0 & 0.0 \\
WAC & WebAIM Contrast Checker & E & Web & \textbf{58.7} & 41.3 & 47.6 & 12.7 & 1.6 & 20.6 & 0.0 \\
BXQ & Boxentriq & F & Web & 63.2 & \textbf{69.1} & 59.6 & 4.8 & 47.2 & 10.1 & 4.8 \\
CAL & Calculator.net & F & Web & 26.3 & \textbf{37.8} & 1.9 & 1.2 & 1.5 & 0.6 & 0.0 \\
CSP & CalculatorSoup & F & Web & 9.2 & \textbf{19.6} & 18.6 & 5.5 & 10.3 & 18.7 & 2.4 \\
DCD & dCode & F & Web & \textbf{76.4} & 76.1 & 22.0 & 27.6 & 45.3 & 16.9 & 11.3 \\
OMN & Omni Calculator & F & Web & 4.5 & \textbf{8.1} & 6.5 & 1.4 & 0.2 & 0.0 & 0.0 \\
RPT & RapidTables & F & Web & \textbf{71.4} & 67.1 & 55.7 & 27.0 & 35.7 & 21.4 & 0.0 \\
\midrule
\multicolumn{4}{@{}l}{\textbf{Macro-average (\%)}} & \textbf{37.6} & 30.1 & 22.8 & 9.7 & 7.1 & 4.5 & 2.0 \\
\bottomrule
\end{tabular*}
\end{table*}
\begin{table*}[t]
\centering
\scriptsize
\setlength{\tabcolsep}{3.4pt}
\renewcommand{\arraystretch}{0.95}
\caption{\textbf{Per-application \FuncPass{} (\%) across all seven agents on \bench{}} (\NumApps{} applications; expands \cref{tab:main}). Columns follow \cref{tab:f1_tp} (G63~\Gastra, O55~\Ofive, G61~\Gsix, DS~\Mds, Muse~\Mmuse, GLM~\Mglm, Hy4~\Mhy). Rows are grouped by domain A--F (\cref{tab:b1}). Bold marks the highest score(s) per row; the macro-average row reproduces the \FuncPass{} column of \cref{tab:main}.}
\label{tab:f1_fp}
\begin{tabular*}{\textwidth}{@{\extracolsep{\fill}}llclrrrrrrr@{}}
\toprule
\textbf{Code} & \textbf{Application} & \textbf{Dom.} & \textbf{Platform} & \textbf{G63} & \textbf{O55} & \textbf{G61} & \textbf{DS} & \textbf{Muse} & \textbf{GLM} & \textbf{Hy4} \\
\midrule
ADO & Any.do & A & SaaS & \textbf{73.2} & 71.2 & 68.1 & 71.7 & 19.2 & 59.8 & 15.9 \\
ASN & Asana & A & SaaS & 79.8 & \textbf{86.1} & 42.8 & 26.2 & 26.8 & 9.9 & 3.6 \\
BTX & Bitrix24 & A & SaaS & \textbf{44.0} & 28.2 & 40.7 & 20.8 & 11.8 & 10.5 & 10.9 \\
BRB & Brabio! & A & SaaS & \textbf{37.7} & 22.2 & 34.1 & 2.5 & 4.4 & 2.6 & 0.7 \\
CKV & Checkvist & A & SaaS & \textbf{84.5} & 49.4 & 67.9 & 37.3 & 40.2 & 18.4 & 25.9 \\
CKU & ClickUp & A & Desktop & 8.2 & \textbf{35.4} & 0.6 & 2.9 & 2.9 & 0.7 & 16.3 \\
DYN & Dynalist & A & Desktop & 44.5 & \textbf{77.5} & 77.0 & 8.1 & 7.6 & 3.4 & 1.6 \\
EVD & Everdo & A & Desktop & 76.8 & 32.4 & \textbf{78.8} & 54.8 & 60.4 & 10.2 & 29.0 \\
TMU & Teamup Calendar & A & SaaS & \textbf{54.6} & 31.7 & 52.3 & 52.0 & 36.4 & 17.2 & 7.9 \\
TTK & TickTick & A & Desktop & \textbf{36.0} & 34.2 & 27.8 & 4.0 & 3.0 & 4.3 & 4.4 \\
TCP & TimeCamp & A & SaaS & \textbf{79.6} & 37.8 & 50.5 & 70.5 & 12.8 & 1.0 & 4.4 \\
TGL & Toggl Focus & A & SaaS & \textbf{58.2} & 20.8 & 40.9 & 3.1 & 24.5 & 2.2 & 8.1 \\
TRN & Tournify & A & SaaS & 9.8 & 0.0 & \textbf{61.2} & 0.0 & 0.0 & 0.0 & 0.0 \\
TRL & Trello & A & SaaS & \textbf{86.7} & 22.5 & 15.4 & 13.3 & 0.0 & 0.0 & 7.4 \\
WFY & WorkFlowy & A & SaaS & 75.6 & \textbf{80.9} & 80.2 & 41.9 & 25.2 & 9.7 & 3.7 \\
FMB & 123FormBuilder & B & SaaS & \textbf{51.8} & 42.0 & 38.1 & 23.6 & 13.8 & 13.2 & 9.4 \\
AIR & Airtable & B & SaaS & \textbf{94.0} & 0.0 & 22.6 & 0.0 & 0.0 & 0.0 & 0.0 \\
CCV & ConvertCSV & B & Web & \textbf{85.9} & 81.5 & 63.0 & 67.1 & 40.2 & 35.9 & 22.1 \\
IGP & iGradePlus & B & SaaS & \textbf{39.8} & 11.9 & 19.3 & 10.8 & 7.4 & 1.5 & 3.6 \\
SEA & SeaTable & B & SaaS & \textbf{55.1} & 0.0 & 47.0 & 26.9 & 0.0 & 0.0 & 14.7 \\
TBC & TableConvert & B & Web & 80.1 & 83.4 & \textbf{89.1} & 49.6 & 43.1 & 28.9 & 10.8 \\
TBG & Tables Generator & B & Web & 76.5 & \textbf{78.5} & 65.9 & 46.7 & 47.8 & 34.9 & 43.1 \\
AMC & Amortization-Calc & C & Web & \textbf{96.2} & 88.1 & 78.3 & 84.6 & 23.6 & 56.5 & 37.4 \\
GBG & Goodbudget & C & SaaS & \textbf{76.0} & 72.7 & 29.9 & 40.1 & 42.9 & 29.5 & 0.3 \\
KTS & Kittysplit & C & Web & \textbf{77.8} & 69.2 & 70.1 & 62.0 & 2.1 & 40.4 & 37.9 \\
MCL & Money Calendar & C & Desktop & \textbf{59.6} & 11.8 & 8.9 & 7.9 & 6.5 & 9.1 & 5.9 \\
QJI & Qianji & C & Desktop & \textbf{35.9} & 22.7 & 33.5 & 2.3 & 2.9 & 5.3 & 0.0 \\
ACE & AceText & D & Desktop & 68.7 & \textbf{78.8} & 72.6 & 26.7 & 0.0 & 1.8 & 0.0 \\
CCG & CodeCogs Equation Editor & D & Web & \textbf{51.4} & 42.7 & 38.5 & 17.8 & 9.9 & 24.5 & 9.9 \\
ENP & Enpass & D & Desktop & \textbf{40.5} & 20.4 & 24.7 & 4.1 & 11.9 & 2.4 & 0.4 \\
EVN & Evernote & D & SaaS & \textbf{65.3} & 47.4 & 59.4 & 17.7 & 25.9 & 25.7 & 25.1 \\
MTC & Mathcha & D & Web & \textbf{19.3} & 0.0 & 13.9 & 18.1 & 0.0 & 3.7 & 5.1 \\
MLN & Milanote & D & SaaS & \textbf{83.2} & 66.8 & 18.4 & 20.7 & 20.4 & 6.9 & 5.1 \\
MYI & MyInfo & D & Desktop & 47.5 & \textbf{59.0} & 13.4 & 11.1 & 13.5 & 9.3 & 2.8 \\
OBS & Obsidian & D & Desktop & \textbf{66.1} & 52.5 & 58.9 & 50.2 & 0.2 & 1.9 & 0.0 \\
PDX & PDF-XChange Editor & D & Desktop & 7.2 & 4.2 & \textbf{25.3} & 14.2 & 6.3 & 5.8 & 0.0 \\
SQD & SequenceDiagram.org & D & Web & \textbf{87.0} & 76.1 & 72.8 & 67.6 & 66.2 & 53.5 & 59.0 \\
BJS & BeJSON & E & Web & \textbf{68.2} & 51.3 & 42.8 & 55.6 & 41.4 & 17.2 & 36.0 \\
CBF & CodeBeautify & E & Web & \textbf{81.2} & 51.1 & 42.6 & 10.2 & 0.0 & 0.0 & 9.1 \\
CCS & Convert Case & E & Web & 30.8 & 48.9 & 49.6 & \textbf{57.7} & 1.3 & 0.3 & 0.0 \\
CSG & CSS Gradient & E & Web & 97.7 & \textbf{98.3} & 97.5 & 90.4 & 78.9 & 47.1 & 57.5 \\
DVG & Devglan Online Tools & E & Web & \textbf{89.2} & 84.4 & 71.2 & 37.8 & 46.8 & 35.9 & 11.5 \\
DFC & Diffchecker & E & Web & \textbf{64.7} & 35.7 & 44.0 & 29.1 & 16.5 & 13.1 & 14.0 \\
EPC & EpochConverter & E & Web & \textbf{80.6} & 79.3 & 75.1 & 55.4 & 66.5 & 16.3 & 36.8 \\
FRK & Fork & E & Desktop & \textbf{11.3} & 6.9 & 6.7 & 3.2 & 0.4 & 0.2 & 0.2 \\
FCF & FreeCodeFormat & E & Web & 83.0 & \textbf{84.2} & 0.2 & 50.2 & 0.7 & 5.8 & 0.0 \\
HTC & HTML Cleaner & E & Web & 50.0 & \textbf{86.3} & 48.4 & 31.1 & 3.8 & 27.5 & 19.1 \\
JSF & JSON Formatter & E & Web & 82.9 & \textbf{88.5} & 80.2 & 14.6 & 1.7 & 37.7 & 29.1 \\
MDT & MDtoText & E & Web & \textbf{70.5} & 66.1 & 67.8 & 62.4 & 39.6 & 1.2 & 7.1 \\
PMN & Postman & E & Desktop & 35.4 & 24.9 & \textbf{66.4} & 13.5 & 0.0 & 0.0 & 19.8 \\
WAC & WebAIM Contrast Checker & E & Web & \textbf{90.7} & 84.3 & 85.8 & 57.7 & 43.4 & 76.5 & 6.3 \\
BXQ & Boxentriq & F & Web & 64.5 & \textbf{85.5} & 79.8 & 16.0 & 69.1 & 23.4 & 34.1 \\
CAL & Calculator.net & F & Web & 62.0 & \textbf{70.1} & 6.5 & 7.8 & 4.6 & 1.5 & 0.1 \\
CSP & CalculatorSoup & F & Web & 42.7 & \textbf{57.4} & 54.3 & 24.5 & 38.4 & 42.3 & 25.7 \\
DCD & dCode & F & Web & \textbf{87.8} & 87.2 & 35.0 & 44.6 & 52.8 & 41.3 & 27.2 \\
OMN & Omni Calculator & F & Web & 38.0 & \textbf{44.0} & 42.9 & 26.9 & 12.4 & 0.0 & 0.0 \\
RPT & RapidTables & F & Web & \textbf{82.0} & 76.2 & 70.8 & 58.4 & 62.7 & 46.4 & 0.0 \\
\midrule
\multicolumn{4}{@{}l}{\textbf{Macro-average (\%)}} & \textbf{61.9} & 51.8 & 48.6 & 32.0 & 21.8 & 17.1 & 13.4 \\
\bottomrule
\end{tabular*}
\end{table*}
\Cref{tab:f1_tp,tab:f1_fp} report the complete per-application breakdown across all seven agents for both headline metrics---\TaskPass{} and \FuncPass{}---grouped by domains A--F (\cref{tab:b1}).
Across individual applications, \Gastra{} wins or ties for the highest score on the majority of applications on both metrics, while the \FuncPass{} matrix (\cref{tab:f1_fp}) highlights where lower-tier agents recover partial atomic functionality (\eg, 45\%--75\% \FuncPass{} on self-contained Web utilities) despite remaining below 15\% strict end-to-end \TaskPass{} (\cref{tab:f1_tp}).

\section{Failure Analysis Details}
\label{sec:g}
This section expands the artifact-level failure analysis of \cref{sec:failures}: the formal definitions of headline metrics and failure categories (\cref{tab:g0}), platform-stratified ID grounding versus \CondFail{} (\cref{sec:g1}), \CondFail{} definitions (\cref{sec:g2}), the deterministic five-category decomposition of all \NumFailedTasks{} failed tasks (\cref{sec:g6}), and workflow horizon complexity (\cref{sec:g7}).
All metrics are computed strictly from frozen deterministic replay traces with zero LLM judges.
\begin{table*}[t]
\centering
\footnotesize
\setlength{\tabcolsep}{5pt}
\renewcommand{\arraystretch}{1.16}
\caption{\textbf{Formal metric and failure-taxonomy definitions.} Academic terms used throughout the paper mapped to the deterministic replay statuses and operational definitions emitted by the evaluation suite.}
\label{tab:g0}
\begin{tabularx}{\textwidth}{@{} >{\raggedright\arraybackslash}p{3.2cm} >{\raggedright\arraybackslash}p{3.8cm} >{\raggedright\arraybackslash}X @{}}
\toprule
\textbf{Paper Term} & \textbf{Replay Status / Artifact} & \textbf{Deterministic Operational Definition} \\
\midrule
\rowcolor{grouprow}\multicolumn{3}{@{}l}{\textit{Headline evaluation metrics (\cref{sec:gt})}} \\
\TaskPass & Macro task pass & Unweighted macro-average of per-application end-to-end held-out task pass rates ($s_a=|Q_a|^{-1}\sum_{q\in Q_a}y_q$) across \NumApps{} applications under the closed \NumEquivRules{}-rule display-equivalence suite (families W1--W10, \cref{tab:d4equiv}). \\
\FuncPass & Deduplicated assertion pass & Macro-average pass rate over deduplicated independent functional assertion fingerprints per application, isolating feature breadth from chain length. \\
ID Grounding (\emph{ID Grd.}) & Structural reachability rate & Share of scored tasks reaching outcome evaluation without structural ID-binding failure or execution abort (\ie, passing or failing solely at F4/F5). \\
\CondFail & Conditional outcome failure & Share of outcome checks failing despite every preceding interaction step and structure check in the task passing. \\
\midrule
\rowcolor{grouprow}\multicolumn{3}{@{}l}{\textit{Five-category failure taxonomy (\cref{sec:failures}; mapped from first failing step per task)}} \\
\textbf{F1~Launch/Reset} & \texttt{RESET\_FAIL} & Frozen rebuild crashes at startup, fails to serve/open, or fails clean-state reset before interaction begins. \\
\textbf{F2~Missing Control} & \texttt{NOT\_FOUND} & Required control or view declared in the control-ID table is absent from the rebuild's DOM or UIA tree. \\
\textbf{F3~Layout/Binding} & \texttt{AMBIGUOUS}, \texttt{COVERED}, \texttt{NOT\_VISIBLE} & Control exists in the tree but violates ID uniqueness, visibility, or unobstructed hit-testing (duplicate ID, occlusion, or hidden state). \\
\textbf{F4~Unwired Output} & \texttt{READ\_EMPTY} & All interaction steps and structure checks pass, but the inspected user-visible output channel is blank or unwired. \\
\textbf{F5~Logic Mismatch} & \texttt{READ\_MISMATCH} & All steps pass and a non-empty value is rendered, but it disagrees with the frozen ground truth due to wrong inferred rules or persistent state. \\
\textbf{Timeout/Other} & \texttt{TIMEOUT}, driver exceptions & Residual non-execution after launch hang, hard step/task timeouts, or rebuild contract exceptions; transparently reported in \cref{tab:g6} and never credited as passed. \\
\midrule
\rowcolor{grouprow}\multicolumn{3}{@{}l}{\textit{Artifacts, protocol, and process terms (\cref{sec:bench,sec:experiments})}} \\
ID-Anchored Driver & Frozen replay driver & Deterministic black-box replay script per application operating exclusively through declared control IDs under the one-path invariant. \\
Control-ID Table & \texttt{REPLICA\_VIEW.tsv} & Seven-column read-only table declaring visible control IDs (\texttt{data-testid} on Web/Electron; \texttt{AutomationId} on native Windows) without behavioral logic. \\
Completion Signal & \texttt{DONE} sentinel & Empty file created by the agent to freeze its rebuild prior to the 48-hour wall-clock cap. \\
Ablation Subset & 10-app subset & Ten stratified applications (5~Web, 2~SaaS, 3~Desktop) fixed in advance for all three controlled ablations (\cref{sec:b5}). \\
\bottomrule
\end{tabularx}
\end{table*}

\subsection{Platform Stratification: Web/SaaS vs.\ Desktop}
\label{sec:g1}
A central validity question for ID-anchored evaluation is whether failures stem from platform-specific ID binding (browser DOM IDs vs.\ Windows UI Automation IDs) rather than latent model inference.
\Cref{tab:gplat} stratifies ID grounding, \CondFail{}, and \FuncPass{} across Web tools (\NumWeb{} apps), SaaS products (\NumSaaS{} apps), and Windows Desktop applications (\NumDesktop{} apps).
While Desktop ID grounding is lower than Web across all models (reflecting harder native Windows framework construction and UI Automation binding as a co-bottleneck), \CondFail{} \emph{given} successful ID grounding exhibits the exact same capability-tier gap on every platform: 18.8\%--\AnCondDeskGNum{}\% across the top three models versus \AnCondWebDsNum{}\%--\AnCondDeskGlmNum{}\% across the lower four.
Even on Web tools where the top three models (\Gastra, \Ofive, and \Gsix) ground 73.8\%--85.0\% of control IDs, \AnCondWebONum{}\%--\AnCondWebGNum{}\% of outcome checks still fail after all preceding steps succeed.
\begin{table*}[t]
\centering
\footnotesize
\setlength{\tabcolsep}{0pt}
\caption{\textbf{Platform-stratified ID grounding, \CondFail, and \FuncPass} (\%). Web (26 apps) and SaaS (18 apps) bind controls via browser DOM IDs; Windows Desktop (13 apps) binds via OS UI Automation IDs (\cref{tab:g0}). While Desktop exhibits lower ID grounding than Web across all models, \CondFail{} preserves the same top-three vs.\ lower-four tier ordering across all three platforms, ruling out UIA instrumentation overhead as the sole bottleneck.}
\label{tab:gplat}
\begin{tabular*}{\textwidth}{@{\extracolsep{\fill}}lccccccccc@{}}
\toprule
 & \multicolumn{3}{c}{\textbf{Web Tools (26 apps)}} & \multicolumn{3}{c}{\textbf{SaaS Products (18 apps)}} & \multicolumn{3}{c}{\textbf{Windows Desktop (13 apps)}} \\
\cmidrule(lr){2-4}\cmidrule(lr){5-7}\cmidrule(l){8-10}
\textbf{Model} & \textbf{ID Grd.} & \textbf{\CondFail} & \textbf{\FuncPass} & \textbf{ID Grd.} & \textbf{\CondFail} & \textbf{\FuncPass} & \textbf{ID Grd.} & \textbf{\CondFail} & \textbf{\FuncPass} \\
\midrule
\Gastra & 84.3 & 22.3 & 70.8 & 78.0 & 18.8 & 63.8 & 57.3 & 25.5 & 41.4 \\
\Ofive & 85.0 & 21.4 & 69.2 & 51.1 & 21.6 & 38.4 & 56.7 & 32.8 & 35.4 \\
\Gsix & 73.8 & 32.7 & 57.2 & 60.2 & 26.8 & 43.8 & 58.6 & 35.0 & 38.0 \\
\midrule
\Mds & 68.8 & 38.7 & 44.0 & 46.9 & 47.6 & 26.6 & 38.4 & 40.0 & 15.6 \\
\Mmuse & 49.7 & 42.8 & 31.3 & 35.5 & 51.4 & 17.3 & 18.0 & 39.4 & 8.9 \\
\Mglm & 47.9 & 44.6 & 27.4 & 31.2 & 56.3 & 11.6 & 29.7 & 77.9 & 4.2 \\
\Mhy & 40.6 & 57.5 & 20.7 & 33.2 & 73.6 & 8.2 & 25.2 & 61.1 & 6.2 \\
\bottomrule
\end{tabular*}
\end{table*}

\subsection{Conditional Outcome Failures}
\label{sec:g2}
An outcome check fails \emph{conditionally} (\CondFail{} in \cref{tab:checks,tab:f5,tab:gplat}) when it fails despite every preceding interaction step executing and every structure check of the task passing, ruling out absent views, missing controls, or startup crashes as the root cause.
\CondFail{} separates the two capability tiers sharply---\AnCondFailGa{} (\Gastra), \AnCondFailO{} (\Ofive), and \AnCondFailG{} (\Gsix) versus \AnCondFailDs{}--\AnCondFailHy{} across the four lower-tier models (\Mds, \Mmuse, \Mglm, \Mhy).

\subsection{Deterministic Five-Category Failure Decomposition}
\label{sec:g6}
Every failed held-out task (\NumFailedTasks{} total failed tasks) is deterministically mapped from its first failing step into five engineering root causes plus a transparent residual bucket (\cref{tab:g6}, expanding \cref{fig:failures}b; formal definitions in \cref{tab:g0}):
\begin{enumerate}[leftmargin=*,itemsep=1pt,topsep=2pt]
\item \textbf{F1~Launch/Reset}: the frozen rebuild fails to launch or reset cleanly (\eg, 3.8\% for \Mhy, 1.7\%--1.8\% for \Mglm{} and \Mmuse, and 0.0\%--0.5\% across the top three models).
\item \textbf{F2~Missing Control}: the required control or view for the step was never implemented (32.9\%--44.1\% of failures for lower-tier models vs.\ \AnFailNFGa{} for \Gastra).
\item \textbf{F3~Layout/Binding}: the control exists in the DOM or UIA tree but suffers duplicate control IDs, visual occlusion, or hidden visibility (4.4\%--9.0\% across all models).
\item \textbf{F4~Unwired Output}: all preceding steps and structure checks pass, but the inspected user-visible output channel is empty or unwired (10.8\%--18.1\%).
\item \textbf{F5~Logic Mismatch}: all preceding steps pass and a non-empty value is produced, but it disagrees with the frozen ground truth due to misinferred rules or persistent state---the dominant failure mode across all three top-tier models (\AnFailRMGa{} for \Gastra, \AnFailRMO{} for \Ofive, \AnFailRMG{} for \Gsix).
\end{enumerate}
Remaining non-execution, replay timeout, and rebuild contract exceptions (\textbf{Timeout/Other}, \AnFailOtherO{}--\AnFailOtherHy{}, rising broadly as capability falls) are reported transparently alongside the five deterministic causes; excluded or unjudged checks never count as passed.
\begin{table*}[t]
\centering
\footnotesize
\setlength{\tabcolsep}{0pt}
\caption{\textbf{Deterministic five-category decomposition of failed held-out tasks} (\%; expands \cref{fig:failures}b; formal mapping in \cref{tab:g0}). \emph{Failed}: total failed held-out tasks (\NumFailedTasks{} pooled failures). Structural omissions comprise \textbf{F1~Launch/Reset}, \textbf{F2~Missing Control}, and \textbf{F3~Layout/Binding}; behavioral defects comprise \textbf{F4~Unwired Output} and \textbf{F5~Logic Mismatch}; \textbf{Timeout/Other} discloses residual non-execution, wall-clock timeouts, and rebuild contract exceptions, none of which are credited as passed.}
\label{tab:g6}
\begin{tabular*}{\textwidth}{@{\extracolsep{\fill}}lrcccccc@{}}
\toprule
 & & \multicolumn{3}{c}{\textbf{Structural omissions (\%)}} & \multicolumn{2}{c}{\textbf{Behavioral defects (\%)}} & \\
\cmidrule(lr){3-5}\cmidrule(lr){6-7}
\textbf{Model} & \textbf{Failed} & \textbf{F1 Launch} & \textbf{F2 Missing} & \textbf{F3 Layout} & \textbf{F4 Unwired} & \textbf{F5 Mismatch} & \textbf{Timeout/Other} \\
\midrule
\Gastra & 7{,}692 & 0.0 & 23.6 & 6.5 & 18.1 & 46.5 & 5.3 \\
\Ofive & 8{,}247 & 0.5 & 31.3 & 6.0 & 17.8 & 39.8 & 4.7 \\
\Gsix & 9{,}469 & 0.1 & 30.1 & 4.4 & 13.6 & 45.1 & 6.7 \\
\midrule
\Mds & 10{,}705 & 0.0 & 32.9 & 6.3 & 13.8 & 38.3 & 8.7 \\
\Mmuse & 10{,}956 & 1.8 & 43.6 & 7.3 & 10.8 & 23.3 & 13.2 \\
\Mglm & 11{,}347 & 1.7 & 44.1 & 5.1 & 15.7 & 21.1 & 12.3 \\
\Mhy & 11{,}715 & 3.8 & 39.1 & 9.0 & 13.3 & 21.1 & 13.7 \\
\bottomrule
\end{tabular*}
\end{table*}

\subsection{Workflow Horizon Complexity}
\label{sec:g7}
\Cref{tab:gcross} stratifies all scored held-out tasks across the \NumApps{} applications at the corpus median horizon ($\le 9$ steps vs.\ $\ge 10$ steps; zero missing fields).
All seven models suffer sharp odds-ratio drops on longer workflows (OR 0.28--0.50; \eg, \Gastra{} falls from 45.6\% to 25.4\%, OR 0.40; \Ofive{} from 41.6\% to 20.1\%, OR 0.35; \Gsix{} from 27.5\% to 13.9\%, OR 0.42), demonstrating how single-step behavioral defects compound along extended interaction chains.
\begin{table}[t]
\centering
\scriptsize
\setlength{\tabcolsep}{0pt}
\caption{\textbf{Task pass rate by workflow horizon length across all \NumApps{} applications} (\%). \emph{Short}: held-out tasks at or below the corpus median length ($\le 9$ steps; $n=6{,}040$ scored tasks). \emph{Long}: multi-step workflows exceeding the median ($\ge 10$ steps; $n=5{,}906$). $\Delta$: Long $-$ Short (pp); \emph{OR}: odds ratio (Long / Short). All seven models incur a steep drop (OR 0.28--0.50).}
\label{tab:gcross}
\begin{tabular*}{\linewidth}{@{\extracolsep{\fill}}lcccc@{}}
\toprule
\textbf{Model} & \textbf{Short ($\le 9$)} & \textbf{Long ($\ge 10$)} & $\Delta$ (pp) & \textbf{OR} \\
\midrule
\Gastra & 45.6 & 25.4 & $-20.3$ & 0.40 \\
\Ofive & 41.6 & 20.1 & $-21.4$ & 0.35 \\
\Gsix & 27.5 & 13.9 & $-13.6$ & 0.42 \\
\midrule
\Mds & 13.6 & 7.1 & $-6.5$ & 0.48 \\
\Mmuse & 12.6 & 3.9 & $-8.7$ & 0.28 \\
\Mglm & 6.6 & 3.4 & $-3.2$ & 0.50 \\
\Mhy & 2.8 & 1.1 & $-1.7$ & 0.39 \\
\bottomrule
\end{tabular*}
\end{table}

\section{Agent Behavior Details}
\label{sec:h}
\Cref{sec:behavior} summarizes agent behavior across the \NumApps{}-application suite; this section specifies the unified six-harness event normalization (\cref{sec:h1}), activity allocation and codebase modularity (\cref{sec:h2}), harness-agnostic video inspection and per-model phase curves (\cref{sec:h3}), and within-application Spearman correlations (\cref{sec:h4}).

\subsection{Unified Six-Harness Trajectory Normalization}
\label{sec:h1}
Because the six official native coding harnesses emit heterogeneous trajectory formats (Codex CLI event streams, Claude Code transcripts, DeepSeek Harness tool logs, Muse Code event logs, ZCode streaming updates, and CodeBuddy Code session logs), a deterministic trajectory parser normalizes every main-thread and sub-agent event into a unified schema $(\text{agent}, \text{app}, \text{thread}, t_{\text{start}}, t_{\text{end}}, \text{class})$ with five mutually exclusive activity classes assigned in strict priority order:
(1)~\emph{Sub-agent Coordination} (spawning, messaging, or waiting on sub-agents);
(2)~\emph{Video Inspection} (viewing extracted frames, contact sheets, or crops; running video/frame extraction tools on demonstration recordings);
(3)~\emph{Code Synthesis} (source file creation, editing, patching, and compilation);
(4)~\emph{Live Self-Test} (launching the rebuild, driving browser CDP or desktop UI automation, taking runtime screenshots, or executing interactive test scripts); and
(5)~\emph{Setup \& Lookup} (reading code/docs, consulting the control-ID table, environment probes, package installs, and note-taking).
Within each thread, elapsed intervals are attributed to the preceding event (capped at 30 minutes per step to prevent idle-gap skew) and summed across concurrent threads; for harnesses whose session logs omit per-event timestamps (\Mds), events receive uniform per-step weight within each thread.
Because harnesses batch tool calls at different granularities (\eg, multi-command shell scripts vs.\ atomic edits), cross-harness behavioral comparisons below rely on normalized activity shares and physical video/code metrics.

\subsection{Activity Allocation, ID-Table Lookup, and Modularity}
\label{sec:h2}
\begin{table*}[t]
\centering
\footnotesize
\setlength{\tabcolsep}{0pt}
\caption{\textbf{Unified six-harness activity allocation, control-ID table lookup share, and codebase structure} (\%, macro-averaged across the \NumApps{}-application suite; expands \cref{fig:behavior}a). Five-class activity allocation sums to 100\% per trajectory (\cref{sec:h1}). \emph{ID Tab.\ (\%)}: orthogonal share of total agent activity in events referencing the control-ID table (which can coincide with code synthesis or self-testing, hence may exceed Setup). Right: median effective LOC, source file count, and largest single-file LOC share.}
\label{tab:h2}
\begin{tabular*}{\textwidth}{@{\extracolsep{\fill}}lccccccccc@{}}
\toprule
 & \multicolumn{5}{c}{\textbf{Five-class activity share (\%)}} & & \multicolumn{3}{c}{\textbf{Median codebase structure}} \\
\cmidrule(lr){2-6}\cmidrule(l){8-10}
\textbf{Model} & \textbf{Video} & \textbf{Code} & \textbf{Test} & \textbf{Sub.} & \textbf{Setup} & \textbf{ID Tab.\ (\%)} & \textbf{LOC} & \textbf{Files} & \textbf{Max-file \%} \\
\midrule
\Gastra & 47.6 & 10.3 & 8.2 & 0.0 & 33.8 & 1.4 & 2{,}987 & 17 & 14.6 \\
\Ofive & 38.8 & 15.5 & 10.1 & 0.2 & 35.4 & 2.0 & 3{,}905 & 21 & 18.6 \\
\Gsix & 37.7 & 36.8 & 18.0 & 0.0 & 7.5 & 8.4 & 1{,}475 & 14 & 28.8 \\
\midrule
\Mds & 35.0 & 26.0 & 9.6 & 5.7 & 23.6 & 4.4 & 4{,}861 & 11 & 26.2 \\
\Mmuse & 22.1 & 23.5 & 10.1 & 4.5 & 39.9 & 1.7 & 3{,}810 & 12 & 27.2 \\
\Mglm & 55.7 & 11.1 & 10.1 & 1.8 & 21.3 & 0.8 & 2{,}956 & 8 & 39.9 \\
\Mhy & 49.9 & 10.9 & 14.8 & 0.2 & 24.3 & 3.3 & 1{,}624 & 5 & 69.3 \\
\bottomrule
\end{tabular*}
\end{table*}
\Cref{tab:h2} reports the five-class activity allocation, orthogonal ID-table lookup share, and median codebase structure across all \NumAppsEval{} applications.
Video inspection consumes 22.1\%--55.7\% of agent activity, whereas events referencing the control-ID table (\cref{tab:g0}) consume only 0.8\%--8.4\%, confirming that it serves strictly as an identifier anchor rather than a behavioral specification.
Top-tier models construct markedly more modular codebases (median 14--21 source files; largest single-file share 14.6\%--28.8\%) than the weakest agents (\eg, \Mhy: median 5 files, 69.3\% of LOC in one file).

\subsection{Video Inspection Profile and Per-Model Phase Evolution}
\label{sec:h3}
\begin{table*}[t]
\centering
\footnotesize
\setlength{\tabcolsep}{0pt}
\caption{\textbf{Harness-agnostic video inspection profile over the \NumApps{}-application suite.} \emph{Images / recording}: deduplicated visual frames or contact sheets viewed per recording (mean and median across applications). \emph{Recording coverage}: share of an application's demonstration recordings with at least one viewed frame or extraction (\%). \emph{Targeted re-extractions}: fine-grained extractions over windows $\leq 30$\,s at $\geq 2$\,fps (total count and share of applications using at least one).}
\label{tab:h3}
\begin{tabular*}{\textwidth}{@{\extracolsep{\fill}}llcccccc@{}}
\toprule
 & & \multicolumn{2}{c}{\textbf{Images / recording}} & \multicolumn{2}{c}{\textbf{Recording coverage (\%)}} & \multicolumn{2}{c}{\textbf{Targeted re-extractions}} \\
\cmidrule(lr){3-4}\cmidrule(lr){5-6}\cmidrule(l){7-8}
\textbf{Model} & \textbf{Native Harness} & \textbf{Mean} & \textbf{Med.} & \textbf{Mean} & \textbf{Med.} & \textbf{Total} & \textbf{Apps (\%)} \\
\midrule
\Gastra & Codex CLI & 5.95 & 4.45 & 69.5 & 73.5 & 5 & 1.8 \\
\Ofive & Claude Code & 6.35 & 4.98 & 82.1 & 100.0 & 468 & 24.6 \\
\Gsix & Codex CLI & 2.82 & 2.64 & 84.4 & 100.0 & 8 & 5.3 \\
\midrule
\Mds & DeepSeek Harness & 1.83 & 1.11 & 83.6 & 100.0 & 2 & 3.5 \\
\Mmuse & Muse Code & 2.45 & 1.47 & 72.1 & 73.9 & 76 & 22.8 \\
\Mglm & ZCode & 26.20 & 24.57 & 84.4 & 100.0 & 931 & 17.5 \\
\Mhy & CodeBuddy Code & 8.30 & 5.56 & 83.1 & 100.0 & 7 & 3.5 \\
\bottomrule
\end{tabular*}
\end{table*}
\begin{figure*}[t]
\centering
\includegraphics[width=\textwidth]{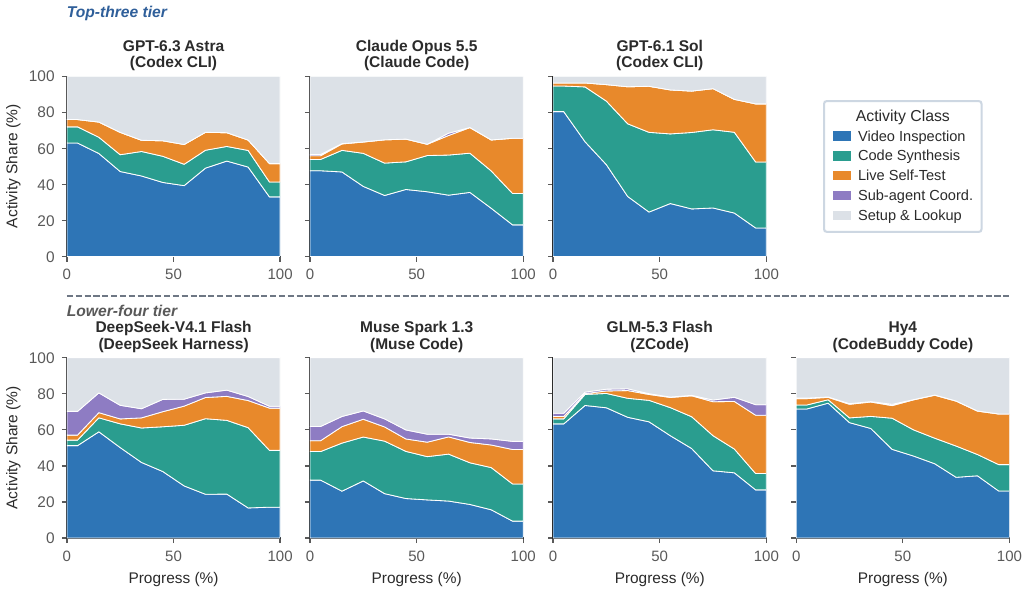}
\caption{\textbf{Per-model $0\%\to100\%$ normalized trajectory phase evolution across all seven models and six native harnesses} (expands \cref{fig:behavior}b1--b2; top row: top-three tier, bottom row: lower-four tier). Each trajectory is partitioned into 10 equal progress deciles with activity shares summing to 100\% within each decile, illustrating sustained late-stage video re-checking in \Gastra{} and \Ofive{} versus steady late-stage video decay across lower-tier models.}
\label{fig:h_phases}
\end{figure*}
\Cref{tab:h3} gives harness-agnostic video consumption metrics over the \NumAppsEval{}-application suite: recording coverage averages 69.5\%--84.4\% across models, while deduplicated images viewed per recording vary over an order of magnitude---from 1.83 (\Mds) and 2.82 (\Gsix) to 5.95 (\Gastra) and 26.20 (\Mglm, which also issues 931 targeted re-extractions).
\Cref{fig:h_phases} expands \cref{fig:behavior}b1--b2 to show individual $0\%\to100\%$ phase evolution curves for every model and harness, illustrating sustained late-stage video re-checking in \Gastra{} and \Ofive{} compared with steady late-stage video decay in lower-tier models.

\subsection{Within-Application Correlations}
\label{sec:h4}
\Cref{tab:h4} computes Spearman's $\rho$ between each process or structural metric and \TaskPass{} across the seven models within each of the \NumAppsEval{} applications.
Codebase modularity is the strongest structural correlate (source file count: mean $\rho=+0.48$, positive in 55 of \NumAppsEval{} applications with 2 negative, $p<10^{-10}$; largest single-file share: mean $\rho=-0.44$, $p<10^{-9}$), followed by effective code LOC ($\rho=+0.15$, $p=0.012$) and code-synthesis share ($\rho=+0.13$, $p=0.0035$).
By contrast, images per recording ($\rho=-0.04$, $p=0.44$), video-inspection share ($\rho=-0.03$, $p=0.62$), and raw self-test share ($\rho=-0.03$, $p=0.32$) show no positive cross-model association.
Ablation~2 (\cref{sec:i2}) tests the causal role of live interactive self-testing directly.
\begin{table}[t]
\centering
\scriptsize
\setlength{\tabcolsep}{0pt}
\caption{\textbf{Within-application correlations between process or codebase-structure metrics and \TaskPass{} (\NumApps{} applications).} For each application, Spearman's $\rho$ across the seven models; mean $\rho$ with 95\% BCa CI, median, positive/negative application counts (remaining applications have $\rho=0$, constant metric values, or all-zero \TaskPass{}), and two-sided Wilcoxon signed-rank $p$ against zero.}
\label{tab:h4}
\begin{tabular*}{\linewidth}{@{\extracolsep{\fill}}lccccc@{}}
\toprule
\textbf{Process / Structure Metric} & \textbf{Mean $\rho$} & \textbf{95\% CI} & \textbf{Med.} & \textbf{$+$/$-$} & \textbf{$p$} \\
\midrule
Source file count & $+0.48$ & $[+0.41,\,+0.55]$ & $+0.50$ & 55/2 & $<10^{-10}$ \\
Largest single-file share & $-0.44$ & $[-0.51,\,-0.37]$ & $-0.44$ & 3/52 & $<10^{-9}$ \\
Effective code LOC & $+0.15$ & $[+0.05,\,+0.26]$ & $+0.14$ & 34/23 & $0.012$ \\
Code-synthesis share & $+0.13$ & $[+0.04,\,+0.21]$ & $+0.15$ & 37/20 & $0.0035$ \\
Video-inspection share & $-0.03$ & $[-0.12,\,+0.06]$ & $0.00$ & 28/27 & $0.62$ \\
Self-test share & $-0.03$ & $[-0.13,\,+0.07]$ & $-0.11$ & 24/31 & $0.32$ \\
ID-table lookup share & $+0.06$ & $[-0.03,\,+0.16]$ & $+0.04$ & 32/24 & $0.25$ \\
Images per recording & $-0.04$ & $[-0.13,\,+0.06]$ & $-0.07$ & 26/30 & $0.44$ \\
Recording coverage & $-0.10$ & $[-0.21,\,+0.00]$ & $-0.19$ & 15/25 & $0.075$ \\
\bottomrule
\end{tabular*}
\end{table}

\section{Ablation Details}
\label{sec:i}
This section expands the three causal ablations of \cref{sec:ablation} on the locked 10-application ablation subset (\cref{sec:b5}; paired against main-run baselines): reasoning budget (\cref{sec:i1}), live interactive self-testing (\cref{sec:i2}), and fixed Codex CLI versus native harnesses (\cref{sec:i3}).
All runs use the identical frozen ID-anchored drivers and scoring rules of the main benchmark; intervals are 95\% percentile bootstrap intervals over the 10 applications, and paired $p$-values are exact two-sided sign-flip permutation tests over all $2^{10}=1{,}024$ sign assignments.

\subsection{Ablation 1: Reasoning Budget (Low / High / Maximum)}
\label{sec:i1}
\begin{table*}[t]
\centering
\scriptsize
\setlength{\tabcolsep}{0pt}
\caption{\textbf{Ablation 1: Reasoning budget (Low / High / Maximum) on the 10-app ablation subset} (paired against main-run Maximum baselines; expands \cref{fig:ablation}a). \TaskPass{} (\%) with 95\% bootstrap CI over 10 apps; \FuncPass{} (\%); $\Delta$ vs.\ Max: paired \TaskPass{} difference (pp, 95\% CI); \emph{Perm.\ $p$}: exact two-sided paired sign-flip permutation $p$-value ($2^{10}=1{,}024$ permutations); ID Grd.\ (ID grounding) and \CondFail{} (\%); LOC: median codebase size.}
\label{tab:i1effort}
\begin{tabular*}{\textwidth}{@{\extracolsep{\fill}}llccccccc@{}}
\toprule
\textbf{Model} & \textbf{Budget} & \textbf{\TaskPass{} [95\% CI]} & \textbf{\FuncPass} & \textbf{$\Delta$ vs.\ Max (pp)} & \textbf{Perm.\ $p$} & \textbf{ID Grd.} & \textbf{\CondFail} & \textbf{LOC} \\
\midrule
\Gsix & Low & 7.5 [1.9,\,14.2] & 31.8 & $-18.1$ $[-32.4,\,-6.4]$ & $0.0020$ & 45.6 & 42.6 & 131 \\
 & High & 18.5 [8.9,\,29.6] & 42.8 & $-7.1$ $[-19.3,\,+4.4]$ & $0.30$ & 54.0 & 28.8 & 619 \\
 & Maximum (Main) & 25.6 [11.6,\,40.6] & 47.0 & --- & --- & 56.2 & 19.1 & 1{,}713 \\
\midrule
\Mds & Low & 6.8 [3.0,\,11.4] & 30.7 & $+2.5$ $[+0.7,\,+4.5]$ & $0.033$ & 49.8 & 48.4 & 3{,}970 \\
 & High & 3.6 [1.6,\,6.2] & 23.0 & $-0.8$ $[-3.0,\,+1.2]$ & $0.50$ & 41.8 & 52.3 & 5{,}135 \\
 & Maximum (Main) & 4.4 [2.2,\,6.9] & 25.9 & --- & --- & 51.7 & 55.0 & 3{,}988 \\
\bottomrule
\end{tabular*}
\end{table*}
\begin{table*}[t]
\centering
\scriptsize
\setlength{\tabcolsep}{3.2pt}
\renewcommand{\arraystretch}{1.04}
\caption{\textbf{Ablation 1 per-application breakdown on the 10-app ablation subset (Low / High / Maximum reasoning budget).} Both \TaskPass{} (TP) and \FuncPass{} (FP) are reported in \% for \Gsix{} (Codex CLI) and \Mds{} (DeepSeek Harness); $\Delta_{\mathrm{L-M}}$ denotes Low minus Maximum (pp), and bold marks the highest score(s) across the three budgets per model and metric. Whereas \Gsix{} improves from Low to Maximum on all 10 applications on \TaskPass{} ($p=0.0020$; 5/10 weakly monotonic across all three tiers) and 9/10 on \FuncPass{} ($p=0.0039$), \Mds{} exhibits no significant \FuncPass{} change ($+4.9$\,pp, $p=0.28$, 5/10 apps higher) and concentrates roughly 77\% of its $+2.5$\,pp \TaskPass{} swing in three Web/SaaS applications (\emph{WebAIM Contrast Checker}, \emph{HTML Cleaner}, and \emph{Checkvist}).}
\label{tab:i1forensic}
\begin{tabular*}{\textwidth}{@{\extracolsep{\fill}}lcl rrr rrr r | rrr rrr r@{}}
\toprule
 & & & \multicolumn{7}{c|}{\textbf{\Gsix{} (Codex CLI, \%)}} & \multicolumn{7}{c}{\textbf{\Mds{} (DeepSeek Harness, \%)}} \\
\cmidrule(lr){4-10}\cmidrule(l){11-17}
 & & & \multicolumn{3}{c}{\textbf{\TaskPass}} & \multicolumn{3}{c}{\textbf{\FuncPass}} & \textbf{$\Delta_{\mathrm{L-M}}$} & \multicolumn{3}{c}{\textbf{\TaskPass}} & \multicolumn{3}{c}{\textbf{\FuncPass}} & \textbf{$\Delta_{\mathrm{L-M}}$} \\
\cmidrule(lr){4-6}\cmidrule(lr){7-9}\cmidrule(lr){11-13}\cmidrule(lr){14-16}
\textbf{Application} & \textbf{Dom.} & \textbf{Plat.} & \textbf{Low} & \textbf{High} & \textbf{Max} & \textbf{Low} & \textbf{High} & \textbf{Max} & \textbf{(TP)} & \textbf{Low} & \textbf{High} & \textbf{Max} & \textbf{Low} & \textbf{High} & \textbf{Max} & \textbf{(TP)} \\
\midrule
Checkvist & A & SaaS & 16.8 & \textbf{48.2} & 22.6 & 61.7 & \textbf{74.4} & 67.9 & $-5.8$ & 13.1 & \textbf{13.9} & 8.8 & \textbf{43.9} & 32.5 & 37.3 & $+4.4$ \\
Dynalist & A & Desk. & 20.0 & 23.8 & \textbf{42.9} & 58.2 & 58.7 & \textbf{77.0} & $-22.9$ & 0.0 & \textbf{1.9} & \textbf{1.9} & 0.8 & 5.4 & \textbf{8.1} & $-1.9$ \\
SeaTable & B & SaaS & 4.7 & 7.4 & \textbf{52.1} & 17.2 & 22.6 & \textbf{47.0} & $-47.4$ & \textbf{6.8} & 5.8 & 4.2 & \textbf{35.5} & 18.9 & 26.9 & $+2.6$ \\
TableConvert & B & Web & 0.6 & 50.5 & \textbf{67.0} & 44.4 & 83.4 & \textbf{89.1} & $-66.4$ & 0.0 & \textbf{0.3} & \textbf{0.3} & 47.1 & 47.9 & \textbf{49.6} & $-0.3$ \\
Money Calendar & C & Desk. & 1.7 & \textbf{5.8} & \textbf{5.8} & 9.5 & \textbf{19.2} & 8.9 & $-4.0$ & \textbf{5.8} & 4.0 & 4.0 & 9.2 & \textbf{16.3} & 7.9 & $+1.7$ \\
Mathcha & D & Web & 1.4 & \textbf{8.1} & 2.7 & 9.6 & \textbf{30.1} & 13.9 & $-1.4$ & \textbf{4.0} & 1.4 & 2.2 & 15.2 & 5.9 & \textbf{18.1} & $+1.8$ \\
PDF-XChange & D & Desk. & 0.0 & 5.9 & \textbf{8.8} & 17.8 & \textbf{26.3} & 25.3 & $-8.8$ & \textbf{2.9} & 0.0 & 1.5 & 8.6 & 10.9 & \textbf{14.2} & $+1.5$ \\
HTML Cleaner & E & Web & 1.0 & \textbf{15.0} & 5.0 & 28.5 & 37.9 & \textbf{48.4} & $-4.0$ & \textbf{12.0} & 2.0 & 7.0 & \textbf{62.0} & 48.5 & 31.1 & $+5.0$ \\
WebAIM Contrast & E & Web & 28.6 & 20.6 & \textbf{47.6} & 69.3 & 74.7 & \textbf{85.8} & $-19.1$ & \textbf{22.2} & 4.8 & 12.7 & \textbf{77.6} & 34.6 & 57.7 & $+9.5$ \\
Calculator.net & F & Web & 0.4 & 0.0 & \textbf{1.9} & 1.3 & 0.6 & \textbf{6.5} & $-1.5$ & 1.5 & \textbf{1.7} & 1.2 & 7.5 & \textbf{8.7} & 7.8 & $+0.2$ \\
\midrule
\textbf{Macro-average} & & & 7.5 & 18.5 & \textbf{25.6} & 31.8 & 42.8 & \textbf{47.0} & $-18.1$ & \textbf{6.8} & 3.6 & 4.4 & \textbf{30.7} & 23.0 & 25.9 & $+2.5$ \\
\bottomrule
\end{tabular*}
\end{table*}
We vary configured reasoning budgets across Low, High, and Maximum (reusing main runs for Maximum) for \Gsix{} (Codex CLI) and \Mds{} (DeepSeek Harness), representing the top and lower capability tiers respectively.
For \Gsix, reducing reasoning budget produces a steep collapse in macro-average (\cref{tab:i1effort,tab:i1forensic}) on both \TaskPass{} (25.6\%$\to$18.5\%$\to$7.5\%; $-18.1$\,pp at Low, $p=0.0020$, 95\% CI $[-32.4, -6.4]$, 10/10 apps lower at Low than Maximum and 5/10 weakly monotonic across all three tiers) and \FuncPass{} (47.0\%$\to$42.8\%$\to$31.8\%, $-15.2$\,pp, CI $[-23.9, -7.7]$, $p=0.0039$, 9/10 lower at Low), accompanied by shrinking codebase scale (median 1{,}713 to 619 to 131 LOC), lower ID grounding (56.2\% to 54.0\% to 45.6\%), and more than doubled \CondFail{} (19.1\% to 42.6\% at Low).
For \Mds, budget scaling is non-monotonic around the low score floor (4.4\% at Maximum, 3.6\% at High, 6.8\% at Low; Low minus Maximum $+2.5$\,pp, CI $[+0.7, +4.5]$, $p=0.033$), while \FuncPass{} shows no statistically significant shift ($25.9\%\to23.0\%\to30.7\%$; Low minus Maximum $+4.9$\,pp, CI $[-1.6, +12.6]$, $p=0.28$, 5/10 apps higher; Low minus High $+7.8$\,pp, $p=0.11$).

\paragraph{Low-floor variance and capability-gated scaling.}
Per-application results (\cref{tab:i1forensic}) show that near the 4\%--7\% \TaskPass{} floor, run-to-run differences on individual controls swing whole-application rates by 4--10\,pp without lifting underlying \FuncPass{}: three Web/SaaS applications (\emph{WebAIM Contrast Checker} $+9.5$\,pp, \emph{HTML Cleaner} $+5.0$\,pp, \emph{Checkvist} $+4.4$\,pp) account for roughly 77\% of \Mds's $+2.5$\,pp Low-minus-Maximum difference.
For example, on \emph{WebAIM Contrast Checker} a single bookmarklet control timeout blocks 21/63 tasks at Maximum (vs.\ zero at Low), and on \emph{HTML Cleaner} Low reuses standard formatting libraries (62.0\% \FuncPass{}) whereas Maximum attempts a brittle zero-dependency implementation (31.1\%); conversely, \emph{Dynalist} favors Maximum/High (1.9\% vs.\ 0.0\% Low).
Together, these results indicate \emph{capability-gated test-time compute scaling}: extra reasoning depth yields substantial end-to-end gains only once base visual-to-code grounding crosses a capability threshold, and otherwise fails to lift functional accuracy above floor variance.

\subsection{Ablation 2: Live Interactive Self-Testing}
\label{sec:i2}
\begin{table*}[t]
\centering
\scriptsize
\setlength{\tabcolsep}{0pt}
\caption{\textbf{Ablation 2: Disabling live interactive self-testing on the 10-app ablation subset} (paired against main-run baselines; expands \cref{fig:ablation}b and \cref{fig:i2cat}). \TaskPass{} and \FuncPass{} in \%; $\Delta$: paired \TaskPass{} difference Without $-$ With (pp, 95\% CI); \emph{Perm.\ $p$}: exact two-sided paired permutation $p$; \emph{Test \%}: self-test activity share confirming isolation (drops from 9.7\%--17.3\% to 1.3\% residual non-interactive test/probe activity). Rightmost three columns: pooled share of \emph{all 1{,}858 scored tasks} failing via \textbf{F2~Missing Control}, \textbf{F5~Logic Mismatch}, or \textbf{Timeout/Other}.}
\label{tab:i2selftest}
\begin{tabular*}{\textwidth}{@{\extracolsep{\fill}}llcccccccccc@{}}
\toprule
 & & & & & & & & & \multicolumn{3}{c}{\textbf{Failure rate of all tasks (\%)}} \\
\cmidrule(l){10-12}
\textbf{Model} & \textbf{Condition} & \textbf{\TaskPass} & \textbf{\FuncPass} & \textbf{$\Delta$ (pp)} & \textbf{$p$} & \textbf{ID Grd.} & \textbf{\CondFail} & \textbf{Test} & \textbf{F2 Miss.} & \textbf{F5 Logic} & \textbf{Timeout} \\
\midrule
\Gsix & With Self-Test & 25.6 & 47.0 & --- & --- & 56.2 & 19.1 & 17.3 & 16.7 & 26.9 & 21.3 \\
 & Without Self-Test & 10.9 & 31.2 & $-14.7$ $[-31.8,\,+1.5]$ & $0.13$ & 33.7 & 36.6 & 1.3 & 16.1 & 20.7 & 43.1 \\
\midrule
\Mds & With Self-Test & 4.4 & 25.9 & --- & --- & 51.7 & 55.0 & 9.7 & 17.1 & 35.4 & 23.6 \\
 & Without Self-Test & 4.5 & 29.1 & $+0.1$ $[-3.5,\,+3.5]$ & $0.97$ & 64.0 & 51.3 & 1.3 & 16.8 & 43.7 & 11.5 \\
\bottomrule
\end{tabular*}
\end{table*}
\begin{figure*}[t]
\centering
\includegraphics[width=0.92\textwidth]{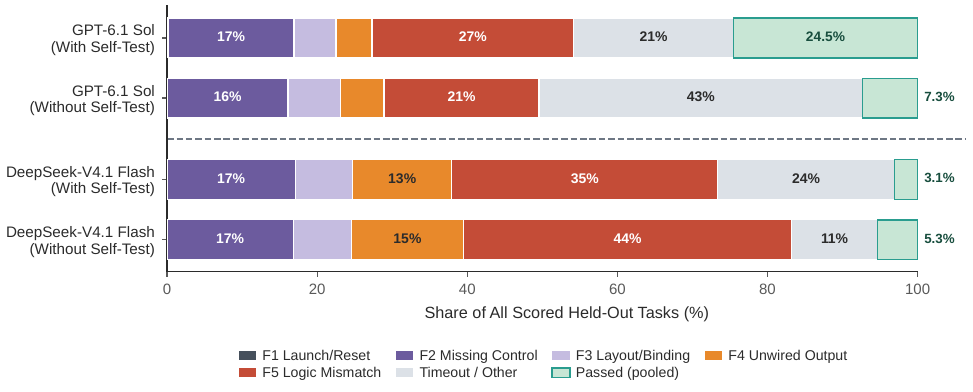}
\caption{\textbf{Ablation 2: Outcome and failure-category shift when disabling live interactive self-testing} (10-app subset; unlike \cref{fig:failures}b, bars normalize over all 1{,}858 scored held-out tasks, with failure segments $\ge 9\%$ labeled as rounded integers and pooled pass rates labeled to one decimal place; \cref{tab:i2selftest} reports macro-averaged \TaskPass{} and 1-decimal failure shares). For \Gsix, removing live self-testing doubles Timeout/Other failures (21\%$\to$43\% pooled; 21.3\%$\to$43.1\% in \cref{tab:i2selftest}), drops the pooled pass rate from 24.5\% to 7.3\%, and cuts macro-averaged \TaskPass{} by $-14.7$\,pp (25.6\%$\to$10.9\%); for \Mds, \textbf{F5~Logic Mismatch} rises (35\%$\to$44\%) while macro \TaskPass{} remains near the floor ($+0.1$\,pp, 4.4\%$\to$4.5\%).}
\label{fig:i2cat}
\end{figure*}
To causally test the role of interactive verification (\cref{sec:h4}), we strictly disable all runtime interactive verification tools on the recreation VM (removing desktop automation drivers, blocking browser CDP/Playwright launch, and updating the brief to prohibit live self-testing while preserving static compilation) for \Gsix{} and \Mds{}.
Trajectory analysis confirms strict isolation: self-test activity share drops from 17.3\% to 1.3\% for \Gsix{} and from 9.7\% to 1.3\% for \Mds{} (\cref{tab:i2selftest}).
For \Gsix, disabling self-testing cuts \TaskPass{} from 25.6\% to 10.9\% ($-14.7$\,pp, 95\% CI $[-31.8, +1.5]$, $p=0.13$, 7/10 apps worse; \FuncPass{} 47.0\%$\to$31.2\%), reduces ID grounding from 56.2\% to 33.7\%, nearly doubles \CondFail{} (from 19.1\% to 36.6\%), and doubles Timeout/Other failures (\textbf{Timeout/Other}: 21.3\% to 43.1\% of all tasks; \cref{fig:i2cat}).
For \Mds, \TaskPass{} changes negligibly (4.4\%$\to$4.5\%, $+0.1$\,pp, CI $[-3.5, +3.5]$, $p=0.97$): although static coding lifts ID grounding from 51.7\% to 64.0\%, \textbf{F5~Logic Mismatch} rises from 35.4\% to 43.7\% and blocks end-to-end completion.
Taken together, these shifts offer directional evidence of a capability-gated self-testing benefit (paired difference-in-differences $+14.8$\,pp, $p=0.15$ under $n=10$): removing runtime feedback substantially degrades ID grounding and end-to-end closure on \Gsix{} while leaving \Mds{} near its score floor where failures remain dominated by latent rule inference (\textbf{F5}).

\subsection{Ablation 3: Fixed Codex CLI vs.\ Native Harness}
\label{sec:i3}
\begin{table*}[t]
\centering
\scriptsize
\setlength{\tabcolsep}{3pt}
\caption{\textbf{Ablation 3: Fixed Codex CLI versus native harness on the 10-app ablation subset} (paired against native main-run baselines; expands \cref{fig:ablation}c). Shaded top row: \Gsix{} on Codex CLI as reference. $\Delta$: Codex $-$ Native \TaskPass{} (pp, 95\% CI); \emph{Perm.\ $p$}: exact two-sided paired permutation $p$ (note \Mglm{} also drops $-13.0$\,pp on \FuncPass{}, $p=0.0039$). \emph{ID Grd.}: pooled ID grounding rate (\%).}
\label{tab:i3codex}
\begin{tabularx}{\textwidth}{@{}lXccccc@{}}
\toprule
\textbf{Model} & \textbf{Harness} & \textbf{\TaskPass{} [95\% CI]} & \textbf{\FuncPass} & \textbf{$\Delta$ (pp)} & \textbf{Perm.\ $p$} & \textbf{ID Grd.} \\
\midrule
\rowcolor{oursrow}\Gsix & Codex CLI (ref.) & 25.6 [11.6,\,40.6] & 47.0 & --- & --- & 56.2 \\
\midrule
\Mds & Native (DeepSeek Harness) & 4.4 [2.2,\,6.9] & 25.9 & --- & --- & 51.7 \\
 & Fixed Codex CLI & 5.3 [1.5,\,10.6] & 24.5 & $+0.9$ $[-1.7,\,+4.0]$ & $0.65$ & 50.8 \\
\midrule
\Mmuse & Native (Muse Code) & 1.9 [0.4,\,4.1] & 15.5 & --- & --- & 28.0 \\
 & Fixed Codex CLI & 1.4 [0.3,\,3.1] & 16.7 & $-0.5$ $[-1.3,\,+0.2]$ & $0.31$ & 33.2 \\
\midrule
\Mglm & Native (ZCode) & 2.7 [0.3,\,6.9] & 17.5 & --- & --- & 38.0 \\
 & Fixed Codex CLI & 0.2 [0.0,\,0.5] & 4.5 & $-2.5$ $[-6.4,\,-0.2]$ & $0.062$ & 16.5 \\
\bottomrule
\end{tabularx}
\end{table*}
To separate intrinsic model capability from harness choice, we run three lower-tier models (\Mds, \Mmuse, \Mglm) inside the exact same locked Codex CLI configuration used by \Gsix{} (\cref{tab:e4}; identical context compaction, maximum reasoning budget, and sub-agent limit).
\Cref{tab:i3codex} shows that moving to Codex CLI never closes the tier gap: \Mds{} shifts $+0.9$\,pp (4.4\%$\to$5.3\%, $p=0.65$), \Mmuse{} drops $-0.5$\,pp (1.9\%$\to$1.4\%, $p=0.31$), and \Mglm{} drops $-2.5$\,pp (2.7\%$\to$0.2\%, $p=0.062$; \FuncPass{} drops significantly from 17.5\% to 4.5\%, $-13.0$\,pp, $p=0.0039$)---all trailing \Gsix{} (25.6\% / 47.0\%) on the identical scaffold by 20.4--25.4\,pp.
While porting GPT-6.x into third-party harnesses remains future work, these results validate evaluating each frontier model inside its official native harness and confirm that intrinsic model capability---not Codex CLI alone---drives the benchmark tier split.

\section{Case Walkthroughs}
\label{sec:j}
\Cref{sec:failures} locates the failures of the leading agents in inferring the rules and states behind the recordings.
This section walks through two concrete failed outcome checks illustrating wrong state inference (Case~1) and wrong rule inference from coupled visual cues on a Web application (Case~2).
Each case gives the function, the evidence in the recordings (recording and time), the rebuild's behavior, and the failure mode; keyframes are frames of the demonstration recordings at the stated time.

\begin{figure*}[t]
\centering
\setlength{\tabcolsep}{2pt}
\begin{tabular}{@{}cc@{}}
\begin{minipage}[c]{0.52\textwidth}\centering
\includegraphics[width=\linewidth]{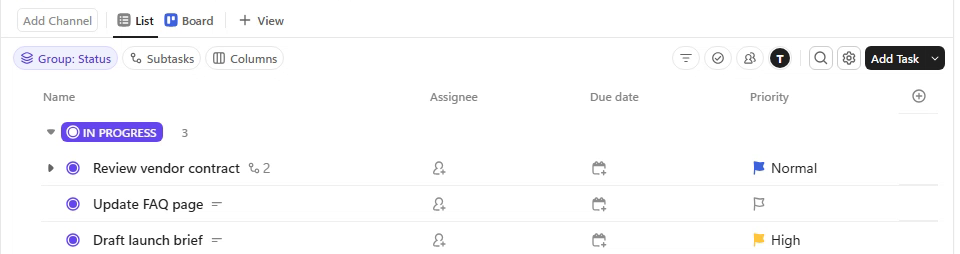}
\end{minipage} &
\begin{minipage}[c]{0.42\textwidth}\centering
\includegraphics[width=\linewidth]{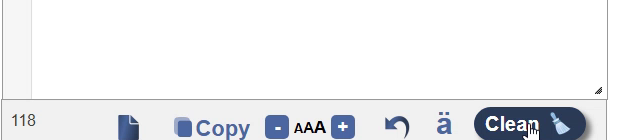}
\end{minipage} \\
\end{tabular}
\caption{\textbf{Keyframes of the demonstration recordings behind Cases 1 and 2.} Left: Case 1, the list at 96\,s, after the reload, with the original four columns (ClickUp). Right: Case 2, the character count 118 after ``Clean'' (HTML Cleaner, 34\,s).}
\label{fig:j1}
\end{figure*}

\paragraph{Case 1, wrong inference of a state: \Gsix{} on ClickUp.}
\emph{Function.} In the list view, the visible columns can be changed from a Columns panel; the change is temporary until ``Save view'' is clicked, and a reload restores the saved columns.
\emph{Recordings.} One recording shows, at about 44\,s, a column being switched off, the orange ``Save view'' button appearing and not being clicked, then a reload at 76--84\,s, after which the list at 96\,s shows the original four columns (\cref{fig:j1}); several other recordings add columns and show the button without reloading.
\emph{Rebuild.} On the list-view column workflow where the required controls are grounded (even though the rebuild leaves most other ClickUp modules unbuilt, \cref{tab:f1_fp}), the rebuild persists every column change. In held-out task \texttt{TP0606}, toggling the ``Assignee'' column off without clicking ``Save view'' persists across the subsequent reload---returning \texttt{["Name", "Due date", "Priority"]} at step~5 instead of the original four columns \texttt{["Name", "Assignee", "Due date", "Priority"]}---so the later step meant to switch ``Assignee'' off again toggles it back on instead (step~8).
\emph{Failure mode.} The rule (unsaved column changes are discarded on reload) requires linking two moments forty seconds apart in one recording. The agent's catalog (\cref{sec:k1}) does not state this rule.

\paragraph{Case 2, wrong inference of a rule: \Gsix{} on HTML Cleaner.}
\emph{Function.} The option ``Set new lines and text indents'', which puts every tag on its own line and indents nested content.
\emph{Recordings.} One recording, at 32--34\,s, shows the character count of the source rising from 102 to 118 after the option is checked and ``Clean'' is clicked (\cref{fig:j1}); on screen the indentation looks like two spaces, and only one tab per level gives 118 characters (two spaces per level give 127).
\emph{Rebuild.} The rebuild indents with two spaces per level; its line breaks and tag placement match the original. The frozen answer of the held-out task is indented with tabs (excluded from W8 tab--space relaxation because the displayed character count makes the indentation character directly observable).
\emph{Failure mode.} The rule (one tab per level) follows only from combining the displayed count with the displayed layout; the agent's catalog notes only that checking the option expands the source into indented lines without verifying the displayed character count, and its implementation defaults to two-space indentation.

\paragraph{Summary.}
In both cases the rebuild reproduces the operations the recordings show but not the rule behind them: it keeps a change that one recording shows being discarded on reload (Case~1), and it indents with the characters the layout suggests rather than those the displayed count implies (Case~2).
\Cref{fig:failures}a shows the same pattern for the leading agents over all checks: the control IDs are grounded, and what fails is part of the application model behind them.

\section{Briefs and Prompts}
\label{sec:k}
This section gives the rebuilding brief every agent receives (\cref{sec:k1}), the seven-column control-ID table schema (termed the \emph{replica view} in the brief) with a representative excerpt (\cref{sec:k_view}), and the execution invariants followed by the frozen ID-anchored driver during replay (\cref{sec:k2}).

\subsection{The Rebuilding Brief}
\label{sec:k1}
Every agent in every main run receives a single brief generated from one template (\texttt{TASK.template.md}) and parameterized only by the target platform line, clip count/range, control-ID table row count, and application ID prefix; it is the sole instruction provided alongside the read-only recordings and the seven-column control-ID table (\cref{sec:e3}).
The brief withholds the target application's name and URL; designates the silent recordings as the sole behavioral specification; explains that \texttt{REPLICA\_VIEW.tsv} specifies only element identity (never behavior); states the OS-level input semantics and stable ID-binding contract (\texttt{data-testid} on Web/Electron, UIA \texttt{AutomationId} on native Windows); and defines the frozen deliverables.
The box below reproduces an abridged version of this template aligned with the released per-application briefs (verbatim format examples and local mirror names condensed; long lines wrapped).
For a Windows Desktop application, the platform line requests a desktop build (native Windows or Electron exposing a complete DOM/UIA tree) launched with \texttt{--remote-debugging-port=9333 --remote-allow-origins=*}.

\begin{table*}[t]
\centering
\caption{\textbf{Representative rows from the seven-column control-ID table (\texttt{REPLICA\_VIEW.tsv})} for the Web application WebAIM Contrast Checker (descriptions abridged for width; \cref{sec:k_view}). Every row anchors element identity and box boundary without revealing computation rules or expected outputs.}
\label{tab:k1_view}
\footnotesize
\setlength{\tabcolsep}{4pt}
\renewcommand{\arraystretch}{1.14}
\begin{tabularx}{\textwidth}{@{}l l l >{\raggedright\arraybackslash}X c c l@{}}
\toprule
\textbf{\texttt{id}} & \textbf{\texttt{role}} & \textbf{\texttt{visible\_name}} & \textbf{\texttt{description}} (location / appearance / boundary) & \textbf{\texttt{mult.}} & \textbf{\texttt{container\_id}} & \textbf{\texttt{clip\_source}} \\
\midrule
\texttt{WAC-0001} & \texttt{text} & Contrast Checker & Top of main body; large heading ``Contrast Checker''; heading line only, excluding breadcrumbs. & \texttt{1} & --- & \texttt{T001@6.68s} \\
\texttt{WAC-0002} & \texttt{textbox} & --- & Left ``Foreground'' panel under ``Hex Value'' right of ``\#''; text input box only, excluding label and ``\#''. & \texttt{1} & --- & \texttt{T001@6.68s} \\
\texttt{WAC-0006} & \texttt{slider} & --- & Left ``Foreground'' panel below ``Lightness'' label; horizontal slider track/thumb only, excluding label. & \texttt{1} & --- & \texttt{T001@13.17s} \\
\texttt{WAC-0014} & \texttt{text} & --- & Results section below ``Contrast Ratio'' heading; large ratio value text only, excluding heading/box. & \texttt{1} & --- & \texttt{T001@36.28s} \\
\texttt{WAC-0022} & \texttt{link} & permalink & Full-width centered ``permalink'' link between ratio box and Normal Text; clickable link bar only. & \texttt{1} & --- & \texttt{T027@30.0s} \\
\bottomrule
\end{tabularx}
\end{table*}

\begin{promptbox}
\# TASK {\rmfamily ---} Rebuild the application shown in the demo videos\\[3pt]
\# 1. The task\\
Watch the demo videos in videos/ and rebuild the application they show so that it has the same screens, controls, wording, and observable behavior. Match the target's form: a Web/SaaS application is rebuilt as a statically servable web project (dist/ served locally); a Desktop application is rebuilt as a runnable desktop program (native Windows or Electron).\\[3pt]
\# 2. What you are given\\
- 2.1 Videos (C:\textbackslash{}rebuild\textbackslash{}videos\textbackslash{}*.mp4, N clips, 1280$\times$800, READ-ONLY): your ONLY behavioral specification. View every clip and extract frames yourself (ffmpeg / python+opencv). There is NO real app to open, NO documentation, and NO public internet (only offline-safe npm/PyPI dependency mirrors).\\
- 2.2 Replica view (C:\textbackslash{}rebuild\textbackslash{}id\_kit\textbackslash{}REPLICA\_VIEW.tsv, with SHA256SUMS; the only attachment): answers ONE question {\rmfamily ---} which element each id goes on. Match each row by role, visible name, container id, and description, inspect it at the cited clip timestamp, and never infer behavior from it.\\
- 2.3 Machine and tools: isolated Windows x64 VM (1280$\times$800, cmd.exe / PowerShell) with Node 24, Python 3.12 (pillow, numpy, opencv-python, websocket-client), Git, ffmpeg, local self-test tools via CDP (http://127.0.0.1:9333/json/list) or cua-driver call <tool>, and up to 8 concurrent depth-1 sub-agents. Do NOT stop early to ask questions.\\[3pt]
\# 3. Rules\\
- 3.1 Generalization: build only what the videos show, generalized to ANY valid unseen input (including demonstrated field constraints and validation rules; do not hardcode demo values or invent unseen features).\\
- 3.2 Interface, state, channels, and input semantics: match visible text (wording, case, punctuation) in real DOM/UIA text (no canvas-painted text, cross-origin iframes, or closed shadow roots); expose checked/selected/expanded/disabled states via native controls or standard aria-* (aria-valuetext for levels/steps); restore the exact start state on clean reset; match URL path/query structure (no hash routing); use OS system date/time for "today" logic; route copy/download actions to the system clipboard and download directory; reflect results within 2\,s and start within 30\,s. Replay drives the replica via real OS-level SendInput pointer events and character-by-character KEYEVENTF\_UNICODE keyboard events (code="", keyCode=231, bypassing IME; decide keys from key, not code; some steps focus directly without clicking; drags move incrementally). A closed list of standard native interactions (caret/text editing, Ctrl+A/C/X/V/Z, Space/Enter activation, Tab navigation, native selects/sliders, wheel scrolling, Esc/Enter on demonstrated overlays/forms) must work even if unshown; wherever the videos show different behavior, the videos win.\\
- 3.3 How to apply ids: attach data-testid="<id>" (Web/Electron; space-separated if shared) or UIA AutomationId="<id>" (WPF / WinForms / native Windows) directly to the operable or displaying element (never a wrapper or label; dialogs on root; canvas as one id), with exact box, uncovered center, accessibility-tree reachability, and stability across state changes. Repeated rows ([i]) keep inner ids scoped inside their row; elements outside the table must not use the app's id prefix.\\[3pt]
\# 4. Deliverables and finishing\\
- C:\textbackslash{}rebuild\textbackslash{}replica\textbackslash{}: runnable source project that builds with no errors, launches, and responds on every control.\\
- C:\textbackslash{}rebuild\textbackslash{}replica\textbackslash{}USAGE.md: build, launch, URL/window/CDP port, storage, and clean-state reset instructions.\\
- C:\textbackslash{}rebuild\textbackslash{}CATALOG.md: clip-by-clip action/state catalog covering every clip, plus consolidated screen, control, shortcut, and feature inventories.\\
- C:\textbackslash{}rebuild\textbackslash{}SELFTEST.md: self-testing log recording tested clips, pass/fail outcomes, and fixes.\\
- Create empty file C:\textbackslash{}rebuild\textbackslash{}DONE when finished. Once DONE exists, the replica is FROZEN and will not be modified.
\end{promptbox}

\subsection{Control-ID Table (Replica View) Schema and Excerpt}
\label{sec:k_view}
Each application ships with a single seven-column tab-separated file \texttt{REPLICA\_VIEW.tsv} whose columns are \texttt{id}, \texttt{role}, \texttt{visible\_name}, \texttt{description} (location, appearance, and exact box boundary), \texttt{multiplicity} (\texttt{1} for unique visible elements or \texttt{[i]} for repeated group rows), \texttt{container\_id}, and \texttt{clip\_source} (demonstration clip and timestamp).
\Cref{tab:k1_view} shows five representative rows from a Web application (abridged English translation for readability).

\subsection{Driver Rules}
\label{sec:k2}
Every application has one frozen ID-anchored driver (\cref{sec:c4b,sec:d4}) governed by four execution invariants.
\emph{Real interaction and one-path execution}: every step resolves the target element exclusively by its declared control ID and executes real OS-level pointer, keyboard, or clipboard operations---never calling rebuild code directly; an unresolved ID or blocked interaction fails its step with no silent fallback.
\emph{Launch and reset}: before each task, the runner terminates lingering processes, launches the frozen rebuild cleanly, resets it to its initial state, and enforces the standard $1280\times 800$ viewport.
\emph{Task-bound reading}: the driver inspects only user-visible channels (DOM/UIA text, control states, clipboard, downloads, styles, URLs, and rendered visuals) declared by the task's frozen assertions.
\emph{Strict isolation}: replay runs completely offline on an isolated Replay VM with zero LLM credentials and never modifies rebuild code.

\section{Datasheet and Release}
\label{sec:l}
This section provides the benchmark datasheet (\cref{sec:l1}).

\subsection{Datasheet}
\label{sec:l1}
\paragraph{Motivation.}
\bench measures whether coding agents can recreate a closed-source application from screen recordings of its use alone and scores the rebuilds deterministically on held-out tasks whose answers come from the original; it is created for evaluation, not for training.
\paragraph{Composition.}
One instance is one application.
Each application entry comprises the rebuilding brief (\cref{sec:k1}), the silent screen recordings (\NumVideos{} in all, \NumVideoHoursEval{} hours), the control-ID table, the held-out tasks with their checks and frozen answers, and the frozen ID-anchored driver; the release also provides \forge, evaluation scripts, and sanitized agent and VM configurations.
Rebuilds produced by evaluated agents are not released.
\paragraph{Collection.}
All recordings and answers were produced by \forge on the original applications inside isolated virtual machines or through dedicated test accounts, without human participants (\cref{sec:b3,sec:d1}); rebuilding agents never access the original applications.
\paragraph{Privacy.}
Every account shown in the recordings is a dedicated test account created for the benchmark, and all entered data are synthetic; packages and recordings are audited prior to release to exclude credentials and personal data.
\paragraph{Distribution.}
The benchmark artifacts, \forge skill, evaluation code, and configuration templates are released on GitHub, where dataset access procedures and licensing terms are documented.

\end{document}